\documentclass[11pt,a4paper]{article}
\usepackage[margin=24.5mm,headheight=15pt]{geometry}
\usepackage{amsmath,amssymb,amsthm,graphicx,xcolor,fancyhdr,booktabs}
\definecolor{sea}{HTML}{006862}
\usepackage[colorlinks,linkcolor=sea,citecolor=sea,urlcolor=sea]{hyperref}
\newcommand{\e}{\varepsilon}
\newcommand{\R}{\mathbb R}
\newcommand{\doi}[1]{\href{https://doi.org/#1}{doi:#1}}
\newcommand{\arx}[1]{\href{https://arxiv.org/abs/#1}{arXiv:#1}}
\newtheorem{lemma}{Lemma}

\newtheorem{theorem}{Theorem}[section]
\newtheorem{proposition}[theorem]{Proposition}
\newtheorem{corollary}[theorem]{Corollary}
\makeatletter
\newenvironment{localtable}{\par\smallskip\noindent\begin{minipage}{\linewidth}\def\@captype{table}\centering\small}{\end{minipage}\par\smallskip}
\makeatother
\title{\bfseries Semiclassical localization near singular gauge orbits:\\[1pt] \large An interplay of algebraic, differential and spectral geometry}
\author{Danail Brezov\\[2pt]\small Department of Mathematics, UACEG, Sofia, Bulgaria\\\small \href{mailto:brezov_fte@uacg.bg}{\texttt{brezov\_fte@uacg.bg}}}
\date{}
\hypersetup{pdftitle={Semiclassical localization near singular gauge orbits: An interplay of algebraic, differential and spectral geometry},pdfauthor={Danail Brezov},pdfsubject={Semiclassical spectra of gauge-invariant matrix models},pdfkeywords={semiclassical localization, gauge orbits, spectral geometry, harmonic polynomials}}
\begin{document}
\maketitle
\begin{abstract}
We study bosonic Yang--Mills matrix Hamiltonians with $b$ matrices and $k$ colours ($b,k\ge2$) outside a sphere of radius $R$, with Dirichlet boundary conditions. As $R\to\infty$, the ground energy grows with slope $2(b-1)\sqrt{k(k-1)}$. Its constant term combines an Airy energy with the ground energy of the unresolved colour block. For each fixed $j$, the gap $\lambda_j(R)-\lambda_0(R)$ is at most $(\mu_j+o(1))R^{-2}$, where the $\mu_j$ are the Laplace eigenvalues of $\mathbb{RP}^{b-1}$ counted with multiplicity. For two colours we compute how the shape of the wall affects the inverse-square correction. When there are at least three matrices, an exact dimension shift also identifies the odd gauge-invariant ground space. The $\binom b3$ maximal minors multiplied by a common profile form a basis.
For two colours and six matrices the transverse angular tensors generate an incidence algebra. Within a specified class of Fano fivefolds, the spectrum of its product grading admits exactly two polarized realizations, which multiplication distinguishes. For the flat wall, tangent rotations select the required copies of the spatial representations in shrinking energy windows. Energy alone cannot do so uniformly.
\end{abstract}
\noindent\textbf{Keywords.} Yang--Mills matrix mechanics, Born--Oppenheimer approximation, Airy asymptotics, gauge orbits, angular momentum, inverse spectral geometry.

\noindent\textbf{MSC 2020.} 81Q20, 58J50, 81T13, 14M15.

\section{Introduction}
The classical potential of a bosonic matrix Hamiltonian vanishes along every commuting ray. Transverse quantum oscillations make these rays energetically inequivalent. For a regular commuting tuple their frequencies are distances between joint eigenvalues. At a collision some frequencies vanish, and the corresponding coordinates can still interact. The first question is which collision pattern a low-energy state selects when a Dirichlet wall forces it far from the origin. The second is what remains of the interacting system at that scale.

For $b$ matrices and $k$ colours, separating one colour from the remaining $k-1$ minimizes the leading cost. The proof in Section~\ref{rootsec} uses a local square completion that controls the sum of singular values even where their number changes. At the next order the outward coordinate gives a half-line Airy problem, while the unresolved block retains its full commutator potential. Their sum gives the constant term for every fixed eigenvalue index (Theorem~\ref{airy} and Corollary~\ref{lowgap}). For three matrices and three colours the resulting constant lies between $19.5433$ and $21.1131$. Section~\ref{strata} explains how a second boundary changes the answer when the state must follow a prescribed collision pattern.

Two colours allow a sharper comparison. Write the matrix coordinates as three real rows. Every smooth odd gauge-invariant state vanishes when their span loses dimension. For more than three columns this zero set has codimension greater than one, and the node alone gives no sharp energy bound. An inequality on orthonormal frames supplies the missing cost. Its equality case identifies every odd ground state as a linear combination of maximal minors times a common scalar profile (Theorem~\ref{plucker}).

Near a rank-one ray a three-row minor becomes an alternating tensor in the transverse variables. We can therefore compare an exact spectral calculation with the result of holding the transverse oscillator degree fixed. The two calculations agree in this channel. For higher rectangular representations the angular minimizer can have lower oscillator channels available. Theorems~\ref{chain} and \ref{normalized} compute the corresponding matrix elements.

For six matrices the angular sections have two twistor degrees. Their product measures the reduction in angular energy relative to a rectangular state. Can the multiplicities of these products identify the underlying geometry? The incidence fivefold and the product of a projective plane with a quadric threefold agree in this count, but their multiplication tensors distinguish them.

The link back to the operator is the map from two copies of $R_{2,2}$ to $R_{4,4}$, realized by transverse polynomials of degrees four and eight. Section~\ref{algebra} constructs the product, Sections~\ref{fixed} and \ref{inverse} ask what its degree data retain, and Section~\ref{driven} reads the product through an imposed curvature probe. Only the incidence algebra comes from the matrix calculation. The quadric and cubic products test the information content of the abstract data.

\paragraph{Main results.}
Consider $H=-\Delta+\sum_{i<j}|[X_i,X_j]|^2$ on $b$-tuples $X$ in $\mathfrak{su}(k)$ with the trace metric. Let $\lambda_{k,b}(R)$ be the Dirichlet ground energy on $|X|>R$ and $E_{k,b}$ the ground energy on the whole space, with $E_{1,b}=0$. Let $-z_1$ be the first zero of $\operatorname{Ai}$ and put $c=2(b-1)\sqrt{k(k-1)}$.
\begin{enumerate}\setlength{\itemsep}{1pt}
\item[(i)] For $k,b\ge2$ one has $\lambda_{k,b}(R)=cR+z_1c^{2/3}+E_{k-1,b}+o(1)$. For each fixed $j$, the gap $\lambda_j(R)-\lambda_0(R)$ is at most $(\mu_j+o(1))R^{-2}$, with $0=\mu_0<\mu_1\le\cdots$ the Laplace eigenvalues of $\mathbb{RP}^{b-1}$ (Theorem~\ref{airy}, Corollary~\ref{lowgap}).
\item[(ii)] For $k=2$ and $n=b-1$ the next term is $-\frac12n(n+3)R^{-2}+O(R^{-3})$. Theorem~\ref{wall} gives its dependence on the shape of the wall.
\item[(iii)] For $k=2$, $b\ge3$ and every $R>0$, the odd gauge-invariant ground energy equals the unrestricted one for $b+2$ matrices. Its eigenspace has dimension $\binom b3$ (Theorem~\ref{plucker}).
\end{enumerate}
The lower bounds complete a square with the polar part of the curvature derivative, frozen on cells. The upper bounds use moving Gaussians. The remaining sections treat separate limits. Theorems~\ref{linklaw} and \ref{threshold} concern a finite graph. Sections~\ref{frozensec} and \ref{pack} study reduced models within their own quantizations. Theorems~\ref{cas}, \ref{chain} and \ref{normalized} compute projected forms at fixed oscillator degree, which do not locate excited eigenvalues of the full operator. Theorems~\ref{ring}, \ref{locquad} and \ref{inversefinite} concern the angular algebra, and Theorems~\ref{pulse}, \ref{select} and \ref{flowobstruction} return to the exterior operator.

\paragraph{Conventions.}
Symbols are local to the indicated setting. The angular saving is the difference of two compressed energies defined in Section~\ref{saving}. The protected family is its zero eigenspace there.
\begin{center}\small
\begin{tabular}{@{}p{.24\linewidth}p{.70\linewidth}@{}}
\toprule
Setting & Notation in that setting\\\midrule
Matrix space & $H$ Hamiltonian, $k$ colours, $b=n+1$ matrices, $R$ wall radius, $x$ largest singular value, $J$ density.\\
Escape and heat & $\tau=\|DF\|_*$, $U$ frequency sum, $c$ minimum slope, $\mathcal K_D(t)$ tangent heat profile, $L$ tube radius in Section~\ref{strata}.\\
Graph & $U_e$ link, $a$ kinetic weight, $J$ coupling, $\mathcal L$ graph Laplacian.\\
Frozen model & $a,b$ gaps, $L$ large second gap, $K_L$ scaled operator. Section~\ref{pack} specifies its own history.\\
Angular sections & $q$ shell, $l$ row length, $\mathcal K_l$ first-order kernel, $\mathcal J$ a complex structure.\\
Degree geometry & $H,K$ hyperplane classes, $a,b$ degrees, $\mathsf c$ charge, $L$ a four-space in the spinor construction.\\
\bottomrule
\end{tabular}
\end{center}
In estimates $K$ denotes a positive bound that may change between lines.

\subsection*{Related results and scope}
Discreteness in bosonic Yang--Mills mechanics and confinement in classically open channels are classical results \cite{luscher,simon}. Boulton, Garc\'ia del Moral and Restuccia prove existence and uniqueness for Dirichlet problems of supersymmetric matrix models, on balls of finite radius \cite{bgrball} and on the unbounded valleys where the bosonic potential stays below a fixed value \cite{bgrvalley}. We treat the bosonic operator on $|X|>R$ instead and compute its energy as $R\to\infty$. Several earlier results bear directly on the coefficient. Van Baal discusses a conical term at a Weyl fixed point of the vacuum valley \cite{vanbaal}. Fatollahi obtains a sum of pairwise distances in a one-loop effective action \cite[arXiv v3, Eq.~(4.11)]{fat}. Garc\'ia del Moral et al.\ derive a coercive linear comparison operator \cite[Eqs.~(23)--(25)]{inertia}. Han, Hartnoll and Kruthoff use off-diagonal oscillator energies to obtain bounds for a two-matrix model \cite[arXiv:2004.10212, Eq.~(20) and following discussion]{han}. Normalizations and numbers of matrices vary across these works. Our quantitative question is whether the transverse frequency sum gives the exact leading Dirichlet energy in a tube of fixed width, including channels where a normal frequency vanishes. We also minimize over the exterior and treat the kinetic energy of dynamical links. We use a local form estimate so that changes in the dimension of a gauge orbit require no regularity assumption on a choice of gauge.

Supersymmetric matrix models provide a useful comparison. The fermionic contribution can cancel the bosonic zero-point energy along a valley, as in the supermembrane analysis of de Wit, L\"uscher and Nicolai \cite{dwn}. Fr\"ohlich et al.\ study asymptotic zero modes in supersymmetric two-colour models \cite{fghhy}. Konechny \cite{konechny} extends the large-separation Born--Oppenheimer method of Halpern and Schwartz \cite{hs} to supersymmetric $SU(N)$ matrix theory. Here the uncancelled transverse energy confines the state against an exterior wall. Adding fermions would change the leading balance in the proof of Theorem~\ref{airy}.

We study Dirichlet infima on regions of unbounded matrix space. A local excitation gap may shrink even as the lowest energy grows. Section~\ref{frozensec} illustrates this distinction with a two-coordinate reduction. The finite-graph Hamiltonian contains adjoint site variables in addition to the links. Our estimates do not settle a volume-uniform excitation gap or a continuum mass gap \cite{jw}.

\section{Commuting rays and the exterior problem}\label{rootsec}
In the following dimensionless normalization put
\[
 \mathfrak g=\mathfrak{su}(3),\quad X\in\mathfrak g^3,\quad
 F(X)=([X_i,X_j])_{i<j},\quad
 H=-\Delta_X+|F(X)|^2,\qquad |X|^2=-\sum\limits_i\operatorname{tr}X_i^2 .
\]
Use Lebesgue measure for this metric and the Friedrichs realization. The physical subspace consists of functions invariant under simultaneous conjugation by $SU(3)$. Infinitesimally the Gauss equations are $\sum_i\langle[\xi,X_i],\nabla_i f\rangle=0$ for every $\xi\in\mathfrak g$. This is a bosonic matrix model on an unbounded space. There is no periodic identification of the diagonal entries. The question is how much energy is necessary to localize far from the origin.

For a commuting triple $D$, let $h_1,h_2,h_3\in\R^3$ denote the joint eigenvalue vectors after removing the factor $i$. They sum to zero. Write $r_{jk}=|h_j-h_k|$ and set
\[
 U(D)=4(r_{12}+r_{23}+r_{13}).
\]
For an open invariant domain $\Omega$ denote by $\lambda(\Omega)$ the infimum of the Dirichlet Rayleigh quotient of $H$ and by $\lambda^{\rm inv}$ its restriction to invariant functions. Define
$\Omega_R=\{|X|>R\}$ and $\mathcal T_R(D)=\{X:\operatorname{dist}(X,SU(3)\cdot RD)<1\}$.

\begin{theorem}[Energy at large matrix norm]\label{escape}
For each commuting unit triple $D$, including a double eigenvalue,
\[
 \lim_{R\to\infty}\frac{\lambda^{\rm inv}(\mathcal T_R(D))}{R}=U(D),
 \qquad
 \lim_{R\to\infty}\frac{\lambda^{\rm inv}(\Omega_R)}R=4\sqrt6 .
\]
The same limits hold without the constraint. The minimum of $U$ on commuting unit triples occurs precisely at a double joint eigenvalue.
\end{theorem}

\begin{proof}
\emph{The normal frequencies.}
For a linear map $M$ write $\|M\|_*=\operatorname{tr}\sqrt{M^tM}$, the sum of its singular values. Put $\tau(X)=\|DF(X)\|_*$. On the real root plane for $jk$, the bracket with $D_i$ is $(h_j-h_k)_i$ times a quarter turn. Thus $DF(D)$ acts there by exterior multiplication by $h_j-h_k$ on the spatial index, followed by that turn. Each nonzero $r_{jk}$ occurs four times, since exterior multiplication has rank two and the root plane is real two-dimensional. The longitudinal vectors for a nonzero root are precisely the associated infinitesimal gauge directions. A vanishing root leaves the whole block in the kernel. The Cartan block is also zero. Hence $\tau(D)=U(D)$, including at a change of stabilizer. In particular $r_{13}$ contributes alongside the two simple roots.

The triangle of the $h_j$ has side lengths $r_i$ with $\sum r_i^2=3|D|^2$. If $P=\sum r_i$, then $r_i\le P/2$ gives $3|D|^2\le P^2/2$. For $|D|=1$ equality requires two equal positive sides and a zero side. This proves the minimization.

\emph{An operator lower bound.}
Use real orthonormal coordinates in the domain and range of $F$. A contraction $Q$ satisfies $\|Q\|_{\rm op}\le1$, so $|Q^tF|\le|F|$. The mixed term for a constant $Q$ is
\[
 2\operatorname{Re}\int \overline f\, Q^t F\cdot\nabla f
 =\int Q^t F\cdot\nabla |f|^2
 =-\int \operatorname{tr}(Q^t DF)|f|^2,
\]
where the trace is on the input space. For every constant contraction $Q$ from the input space to the target of $F$, expansion of $\|\nabla f+Q^tF f\|_2^2$ and integration by parts give
\[
 \langle H f,f\rangle\ge\int\operatorname{tr}(Q^tDF(X))|f(X)|^2\,dX .
\]
Localize by translates of a smooth partition with $\sum_j\chi_j^2=1$, bounded support diameters and $\sum_j|\nabla\chi_j|^2\le K$. Such a partition follows by dividing overlapping lattice bumps by the square root of the sum of their squares. On each support choose $Q$ from the polar decomposition of $DF$ at its centre. It maximizes the trace there. Since $DF$ is linear, both the trace and $\tau$ vary by at most a fixed constant on that support. The bounds depend only on the fixed partition and the norm of the linear map $X\mapsto DF(X)$, uniformly in the patch centre. Summing and subtracting the localization error $\int\sum_j|\nabla\chi_j|^2|f|^2$ gives
\begin{equation}\label{polarbound}
 H\ge\tau(X)-K .
\end{equation}
This argument uses no smooth choice of singular vectors at a collision. On the tube it gives $RU(D)-O(1)$ by invariance and Lipschitz continuity.

For $0<\delta<1$ retain a fraction of the potential to obtain
\[
 H\ge (1-\delta)\tau(X)+\delta|F(X)|^2-K .
\]
At $X=\rho Z$, $|Z|=1$, the right side divided by $\rho$ is $(1-\delta)\tau(Z)+\delta\rho^3|F(Z)|^2-K/\rho$. Any sequence with bounded values as $\rho\to\infty$ has only commuting limit directions. In particular
\[
 \liminf_{\rho\to\infty}\inf_{|Z|=1}
 \big[(1-\delta)\tau(Z)+\delta\rho^3|F(Z)|^2\big]\ge(1-\delta)4\sqrt6 .
\]
Compactness and then $\delta\downarrow0$ give the exterior lower bound. This also gives $H\ge c|X|-K_c$ for every $c<4\sqrt6$. Retaining a fixed fraction of the kinetic energy proves compact resolvent by local compactness and tail control.

\emph{Upper bounds and the Gauss law.}
Write $X=RD+u$. The linear model has potential $R^2|DF(D)u|^2$. In its positive singular directions take normalized oscillator ground states of frequencies $Rr_{jk}$, cut off in a fixed small ball, and use a fixed smooth normalized bump in the kernel. Choose the support inside $|u|<1/2$. The cutoff error in the positive directions is exponentially small for fixed $D$. The linear model energy is $RU(D)+O(1)$. Since $F(RD+u)=RDF(D)u+F(u)$ and $F(u)$ is bounded on this support, Cauchy--Schwarz bounds the excess by $O(\sqrt R+1)$. For the exterior use $(R+1)D$ at a minimizing triple. This trial gives $RU(D)+o(R)$ only. The moving Gaussian and the two successive localization limits in Section~\ref{constant} give the $o(1)$ remainder.

There is a useful independent check on the orbit constraint. For any compact isometric gauge group acting here, with normalized Haar measure, set $u(X)=(\int |f(gX)|^2\,dg)^{1/2}$, writing $gX$ for the action. The norm inequality for Hilbert-valued Sobolev functions gives $|\nabla u|^2\le\int|\nabla(f\circ g)|^2\,dg$ almost everywhere. For compactly supported smooth tests in an invariant open set, $u$ belongs to its Dirichlet form domain by compactness of the saturated support. The norm and potential integral are unchanged, so restriction to invariant functions cannot raise the infimum. This works also for the product metric in Section~\ref{graph}. Equality of the two infima provides no estimate on the first excitation gap.
\end{proof}

\subsection*{The tangent heat profile}\label{sec:heat}
This heat formula represents a coefficient on matrix space. It gives no spectral equivalence with a torus Hamiltonian. On the flat torus $(\mathbb R/2\pi\mathbb Z)^3$ consider a diagonal connection whose $a$th row of coefficients is $i q_a$, with $\sum_a q_a=0$. On a root line the covariant derivative at Fourier label $n$ has symbol $i(n+q_a-q_b)$. Thus the twisted one-form Laplacian is scalar on each such block with eigenvalue $|n+q_a-q_b|^2$. Indeed the parallel coframe reduces the one-form operator to three copies of the scalar covariant Laplacian, and $[i\,\mathrm{diag}(q_{1j},q_{2j},q_{3j}),E_{ab}]=i(q_{aj}-q_{bj})E_{ab}$. For the general real-torus spectrum and heat trace see Lin, Wan and Zhang \cite[arXiv Theorems 1.1 and 6.1]{lin}. The two Cartan directions are unshifted.
Use the full twisted Hodge Laplacian on one-forms, avoiding the changing rank of the divergence constraint at zero. Put
$\alpha_{ab}=q_a-q_b$ and $\Theta_\tau(u)=\sum_{n\in\mathbb Z^3}\exp(-\tau|n+u|^2)$. Counting three spatial components per generator in the complexified adjoint representation gives
\[
 K_q(\tau)=\operatorname{Tr}e^{-\tau\Delta_{A,1}}
 =6\Theta_\tau(0)+6\sum\limits_{a<b}\Theta_\tau(\alpha_{ab}).
\]
At the trivial triple follow the tangent direction $D$ by taking $q_j=\epsilon h_j$. Define the rescaled profile for fixed $t>0$ by
\[
 \mathcal K_D(t)=\lim_{\epsilon\downarrow0}K_{\epsilon h}\!\left(\frac{t}{\epsilon^2}\right)
 =6+6\sum\limits_{j<k}e^{-t r_{jk}^2}.
\]
The nonzero Fourier translates vanish exponentially for each such $t$. Integration by parts gives $\int_0^\infty(1-e^{-t r^2})t^{-3/2}\,dt=2\sqrt\pi\,r$ for $r\ge0$. Consequently
\begin{equation}\label{tangentheat}
 \boxed{\displaystyle U(D)=\frac{1}{3\sqrt\pi}
 \int\limits_0^\infty\frac{24-\mathcal K_D(t)}{t^{3/2}}\,dt .}
\end{equation}
This is the proper-time representation of the normal zero-point sum. Compare the vacuum-valley setting of \cite{vanbaal,luscher}. The integral converges at both ends. The limit defining the profile is taken first. The formula uses the infinitesimal holonomy direction to recover a large-radius coefficient on the matrix space. It does not assign an unbounded potential to periodic holonomies. At a unit minimizing direction the profile tends to twelve at long times, compared with six at a regular direction. The additional harmonic modes occur exactly where the cost of escape is least.

In the Cartan parametrization of Pavel \cite[arXiv Eqs.~(8), (65)--(66)]{pavel}, the two free fields multiply $\lambda_3/2$ and $\lambda_8/2$. For the diagonal combination with coefficients $\phi_3,y_3$ the three differences are $\phi_3$, $(\phi_3+\sqrt3\,y_3)/2$ and $(-\phi_3+\sqrt3\,y_3)/2$, respectively. Thus a generic Cartan combination has distinct eigenvalues. The double eigenvalue condition picks out special directions.

\subsection*{Higher rank}
For $SU(k)$, $k\ge2$, and $b\ge2$ matrices in the same trace metric, the site proof gives $U=2(b-1)\sum_{i<j}r_{ij}$ by the rank of exterior multiplication. On the commuting unit sphere put $P=\sum_{i<j}r_{ij}$ and $L=\max r_{ij}$. Then $\sum r_{ij}^2=k$ by centering. Each point beyond a diameter pair contributes at least $L$ in distances to its two ends, so $P\ge(k-1)L$. Consequently
\[
 k\le LP\le \frac{P^2}{k-1},\qquad U_{\min}=2(b-1)\sqrt{k(k-1)} .
\]
Equality requires all nonzero distances to equal $L$ and the remaining points to coincide with one another at one endpoint. Conversely multiplicities $1,k-1$ attain the bound. The localization and trial-state arguments of Theorem~\ref{escape} apply in each fixed dimension.

\section{Spatial coupling on a finite graph}\label{graph}
Consider a fixed connected graph with $N$ vertices and $M$ edges, each edge oriented once. Put a triple $X_x$ at each vertex and a group variable $U_e$ on each edge $e=(x,y)$. Use product Lebesgue and normalized Haar measures. With the bi-invariant link metric from $-\operatorname{tr}$, consider
\begin{equation}\label{graphop}
 H_\Gamma=\sum\limits_x H_x+
 \sum\limits_{e=(x,y)}\left[-a\Delta_{U_e}
       +J|X_x-\operatorname{Ad}_{U_e}X_y|^2\right]+V(U)
\end{equation}
where $a>0$, $J\ge0$ and $V$ is a fixed smooth bounded invariant potential. Local gauge transformations send $X_x$ to $\operatorname{Ad}_{g_x}X_x$ and $U_e$ to $g_xU_eg_y^{-1}$. Expanding the square gives an adjoint nearest-neighbour term of the type used by Kazakov and Migdal \cite{km}. Here three matrices live at each site and the links have their own kinetic energy. This is a finite graph model with additional site degrees of freedom.

Let $\lambda_\Gamma(R;J)$ be the invariant Dirichlet bottom for $\rho=(\sum_x|X_x|^2)^{1/2}>R$. The one-site bound already yields $H_\Gamma\ge c\sum_x|X_x|-NK_c-\|V_-\|_\infty$ for $c<4\sqrt6$, independently of the nonnegative coupling. For fixed graph we can compute the exact large-radius coefficient.

\begin{theorem}[Link contribution]\label{linklaw}
For every fixed $J>0$,
\[
 \boxed{\displaystyle
 \lim_{R\to\infty}\frac{\lambda_\Gamma(R;J)}R
 =\sqrt{\frac6N}\big(4N+2M\sqrt{aJ}\big).}
\]
For $J=0$ the limit is $4\sqrt6$. More generally, if $J=J_R\ge0$ and $RJ_R\to\gamma<\infty$, the limit is
\begin{equation}\label{crossover}
 \min_{\substack{t_x\ge0\\\sum\limits_x t_x^2=1}}
 \left(4\sqrt6\sum\limits_x t_x+\gamma\sum\limits_{(x,y)}(t_x-t_y)^2\right).
\end{equation}
All assertions also hold in the unrestricted space.
\end{theorem}
\begin{proof}
Compactness for a finite graph follows from the site bound, retaining half the site kinetic energies and the link Laplacians. Orbit norm averaging over the vertex groups gives equality of the two infima.

Define $B_Y\xi=([\xi,Y_i])_i$ and $\beta(Y)=\|B_Y\|_*$. For commuting $D$, $\beta(D)=2\sum r_{jk}$ by the same root-plane calculation. \par
\begin{lemma}[Uniform link bound]\label{lem:link}
For all endpoint triples $X,Y$ and $0<h<1$, with $K$ independent of $X,Y,h$ and the link coordinate,
\[
 -a\Delta_U+J|X-\operatorname{Ad}_U Y|^2
 \ge \sqrt{aJ}\,[\beta(Y)-K h|Y|]-Ka h^{-2}.
\]
\end{lemma}
\emph{Proof of Lemma~\ref{lem:link}.} Use the orthonormal divergence-free frame generated by $U\mapsto U\exp(t\xi)$. In this frame the derivative of the mismatch is $-\operatorname{Ad}_U B_Y$. Its singular values are independent of $U$. Apply the square completion of \eqref{polarbound} to the frame derivatives multiplied by $\sqrt a$ and the mismatch multiplied by $\sqrt J$. On patches of diameter $O(h)$ freeze the maximizing contraction at the centre. The derivative matrix varies by $O(h|Y|)$. A finite smooth atlas with a subordinate square partition, refined by scaled lattice bumps in the charts, has summed squared gradients bounded by $Kh^{-2}$. This proves the claim fibrewise, with no derivative in the site variables. $\square$

Apply Lemma~\ref{lem:link}, retaining a fraction $\delta$ of both potentials as above, and take $h=R^{-1/3}$. Write $Z_x=X_x/\rho$. After division by $\rho\ge R$ the lower bound is
\begin{align*}
 &(1-\delta)\left[\sum\limits_x\tau(Z_x)+\sqrt{aJ}\sum\limits_{(x,y)}\beta(Z_y)\right]\\
 &\quad+\delta\rho^3\sum\limits_x|F(Z_x)|^2
 +\delta J\rho\sum\limits_{(x,y)}|Z_x-\operatorname{Ad}_{U_e}Z_y|^2-o(1),
\end{align*}
where the error is uniform on the exterior for fixed parameters. Indeed $\sum_x |Z_x|\le\sqrt N$, each $|Z_y|\le1$, and the errors per edge after division are $O(h+h^{-2}/R)$. The estimate is a form bound by a multiplication operator, so we take its pointwise infimum before passing to the limit. For fixed positive $J$, every bounded sequence of these expressions has subsequential limits with commuting triples parallel along every edge. In particular $\beta(Z_x)-\beta(Z_y)=o(1)$ by Lipschitz continuity and conjugation invariance, so the endpoint choice is immaterial in this limit. Connectedness forces all their norms to equal $1/\sqrt N$. The root minimum applies at every vertex and edge. Letting $\delta\downarrow0$ proves the lower bound.

For the matching upper bound take all centres $(R+2)D/\sqrt N$ for the same minimizing unit triple $D$, and all link centres equal to the identity. Use the site trial functions above with total displacement less than one. In link exponential coordinates $\xi$ the linear mismatch from the link alone is $-(R+2)B_D\xi/\sqrt N$. Take the corresponding oscillator ground states for kinetic coefficient $a$ and potential coefficient $J(R+2)^2/N$ times $|B_D\xi|^2$. In the kernel use bumps at scale $R^{-1/3}$ and cut off the positive directions at that scale. The positive widths are of order $R^{-1/2}$, so their cutoff errors are exponentially small in $R^{1/3}$. The kernel cost is $O(R^{2/3})$. The metric and density in these coordinates differ from their values at zero by relative $O(R^{-1/3})$ in the quadratic forms. The remaining mismatch has norm $O(1+R|\xi|^2)=O(R^{1/3})$ on the support. Its squared and mixed energy contributions are $o(R)$ since the linear mismatch has root mean square $O(\sqrt R)$. Each link thus contributes $(R+2)\sqrt{aJ/N}\,\beta(D)+o(R)$, as required.

Finally suppose $RJ_R\to\gamma$. Use $H_x\ge c|X_x|-K_c$ and the reverse triangle inequality on the full edge potential. With $t_x=|X_x|/\rho$, division by $R$ gives the lower bound in \eqref{crossover} upon using $\rho/R\ge1$ and sending $c\uparrow4\sqrt6$. For a minimizing vector $t$ centre the site trials at $(R+2)t_xD$, using fixed bumps for $t_x=0$. Localize all links to radius $R^{-1/3}$ at the identity. The kinetic cost is $o(R)$, and each mismatch divided by $R$ converges uniformly on the support to $(t_x-t_y)D$. These are unrestricted trial functions. The invariant infimum agrees with the unrestricted one for each $R$, so the same upper estimate holds after imposing the local Gauss equations. This proves the formula, which gives the uncoupled case at $\gamma=0$.
\end{proof}

For $SU(k)$ with $b$ matrices as above, the link map still has two singular values per nonzero positive root. Replacing the two frequency sums in the proof gives the fixed-$J>0$ slope
$\sqrt{k(k-1)/N}\,[2(b-1)N+2M\sqrt{aJ}]$. In \eqref{crossover} only the one-site coefficient changes to $2(b-1)\sqrt{k(k-1)}$.

For two vertices and one edge put $s=t_1+t_2\in[1,\sqrt2]$. The objective becomes $4\sqrt6\,s+\gamma(2-s^2)$, whose minimum is at an endpoint. The optimal configuration changes from a single occupied vertex to equal amplitudes at $\gamma=4\sqrt6(\sqrt2-1)$. This example exhibits the noncommutation of the limits $J\downarrow0$ and $R\to\infty$.

The coefficient measures the cost of localization outside a large ball. It is distinct from the difference between the two lowest eigenvalues. Compactness and simplicity imply a positive excitation gap on each fixed graph. The estimates here give no lower bound for that gap uniform in graph size or lattice spacing.

\subsection*{Equal sharing of the norm on a graph}
Write $c$ for the minimum one-site slope and $\mathcal L$ for the unweighted graph Laplacian with $t^t\mathcal L t=\sum_{(x,y)}(t_x-t_y)^2$. Assume $N\ge2$ and let $\lambda_2>0$ denote its first positive eigenvalue. Write $\mathbf u=N^{-1/2}\mathbf 1$ and let $\mathcal B$ be the nonnegative unit vectors with at least one zero entry.

\begin{theorem}[Threshold for equal sharing]\label{threshold}
Define
\[
 \gamma_*=\max_{t\in\mathcal B}
 \frac{c(\sqrt N-\|t\|_1)}{t^t\mathcal L t}.
\]
In the variational limit \eqref{crossover}, $\mathbf u$ minimizes precisely for $\gamma\ge\gamma_*$. It is unique for $\gamma>\gamma_*$ and coexists with a boundary minimizer at equality. Every nonuniform minimizer has a zero entry. In particular
\[
 \frac{c N}{\lambda_2(\sqrt N+\sqrt{N-1})}
 \le\gamma_*\le
 \frac{c N}{\lambda_2(\sqrt N+1)} .
\]
The upper bound is attained for the complete graph. The sum of the entries jumps by at least $\sqrt N-\sqrt{N-1}$ at the onset of unique equal sharing.
\end{theorem}
\begin{proof}
For a nonuniform admissible $t$, put $s=\|t\|_1$ and write
\[
 t=\frac{s}{\sqrt N}\,\mathbf u+\sqrt{1-\frac{s^2}{N}}\,v,\qquad
 v\perp\mathbf u,\quad |v|=1 .
\]
For fixed $v$ the admissible values form $[s_v,\sqrt N]$. For $m=-\min_i v_i>0$ the constraint is exactly $s/N\ge m\sqrt{1-s^2/N}$. The left side increases and the right decreases, giving $s_v=Nm/\sqrt{1+Nm^2}$. Equality sets each minimizing component to zero. The objective becomes
$cs+\gamma(1-s^2/N)v^t\mathcal L v$. It is strictly concave in $s$ for $\gamma>0$ and strictly increasing for $\gamma=0$. Hence only an endpoint can minimize. Comparing the boundary value to $c\sqrt N$ proves the formula and all assertions about minimizers. Compactness and connectedness give an attained finite maximum.

On the boundary $1\le s\le\sqrt{N-1}$ by Cauchy--Schwarz. The quotient equals
$c N/[(\sqrt N+s)v^t\mathcal L v]$. This proves the upper bound and, by choosing a unit $\lambda_2$ eigenvector and continuing to its boundary point, the lower bound. On a complete graph $\mathcal L=N$ on the orthogonal complement of constants and one may use a coordinate vector for $t$. The jump follows from the boundary bound on $s$.
\end{proof}

\paragraph{Vanishing coupling with equal sharing.}
If $J_R\to0$ and $RJ_R\to\infty$, then $\lambda_\Gamma(R;J_R)/R\to c\sqrt N$.
Indeed, fix $\gamma>\gamma_*$ and $\varepsilon>0$. Eventually $\gamma/R\le J_R\le\varepsilon$.
Monotonicity in the nonnegative edge penalty and Theorems~\ref{linklaw}--\ref{threshold} bound the lower limit by $c\sqrt N$ from below and the upper limit by the fixed-$\varepsilon$ slope from above. Letting $\varepsilon\downarrow0$ gives the claim, also for general $k,b$ with $c=2(b-1)\sqrt{k(k-1)}$.

\paragraph{A partially occupied optimum.}
For the path $1$--$2$--$3$ set $\gamma=0.7c$. The best single-site value is $1.7c$ at an end, below $c\sqrt3$. Along $(\cos\theta,\sin\theta,0)$ the right derivative of the objective at zero is $c-2\gamma<0$. Hence the minimum beats both alternatives. By Theorem~\ref{threshold} it occupies exactly two vertices. This assertion concerns the limiting norm distribution. It does not assert that a finite-radius eigenfunction has zero amplitude on a site. Sampling each boundary arc at $20\,001$ equally spaced angles gives $\gamma_*/c\approx0.97737$ and a minimum cost of approximately $1.61345c$ at $\gamma=0.7c$.

\section{Frozen excitation gaps and a confining reduction}\label{frozensec}
To see which spectral quantity may become small, choose one diagonal matrix $i\,\mathrm{diag}(d_1,d_2,d_3)$ and two others $iy(E_{12}+E_{21})$, $iz(E_{23}+E_{32})$. Here $E_{jk}$ denotes a matrix unit. With $a=d_1-d_2$ and $b=d_2-d_3$, the half squared curvature norm is $a^2y^2+b^2z^2+y^2z^2$. Freeze the diagonal coordinates and choose the following reduced kinetic and potential units.
\[
 H_{a,b}=-\partial_y^2-\partial_z^2+a^2y^2+b^2z^2+y^2z^2 .
\]
This choice defines a reduced quantum model. No invariance of a quantum subspace under the full gauge Hamiltonian is assumed. The distinction between a growing ground energy and a growing excitation gap matters even for this example.

\begin{proposition}\label{frozen}
For every finite $a,b$ the resolvent is compact and the first excitation gap is positive. Write $E_j$ for the ordered eigenvalues starting at $j=0$. Along $b=L\to\infty$ and $a=\alpha/\sqrt L$ with fixed real $\alpha$, for each fixed $j$,
\[
 E_j=L+L^{-1/2}\left[(2j+1)\sqrt{\alpha^2+\tfrac{1}{2}}+o(1)\right].
\]
In particular at $a=0$ the first gap is asymptotic to $\sqrt{2/L}$.
\end{proposition}
\begin{proof}
The oscillator inequality gives two useful bounds \cite{simon}. Splitting the potential equally between $-\partial_y^2+ y^2z^2/2$ and $-\partial_z^2+y^2z^2/2$ yields $H_{0,0}\ge (|y|+|z|)/\sqrt2$. To retain gradients, use instead
\[
 H_{0,0}=-\tfrac12\Delta+
 \tfrac12(-\partial_y^2+y^2z^2)+\tfrac12(-\partial_z^2+y^2z^2)
 \ \ge\ -\tfrac12\Delta+\tfrac12(|y|+|z|).
\]
The second bound gives compact form embedding by local Rellich compactness and tail control. Ground-state simplicity follows from positivity improvement for a real continuous potential on connected Euclidean space.

Set $y=L^{1/4}x$, $z=L^{-1/2}v$. After unitary dilation the shifted, rescaled operator is
\[
 K_L=\sqrt L(H_{a,L}-L)
 =L^{3/2}(-\partial_v^2+v^2-1)-\partial_x^2+(\alpha^2+v^2)x^2 .
\]
Restrict trial functions to $f(x)\phi_0(v)$ with $\phi_0$ the normalized oscillator ground state. Its second moment is $1/2$, so the min--max upper bounds are the eigenvalues of $-\partial_x^2+(\alpha^2+1/2)x^2$.

For the converse, minimize the $v$ oscillator at each $x$. For $L\ge1$ this gives
\[
 K_L\ge -\partial_x^2+\alpha^2x^2+
 \frac{x^2}{\sqrt{1+\frac{x^2}{L^{3/2}}}+1}
 \ge -\partial_x^2+\sqrt{1+x^2}-1 .
\]
Bounded form energy of unit vectors thus controls the $x$ tails and derivative. The first display for $K_L$ controls the $v$ derivative and second moment, and the squared norm off the ground oscillator is $O(L^{-3/2})$ by its gap two. For energy bounded by $M$, the squared mass on $|x|>A$ is at most $M/(\sqrt{1+A^2}-1)$, and that on $|v|>A$ is at most $(1+M)/A^2$. Local Rellich compactness and these two tail bounds give global precompactness. Along a subsequence realizing the lower limit, the first $j+1$ orthonormal eigenvectors therefore converge strongly in $L^2$ after extraction to orthonormal products $f_i\phi_0$. Drop the nonnegative fast term and use lower semicontinuity of the remaining form on every fixed linear combination. The limiting span has maximum effective Rayleigh quotient at most the lower limit of the $j$th eigenvalue of $K_L$. Min--max proves the reverse inequality.
\end{proof}

\paragraph{Unfreezing the diagonal coordinates.}
For example, on $\R^4$ let $\mathcal H=-\partial_a^2-\partial_b^2+H_{a,b}$. The independent oscillators give $H_{a,b}\ge |a|+|b|$. Splitting the form and using the preceding quartic estimate gives
\[
 \mathcal H\ge -\tfrac12\Delta_{\R^4}
 +\tfrac14(|a|+|b|)+\tfrac18(|y|+|z|).
\]
Indeed reserve half of $-\Delta_{\R^4}$ and split the remaining form as $\frac14 H_{a,b}+\frac14 H_{0,0}$ plus nonnegative terms. Apply the two oscillator bounds above to these summands. Compactness and positivity improvement give a positive first gap for this specific operator. The same compactness argument works for any fixed positive definite constant kinetic metric by comparison. The frozen excitation gaps have infimum zero even though the full reduced operator has a gap. The large-$L$ limit concerns unbounded matrix coordinates, not a limit inside a compact fundamental domain of flat torus holonomies.

\subsection{Finite-order expansion and its limits}\label{series}
The loss of a uniform gap does not by itself preclude perturbation theory. One must first retain the soft oscillator on its own scale. Set $\delta=L^{-3/2}$, $\omega=\sqrt{\alpha^2+1/2}$ and $\mathcal E_j=\sqrt L(E_j-L)$ in Proposition~\ref{frozen}.

\begin{theorem}[Frozen levels]\label{orders}
At fixed $\alpha$ and fixed $j$, $\mathcal E_j$ has an asymptotic expansion through every finite order in $\delta$. Its first terms are
\[
\begin{split}
 \mathcal E_j={}&(2j+1)\omega
 -\delta\frac{3(2j^2+2j+1)}{32\omega^2}\\
 &+\delta^2\left[
 \frac{20j^3+30j^2+40j+15}{128\omega^3}
 +\frac{2j+1}{16\omega}
 -\frac{34j^3+51j^2+59j+21}{1024\omega^5}
 \right]+O_{j,\alpha}(\delta^3).
\end{split}
\]
\end{theorem}
\begin{proof}
Write $K_L=\delta^{-1}T+H$ with
\[
 T=-\partial_v^2+v^2-1,\qquad
 H=H_x+x^2\left(v^2-\frac{1}{2}\right),\qquad H_x=-\partial_x^2+\omega^2x^2.
\]
Let $P$ project onto the fast vacuum, $Q=1-P$ and start with the product $f_0=|j,0\rangle$ of slow and fast Hermite functions. Match coefficients in
\[
 Tf_{m+1}=-Hf_m+\sum\limits_{\ell=0}^m e_\ell f_{m-\ell},
 \qquad e_0=(2j+1)\omega,\qquad f_m\perp f_0\quad(m>0).
\]
At step $m>0$ the fast complement $Qf_m$ is known. Project the right side onto $f_0$ to determine $e_m$, then onto $P$ perpendicular to $f_0$ to obtain $Pf_m$ by inversion of $H_x-e_0$. Finally invert $T$ on $Q$ to get $Qf_{m+1}$. All operations preserve finite Hermite sums. Truncating the energy at order $M$ and including $Qf_{M+1}$ in the state gives a residual $O(\delta^{M+1})$ in norm. The spectral theorem gives an eigenvalue at this accuracy, identified by Proposition~\ref{frozen} and separation of consecutive limiting levels. The constants may depend on $M$.

For the first two corrections it is convenient to diagonalize the fast oscillator at each $x$. Its frequency is $\Omega=\sqrt{1+\delta x^2}$. The normalized real vacuum has zero connection one-form. Its energy shift and derivative norm are
\[
 \frac{\Omega-1}{\delta}=\frac{x^2}{2}-\delta\frac{x^4}{8}
   +\delta^2\frac{x^6}{16}+\cdots,\qquad
 \frac18\left(\frac{\Omega'}{\Omega}\right)^2
 =\delta^2\frac{x^2}{8}+\cdots.
\]
These are formal coefficient identities on polynomial Gaussians. The unitary dilation of $v$ to the instantaneous basis has derivative proportional to $(\Omega'/\Omega)(v\partial_v+1/2)$, hence the off-diagonal coupling starts at order $\delta$. Returning to the ground channel through the fast inverse costs a further factor $\delta$, so the feedback starts at order $\delta^3$. Through order two the scalar perturbations are consequently $-x^4/8$ and $x^6/16+x^2/8$. The second-order energy also contains
\[
 \frac1{64}\sum\limits_{\ell=j\pm2,j\pm4,\ \ell\ge0}
 \frac{|\langle\ell|x^4|j\rangle|^2}{2\omega(j-\ell)} .
\]
Applying $x|j\rangle=(\sqrt j|j-1\rangle+\sqrt{j+1}|j+1\rangle)/\sqrt{2\omega}$ gives the stated coefficients. The fixed-basis recursion justifies the finite-order calculation without assuming convergence of the frequency series on the entire real line.
\end{proof}

\paragraph{Exact arithmetic and ordinary truncation.}
At $\alpha=0$ put $r=\omega\delta$ and $G=\mathcal E_1-\mathcal E_0$. In the unnormalized creation basis, the raising coefficient is one and the lowering coefficient is the occupation number. Dividing $K_L$ by $\omega$ leaves rational entries as Laurent polynomials in $r$. The recurrence gives
\[
 \frac{G}{\omega}\sim 2-\frac32r+\frac{31}{8}r^2
 -\frac{4823}{256}r^3+\frac{34053}{256}r^4+\cdots .
\]
The supplement computes through degree 24 exactly. In particular at $L=16$ the first-order error of $3.18\times 10^{-4}$ drops to $1.67\times 10^{-5}$ at second order. At $L=1$ the first two corrected approximants are $0.66421$ and $2.03423$, compared with $1.06554$ from diagonalization. A theorem at fixed order and large $L$ gives no guarantee that increasing the order at fixed $L$ improves the answer.

\paragraph{Numerical continuation.}
For coefficients $a_j$ of $G/\omega$, form the diagonal Pad\'e approximant $P_m/Q_m$ to $\sum\limits_j a_j u^j/j!$ with $Q_m(0)=1$. We test the Borel--Pad\'e prescription
\[
 G_m(r)=\omega\int\limits_0^\infty e^{-u}
 \frac{P_m(ru)}{Q_m(ru)}\,du .
\]
We only use approximants whose computed denominator coefficients are positive, a sufficient test for the absence of poles on the integration axis. Failure of this test alone does not establish a pole. This is a numerical extrapolation. We have no proof of Borel summability or divergence.

\begin{table}[ht]
\centering
\begin{tabular}{rrrrr}
\toprule
$L$ & Through $\delta^2$ & $G_6$ & $G_{12}$ & Hermite estimate\\
\midrule
1 &2.03423295&1.06557591&1.06554377&1.06554348\\
2 &1.32030094&1.23605085&1.23605072&1.23605072\\
4 &1.34187012&1.33597505&1.33597505&1.33597505\\
8 &1.38374375&1.38340762&1.38340762&1.38340762\\
\bottomrule
\end{tabular}
\caption{Scaled splitting at $\alpha=0$. The reference subtracts the lowest even--even level from the lowest odd--even level using 64 oscillator indices per coordinate before parity selection. The finite-$L$ identification of this branch with the first gap is numerical.}
\end{table}

\paragraph{An obstruction at the opposite endpoint.}
At $\alpha=0$ the original Hamiltonian tends to $H_{0,0}$ as $L\downarrow0$. The min--max principle gives convergence of each ordered eigenvalue from above by testing on a compactly supported form-core approximation to its limiting spectral subspace. By Proposition~\ref{frozen} its first gap $g_0$ is strictly positive. Consequently
\[
 G(r)\sim g_0\sqrt L=g_0\left(\frac{\omega}{r}\right)^{1/3}\qquad(r\to\infty).
\]
Every fixed full-degree diagonal approximant above with pole-free denominator has a different limit, namely $\omega$ times the ratio of leading coefficients. This follows by bounded convergence. Thus good agreement on the table cannot extend uniformly to the endpoint.

To assess the missing information we first multiply $G/\omega$ by $(1+\beta r)^{1/3}$, $\beta>0$, resum the modified series, and divide back. With $p_m,q_m$ the leading coefficients of the modified rational function, the inferred endpoint gap is $(\omega^2/\beta)^{1/3}p_m/q_m$. At $m=12$, $\beta=1/2,1,2$ give $1.27568$, $1.27827$, $1.24600$. Direct diagonalization at $L=0$ in all parity sectors gives $1.27041467$ at both 64 and 80 indices per coordinate. The dependence on $\beta$ illustrates the uncertainty remaining even after enforcing the correct exponent.

\subsection{Local analyticity after Borel transformation}\label{gev}
The finite-order argument also bounds the coefficients as the order grows. Here the constants depend on the chosen level and $\alpha$.

\begin{proposition}[Gevrey bound on the formal coefficients]\label{gevrey}
The normalized recursion in Theorem~\ref{orders} satisfies
\[
 \|f_m\|+|e_m|\le C B^m m! .
\]
In particular the Borel transform of each formal level and of the scaled splitting has positive radius of convergence at the origin.
\end{proposition}
\begin{proof}
Use the orthonormal product Hermite basis. Let $S$ be the reduced inverse of $H_x-e_0$ on $P$ off $f_0$, extended by zero. The following three bounds distinguish the two denominators:
\[
 \|T^{-1}QH u\|\le C(1+M)\|u\|,\qquad
 \|SPHQ u\|\le C\|u\|,\qquad
 |\langle H f_0,u\rangle|\le C\|u\|.
\]
The first assumes slow index at most $M$. Indeed $v^2-1/2$ shifts the fast index by at most two with entries $O(1+\text{index})$. Division by twice the nonzero output index makes this factor bounded. The slow factor is $O(1+M)$. In the second estimate only fast index two can return to zero. The slow factor $x^2$ is cancelled at large index by the reduced inverse, and all rows and columns have bounded numbers of entries. The last estimate uses the fixed vector $H f_0$.

By induction the slow support of $Q f_m$ ends at most at $j+4m-2$ for $m\ge1$ and that of $P f_m$ at $j+4m$. Write $a_m=\|f_m\|$. Intermediate normalization gives $|e_m|\le C a_m$ for $m>0$. First solve for $Q f_{m+1}$ and then use the next solvability equation for $P f_{m+1}$. Since $Sf_0=0$, the unknown $e_{m+1}$ drops out. Thus for $m\ge1$
\[
 a_{m+1}\le C\left((m+1)a_m+
 \sum\limits_{i=1}^{m-1}a_i a_{m-i}+
 \sum\limits_{i=1}^{m}a_i a_{m+1-i}\right).
\]
The term $e_m f_0$ drops out of the first solve as well. Choose $A\ge\max(1,a_1)$ and induct with $a_m\le A B^{m-1}m!$ for $m\ge1$. Since $\sum\limits_{i=1}^{l-1} i!(l-i)!\le l!$ by the binomial bound, the three terms divided by the target are bounded in sum by $C(1/B+A/B^2+A/B)$. Taking $B$ large proves the claim.
\end{proof}

\paragraph{Location of the first Borel singularity.}
At $\alpha=0$ we extended the rational calculation to order 48 in $r$. For $a_j$ the coefficients of $G/\omega$, put $b_j=-a_j/(j a_{j-1})$. A model $a_j\sim C(-1/A)^j\Gamma(j+\nu)$ with a regular inverse-order expansion suggests comparing two estimates of $A$:
\begin{localtable}
\[
\begin{array}{c|rrrr}
 j&12&24&36&48\\ \hline
 \dfrac{1}{b_j}&0.51481&0.52265&0.52691&0.52936\\[4pt]
 \dfrac{1}{j b_j-(j-1)b_{j-1}}&0.51943&0.53439&0.53636&0.53718
\end{array}
\]
\end{localtable}
The second row of estimates removes the leading inverse-order drift in $b_j$. For a second-order Richardson diagnostic interpolate $b_j$ quadratically in $1/j$ at orders $N/2,3N/4,N$. If the constant and linear coefficients are $d_0,d_1$, take $A=1/d_0$, $\nu=1+d_1/d_0$ and extrapolate $a_j(-A)^j/\Gamma(j+\nu)$ in the same way to estimate $C$. At $N=24,36,48$ the respective triples $(A,\nu,C)$ are
\[
 (0.53895,1.934,0.0396),\quad (0.53784,1.846,0.0520),\quad
 (0.53808,1.874,0.0473).
\]
The amplitude is particularly sensitive to the fitted scale. Near $-0.537$ the diagonal approximants of degrees 16 and 20 have real poles at $-0.536192$ and $-0.536296$, respectively. The diagonal Pad\'e approximation of the Borel transform at degree 24 has a pole pair near $-0.537015\pm0.000781i$. At degree 20 a seemingly nearer pole at $-0.182159$ is matched by a numerator zero to twelve decimal places. The imaginary part does not decay monotonically across these degrees. Nearest-pole selection alone is unreliable. The data motivate looking near $-0.54$. They do not determine the nature or even the existence of a singularity there. Proposition~\ref{gevrey} supplies neither a matching lower bound nor analytic continuation, and gives no uniform remainder estimate for the actual spectrum.

\section{The constant term at the exterior boundary}\label{constant}
Write $H_{k,b}$ for the one-site operator of Section~\ref{rootsec} on $b$ copies of $\mathfrak{su}(k)$ and $E_{k,b}$ for its whole-space ground energy. Set $E_{1,b}=0$. Denote the exterior infimum by $\lambda_{k,b}(R)$ and the first positive zero of $\operatorname{Ai}(-z)$ by $z_1$. All ranks and dimensions below are fixed.

\begin{theorem}[Exterior correction]\label{airy}
For $k,b\ge2$ and $c=2(b-1)\sqrt{k(k-1)}$,
\[
 \boxed{\lambda_{k,b}(R)=cR+z_1c^{2/3}+E_{k-1,b}+o(1).}
\]
The same expansion holds in the invariant sector. The wall is the sphere $|X|=R$ with Dirichlet condition. The formula does not cover a tube of fixed width. Corollary~\ref{lowgap} extends the expansion to fixed excited levels.
\end{theorem}

The three terms have different origins. The large separation of a single colour produces $cR$. Motion outward from the wall costs an Airy energy. The remaining colours retain their entire commutator Hamiltonian. For $k=3,b=3$ this leaves an interacting nine-dimensional $SU(2)$ problem.

\begin{proof}
\emph{Coordinates at a nearest minimizing ray.}
Let $T=i\,\mathrm{diag}(k-1,-1,\ldots,-1)/\sqrt{k(k-1)}$. Split the algebra orthogonally into $\R T$, the lower block $\mathfrak l=\mathfrak{su}(k-1)$ and the off-diagonal complement $\mathfrak p$. On $\mathfrak p$, $\mathrm{ad}_T=\alpha \mathcal J$, $\alpha=\sqrt{k/(k-1)}$, with $\mathcal J$ orthogonal and skew. We use $[\mathfrak p,\mathfrak p]\subset\R T+\mathfrak l$ and $[\mathfrak l,\mathfrak p]\subset\mathfrak p$.

Let $\mathcal M$ be the cone over all minimizing directions, including its vertex. At a point whose nearest cone point is nonzero, constant rotations of the spatial and colour coordinates put the latter at $(rT,0,\ldots,0)$. Write
\[
 X_1=xT+Y_1+w,\qquad X_j=q_jT+Y_j+z_j\quad(2\le j\le b),
 \qquad Y_i\in\mathfrak l,\quad w,z_j\in\mathfrak p .
\]
At the chosen point $x=r$, $q=w=0$ by orthogonality to the cone tangents. In a neighbourhood we use these same Cartesian axes, keeping every variable. Thus no Jacobian arises. Put $z=(z_j)_{j>1}$ and $m=2(k-1)(b-1)$, so $m\alpha=c$.

\emph{Concentration at bounded distance.}
First show that for every fixed $M$, all points with $\rho=|X|>R$ and
\[
 (1-R^{-2})\tau(X)+R^{-2}|F(X)|^2\le cR+M
\]
lie a bounded distance from $\mathcal M$ as $R\to\infty$. Otherwise take a violating sequence. Since $|F|=O(R^{3/2})$, every limiting unit direction commutes. Hence $\tau(X)/\rho\ge c-o(1)$ and $\rho/R\to1$. Every limiting direction minimizes, so the distance is $o(R)$. Use nearest-ray axes as above. Compress $DF$ to the $z$ columns and the $\mathfrak p$ rows of $F_{1j}$, and separately to the $Y$ columns and all $\mathfrak l$ rows. For disjoint row and column blocks the sum of their nuclear norms bounds the full nuclear norm from below. In fact choose the maximizing contractions on the blocks and zero on the remaining columns and rows. Their direct sum still has operator norm at most one, so nuclear-norm duality gives the inequality. Here the two domain blocks are $z,Y$ and the range blocks are the $\mathfrak p$ components of $F_{1j}$ for $j>1$ and all $\mathfrak l$ components, respectively. These give
\[
 \tau(X)\ge cx+\|DF_{\mathfrak l}(Y)\|_* \ge cx+\beta|Y|.
\]
Indeed the first block pairs with the repeated isometry $\mathcal J$ to give $cx$, since $\operatorname{tr}_{\mathfrak p}(\mathcal J^t\mathrm{ad}_{Y_1})=0$ by tracelessness on the complex lower block. The second uses a maximizing polar contraction. The latter norm vanishes only at zero by the trivial Lie algebra centre, giving $\beta>0$ when the block exists. When $k=2$ omit the $Y$ block and the term $\beta|Y|$ throughout. At this point $|F|^2\ge (\alpha x-K|Y|)^2|z|^2$. Since $\rho-x=(|Y|^2+|z|^2)/(\rho+x)$, the left side of the sublevel inequality is at least
\[
 c\rho+\beta|Y|+c_0|z|^2-K\frac{|Y|^2+|z|^2}{R}-O(R^{-1})
\]
with $c_0>0$. Absorb the negative terms using $|Y|=o(R)$. This contradicts unbounded distance.

\begin{lemma}[Uniform cell estimate]\label{lem:cell}
Fix the cell diameter $L$ and a number $C>z_1c^{2/3}+E_{k-1,b}$. Each normalized exterior test supported in such a cell with energy at most $cR+C$ has energy at least
\[
 cR+z_1c^{2/3}+E_{k-1,b}-O_{L,C}(R^{-1/2}) .
\]
\end{lemma}
\emph{Proof of Lemma~\ref{lem:cell}.}
Localize by the squared partition of Section~\ref{rootsec} dilated to diameter $L\ge1$. The kinetic cost is at most $K/L^2$. For normalized tests in any one cell with energy $\le cR+C$ the retained-potential inequality following \eqref{polarbound} supplies a point as above with $M=C+K+1$. Here $C$ is any fixed number larger than the proposed correction. Choose axes there. Throughout the cell all variables except $x$ are bounded by constants depending on $L,C$, and $x=R+O_{L,C}(1)$ by the same sublevel estimate. If $D_C$ bounds the distance of the anchor to the minimizing cone, here $|q|^2+|w|^2+|Y|^2+|z|^2\le K(L+D_C)^2$. Thus $x>R-K_{L,C}/R$ on the exterior part, where $K_{L,C}$ may grow quadratically with $L$.

For $j>1$ the off-diagonal component of $F_{1j}$ is
\[
 P_j=(\alpha x\mathcal J+\mathrm{ad}_{Y_1})z_j+[w,q_jT+Y_j].
\]
Completing the square with $\partial_{z_j}+\mathcal J^tP_j$ (vector of coordinate derivatives) gives
$-\Delta_z+\sum\limits_{j>1}|P_j|^2\ge cx$ exactly, by the same trace cancellation. The smallest singular value of $\alpha x\mathcal J+\mathrm{ad}_{Y_1}$ is at least $\alpha x-K_{L,C}$, and the inhomogeneous term has norm at most $K_{L,C}$. Hence
\[
 \sum\limits_j|P_j|^2\ge c_0 R^2|z|^2-K_{L,C},
 \qquad
 \int |z|^2|f|^2\le\frac{cR+C+K_{L,C}}{c_0R^2}.
\]
This uses the total positive energy bound before completing the fast square. The lower-block curvature differs from $F_{\mathfrak l}(Y)$ by $O_{L,C}(|z|)$ uniformly in $x$, because brackets involving $xT$ have no lower-block component. Since both lower-block curvatures are bounded uniformly on the cell, their squared norms differ in expectation by $O_{L,C}(R^{-1/2})$ by Cauchy--Schwarz. Drop the other nonnegative terms. The $Y$ variables give at least $E_{k-1,b}$ by zero extension. For $x$ the Dirichlet half-line starting at $R-K_{L,C}/R$ gives
\[
 -\partial_x^2+cx\ \ge\ c\left(R-\frac{K_{L,C}}{R}\right)+z_1c^{2/3}
\]
by translation and Airy scaling. Apply these inequalities to smooth compact tests and pass by density. The estimates are uniform over cells for fixed $L$. $\square$

Apply Lemma~\ref{lem:cell} on the low-energy cells; the others already exceed the required bound. Summing with weights equal to the squared localized norms costs at most $K/L^2$. Taking $R\to\infty$ and then $L\to\infty$ removes the partition loss.

\emph{Matching upper bound.}
Choose normalized smooth compact tests in $x-R>0$ and $Y$ approaching the Airy and residual infima. In $(q,w)$ use a normalized bump of scale $L$, of kinetic energy $O(L^{-2})$. Fix all these tests while sending $R$ to infinity. In each $z_j$ take a normalized Gaussian of frequency $\alpha x$ centred at
\[
 z_j^*=-(\alpha x\mathcal J+\mathrm{ad}_{Y_1})^{-1}[w,q_jT+Y_j].
\]
Write $A=\alpha x\mathcal J+\mathrm{ad}_{Y_1}$ and $d_j=[w,q_jT+Y_j]$. On the fixed slow support,
\[
 \|A^{-1}\|=O_L(R^{-1}),\qquad
 \partial z_j^*=A^{-1}(\partial A)A^{-1}d_j-A^{-1}\partial d_j
 =O_L(R^{-1})
\]
for each first slow derivative, since $\partial A,\partial d_j$ are bounded there. The normalized real Gaussian $\varphi_j$ has squared derivative norm
\[
 \|\partial\varphi_j\|_z^2
 =\frac{2(k-1)}8(\partial\log(\alpha x))^2
   +\frac{\alpha x}{2}|\partial z_j^*|^2=O_L(R^{-1}).
\]
Its mixed terms with derivatives of the slow amplitude vanish by normalization. Moreover
\[
 (\nabla_{z_j}+\mathcal J^tP_j)\varphi_j
   =\mathcal J^t\mathrm{ad}_{Y_1}(z_j-z_j^*)\varphi_j .
\]
Thus the trace cancellation used in the lower bound is exact, and the completed-square excess is $O_L(R^{-1})$ by the covariance $(2\alpha x)^{-1}I$. For the remaining components, the only brackets involving $xT$ are already in $P_j$ or vanish. The rest equal their lower-block values at $z=0$ plus terms bounded by $K_L(|z|+|z|^2)$. The displaced Gaussian moments satisfy $\mathbb E|z|^d=O_L(R^{-d/2})$ for each fixed $d>0$. The squared curvature error in expectation is therefore $O_L(R^{-1/2})$. Here the $P_j$ components have already been accounted for. The product lies in the exterior and may be cut off in the Gaussian tails. Send $R$ to infinity first, then enlarge the bump and approximate the two infima arbitrarily well. The orbit norm average of Theorem~\ref{escape} applies at each radius.
\end{proof}

\paragraph{A semiclassical form.}
For $-\hbar^2\Delta+|F|^2$ outside a fixed sphere of radius $r>0$, the dilation $X=\hbar^{1/3}\widetilde X$ gives exactly $\hbar^{4/3}\lambda_{k,b}(r\hbar^{-1/3})$. Thus
\[
 \lambda^{\hbar}_{k,b}(r)=\hbar cr+
 \hbar^{4/3}\big(z_1c^{2/3}+E_{k-1,b}\big)+o(\hbar^{4/3}).
\]
The lower rank enters through a whole-space energy. Iteration of the exterior expansion alone cannot evaluate that number.

\begin{corollary}[Three colours and three matrices]
The constant term satisfies
\[
 19.5433<\lim_{R\to\infty}(\lambda_{3,3}(R)-4\sqrt6 R)
 =96^{1/3}z_1+E_{2,3}<21.1131 .
\]
\end{corollary}
\begin{proof}
In trace-orthonormal $SU(2)$ coordinates the bracket is $\sqrt2$ times a cross product up to orientation. For each fixed $X_i$ apply the planar oscillator inequality in the perpendicular components of both $X_j$, $j\ne i$, to
\[
 \sum\limits_{j\ne i}\left(-\frac12\Delta_j+|[X_i,X_j]|^2\right)\ge4|X_i|.
\]
Summing over $i$ and dividing by two yields
$H_{2,3}\ge\sum\limits_i(-\frac12\Delta_i+2|X_i|)$.
The lowest radial sector in three dimensions reduces by multiplication by the radius to a Dirichlet half-line. Higher angular momenta add a nonnegative centrifugal term. Thus
\[
 3\,2^{1/3}z_1\le E_{2,3}\le
 \min_{\omega>0}\left(\frac{9\omega}{2}+\frac9{\omega^2}\right)
 =\frac{27}{4}4^{1/3}.
\]
The trial function is proportional to $\exp(-\omega|X|^2/2)$, with independent component variances $1/(2\omega)$ in its squared density. A polynomial factor improves this upper bound. Put $s=|X|^2$, $G=XX^t$, $V=s^2-\operatorname{tr}(G^2)$ and $\omega=8/5$. Use the invariant trial $P\exp(-\omega s/2)$ with
\[
 P=1000+224s+24s^2-121V.
\]
Writing $\mathbb E$ for the same Gaussian expectation, conjugation gives
\[
 E_{2,3}\le
 \frac{\mathbb E[P(-\Delta P+2\omega X\cdot\nabla P+
 (9\omega-\omega^2s+V)P)]}{\mathbb E[P^2]}
 =\frac{579956540697}{55726733440}<10.40716 .
\]
The equality follows by independence, vanishing odd moments and even moments $(2j-1)!!/(2\omega)^j$ in each entry. An independent calculation sums the squared first derivatives and the squared minors directly. Only the fixed polynomial is needed for the bound. Add $96^{1/3}z_1$ and use $2.3381074<z_1<2.3381075$ (the first Airy zero, \cite{airyref}).
\end{proof}

\begin{corollary}[Low exterior levels]\label{lowgap}
For the spherical wall, order the eigenvalues with multiplicity from $\lambda_0(R)$, either on the full space or in the gauge-invariant sector. Let $0=\mu_0<\mu_1\le\mu_2\le\cdots$ be the eigenvalues of $-\Delta$ on $\mathbb{RP}^{b-1}$ with multiplicity. These are $2m(2m+b-2)$, $m\ge0$, repeated as often as the dimension of the spherical harmonics of degree $2m$. For each fixed $j$,
\[
 \limsup_{R\to\infty}R^2\bigl(\lambda_j(R)-\lambda_0(R)\bigr)\le \mu_j .
\]
In particular at least $b(b+1)/2-1$ excited levels lie within $(2b+o(1))R^{-2}$ of the ground energy. Theorem~\ref{airy} holds at every fixed index. At fixed physical radius $r>0$ the corresponding gaps are $O_r(\hbar^2)$ by dilation.
\end{corollary}
\begin{proof}
The normalized positive ground state $\psi_R$ is unique by connectedness and positivity improvement, hence gauge and $O(b)$ invariant. Under $d\mu_R=\psi_R^2\,dX$ put $D=X/|X|$. Homogeneity, \eqref{polarbound} and Theorem~\ref{airy} give
\[
 \int |F(D)|^2\,d\mu_R\le R^{-4}\lambda_0(R),\qquad
 \int\tau(D)\,d\mu_R\le R^{-1}(\lambda_0(R)+K).
\]
Every weak limit of the direction laws on the unit sphere is therefore supported on commuting tuples and has mean $\tau$ at most $c$. Since $\tau\ge c$ there, only minimizing directions occur. These have the form $D_i=u_i T'$ with $|u|=|T'|=1$. Thus the spatial Gram matrix $S=(\langle D_i,D_l\rangle)$ converges in law to $uu^t$ for uniform $u\in S^{b-1}$, by uniqueness of the invariant probability on this orbit.

Let $\mathcal V$ be the span of the first $j+1$ eigenfunctions on $\mathbb{RP}^{b-1}$. Even spherical harmonics are restrictions of polynomials in the products $u_iu_l$. Choose linearly in $\phi\in\mathcal V$ a polynomial $p_\phi$ with $p_\phi(uu^t)=\phi(u)$ and put $f_\phi(X)=p_\phi(S)$. This function is gauge invariant and bounded, with gradient $O(|X|^{-1})$, so $f_\phi\psi_R$ lies in the Dirichlet form domain. Testing the ground equation with $|f_\phi|^2\psi_R$ gives
\[
 R^2\langle f_\phi\psi_R,(H_{k,b}-\lambda_0)f_\phi\psi_R\rangle
 =R^2\int |\nabla f_\phi|^2\,d\mu_R
 \le\int |X|^2|\nabla f_\phi|^2\,d\mu_R .
\]
The last integrand is a continuous function of $D$ alone. To evaluate it at a minimizing direction, take $X_i=u_iT'$ with $|X|=1$. For a variation $\dot X$ put $a_i=\langle\dot X_i,T'\rangle$ and $P_u=I-uu^t$. Differentiating the normalized Gram matrix gives
\[
 \dot S=(P_u a)u^t+u(P_u a)^t .
\]
Thus $df_\phi(\dot X)=\langle\nabla_{S^{b-1}}\phi(u),a\rangle$. Since $|T'|=1$, the squared norm of this differential is $|\nabla_{S^{b-1}}\phi(u)|^2$, independently of the polynomial extension. Hence the right side and $\|f_\phi\psi_R\|^2$ converge, as quadratic forms on $\mathcal V$, to the uniform means of $|\nabla\phi|^2$ and $|\phi|^2$. The second form is positive definite and the maximum quotient on $\mathcal V$ is $\mu_j$. Min--max on these $j+1$ gauge-invariant trials proves the bound.
\end{proof}

\section{The inverse-square correction for two colours}\label{wallsec}
Two definitions of escape agree along a commuting ray but differ on its transverse fluctuations. In the trace metric write an $SU(2)$ tuple as a real $3\times b$ matrix $X$. Put $n=b-1$, $c=2\sqrt2\,n$, $x=\|X\|_{\rm op}$ and $u=|X|^2-x^2$. For $0\le\theta\le1$ let $\lambda_\theta(R)$ be the Dirichlet bottom where $x^2+\theta u>R^2$. Thus $\theta=1$ gives the exterior of Theorem~\ref{airy}. The bottom-energy calculation below integrates out the angles. We first keep the full angular form for use in later sections.

\begin{lemma}[Leading-axis form]\label{lem:axis}
On the simple-leading-singular-value set, use $x>\|Z\|_{\rm op}$ and write
\[
 X=x\,a u^t+A Z U^t,
 \quad a\in S^2,\ u\in S^n .
\]
The columns of $A$ and $U$ are orthonormal frames perpendicular to $a$ and $u$. Use the residual colour invariance and simultaneous sign identification of the axes. Up to a constant orbit-volume normalization, multiplication by $J^{1/2}$ identifies the local gauge-invariant form with
\[
 \begin{gathered}
 \int \left(|\partial_x f|^2+|\nabla_Z f|^2+
 \langle \nabla^h f,G_x\nabla^h f\rangle+
 (V+V_J)|f|^2\right)\,dx\,dZ\,du,\\
 G_x=x^{-2}(I+M)(I-M)^{-2},\qquad M=\frac{Z^tZ}{x^2} .
 \end{gathered}
\]
Here $J=x^{n+2}\det(I_2-ZZ^t/x^2)$, $V=2x^2|Z|^2+2\det(ZZ^t)$ and $V_J=\frac12(\partial_x^2+\Delta_Z)\log J+\frac14|\nabla_{x,Z}\log J|^2$. The horizontal derivative $\nabla^h$ uses the canonical tangent connection of $S^n$. In particular the form differential expression has vertical part $-\partial_x^2-\Delta_Z+V+V_J$ and horizontal part $(\nabla^h)^*G_x\nabla^h$. This identity holds on localized form-domain tests, with the original Dirichlet trace on the wall.
\end{lemma}
\emph{Proof.}
For a pair of unit-sphere tangent velocities $\alpha\in\R^2$, $\beta\in\R^n$, choose the perpendicular frames parallel at the point. In the corresponding matrix coordinates the two off-diagonal strips of the tangent vector are $x\alpha-Z\beta$ and $x\beta-Z^t\alpha$. The radial and $Z$ derivatives occupy the complementary blocks. The strip map has determinant $J$, positive on the given chart. The Gram matrix of this strip map is
\[
 \begin{pmatrix}x^2I_2+ZZ^t&-2xZ\\-2xZ^t&x^2I_n+Z^tZ\end{pmatrix}.
\]
The Schur complement of the first block is $x^2(I-M)^2(I+M)^{-1}$. On colour-invariant functions derivatives along the leading colour rotations vanish in these parallel frames, so the spatial inverse block is precisely $G_x$. All remaining colour rotations act on the two rows of $Z$. Rotation of the axis $u$ in its plane with a tangent unit vector transports the perpendicular frame parallel along the resulting great circle. This identifies the spatial derivative just computed with $\nabla^h$, acting on the associated fibre of functions of $Z$. Frame changes act by orthogonal substitutions and preserve $dZ$, $J$, and the connection. Along a horizontal curve $Z$ stays fixed in parallel frames, so $J$ and the tensor $M$ are horizontally parallel. Conjugation of the radial and vertical weighted divergence forms therefore gives $V_J$ and leaves the horizontal form as displayed. The potential follows from the trace-normalized squared minors, as in the two-row computation. The calculations with the Gram matrix also follow by directly differentiating the ambient matrix entries.

For the domain statement one may use local smooth frames on the two spheres and the residual frame-transition rules. The two axes are uniquely defined up to simultaneous sign on the simple-leading-value set, and no diagonalization of the small block is needed even at $Z=0$. On compact subsets of this chart the smooth coordinate change and positive density identify the usual Sobolev forms. Gauge and frame projections preserve the invariant form domains by averaging. A cutoff in $|Z|$ supported at $|Z|<2$ (or any fixed bounded radius) with $x>R/\sqrt3$ stays entirely in the chart for large $R$. No smoothness of the entire exterior boundary is assumed at a repeated leading singular value: the Dirichlet domain is defined by closure of compactly supported smooth tests in the open exterior. Smooth compact tests in that domain, averaged and multiplied by this cutoff, give the identity first on smooth tests; convergence in the form norm gives it for localized Dirichlet tests. Conversely smooth sections with compact support away from the tube boundary and original wall lift to smooth invariant tests. Zero extension at the artificial tube boundary is used only for functions vanishing there in trace. Thus integration by parts introduces no boundary term at a singular value of the small block. $\square$

\begin{theorem}[Dependence on the wall]\label{wall}
For fixed $b\ge2$, uniformly for $0\le\theta\le1$,
\[
 \lambda_\theta(R)=cR+z_1c^{2/3}
 +\frac{1}{R^2}\left(\frac{n(n-3)}2-\theta n^2\right)+O(R^{-3}).
\]
In particular at physical radius $r>0$ the full-norm result is
\[
 \lambda_{2,b}^\hbar(r)=\hbar cr+\hbar^{4/3}z_1c^{2/3}
 -\frac{\hbar^2 n(n+3)}{2r^2}+O_r(\hbar^{7/3}).
\]
\end{theorem}

\paragraph{Relation to the bosonic calculation of Halpern and Schwartz.}
Their slow coordinate is the largest singular value. In \cite[Eq.~(2.25)]{hs} the radial measure is $x^{b+1}dx$ and the coefficient inside the radial Laplacian is $B=-(b-1)(b-9)/4$. After conjugation to $dx$ and normalization to kinetic coefficient one, $(b+1)(b-1)/4-B=n(n-3)/2$. This accounts for the flat-wall coefficient. We address the Dirichlet infimum, the error from excited transverse modes and the change to a curved wall.

\begin{proof}
\emph{Localization.}
Use norm averaging over $O(3)\times O(b)$. Lemma~\ref{lem:axis} applies on the inner piece, with zero horizontal derivative for the bi-orthogonally invariant functions. With $u=|Z|^2$ in this section,
\[
 V_J=\frac{j_n}{x^2}+O\!\left(\frac{u}{x^4}\right),\qquad
 j_n=\frac{n(n+2)}4-2n .
\]
Indeed $\log J=(n+2)\log x-u/x^2+O(u^2/x^4)$ with differentiable Taylor remainder.

Choose a smooth pair of functions of $\sqrt u$ with squared sum one, the inner supported in $\sqrt u<2$ and the outer in $\sqrt u>1$. The distance $\sqrt u$ to rank at most one is Lipschitz with gradient at most one almost everywhere. The IMS cost $\sum_i|\nabla\chi_i|^2$ is thus at most $K\mathbf 1_{1\le\sqrt u\le2}$. The cutoff localizes the inner form by the domain statement in the preceding lemma. The outer piece is compared directly in ambient coordinates: $V\ge2x^2u$ and $x^2\ge R^2/3$, so its energy after subtracting the partition cost exceeds the proposed energy for large $R$. Hence no boundary across the chart is assumed for the outer piece.

\emph{Straightening the wall.}
In the inner piece set $t=x-\sqrt{R^2-\theta u}>0$, $s=R+t$. Lebesgue measure is unchanged and the kinetic form is
\[
 \|\partial_t f\|^2+\|\nabla_Z f+B\partial_t f\|^2,\qquad
 B=\frac{\theta Z}{\sqrt{R^2-\theta u}}.
\]
Use as reference the oscillator $H_s=-\Delta_Z+2s^2u$ with frequency $\omega=\sqrt2\,s$ and normalized ground state $\chi_s=(\omega/\pi)^{n/2}e^{-\omega u/2}$. Its energy is $cs$. To work on the whole $Z$ space, extend all perturbing coefficients by a smooth cutoff equal to one for $|Z|\le2$ and zero for $|Z|\ge3$, retaining the reference form everywhere. In particular the perturbing multiplication term $W$ consists of $V_J$, the negative partition cost and
\[
 2\det(ZZ^t)+2(x^2-s^2)u,\qquad
 2(x^2-s^2)u=-2\theta\frac{s}{R}u^2+O\left(\frac{s}{R^3}u^3\right).
\]
The extensions affect Gaussian expectations only exponentially. Lower bounds on this extension apply to the zero-extended inner tests.

\emph{Diagonal energy.}
For a real amplitude $a(t)$ use $a\chi_s$. Under $\chi_s^2\,dZ$, $v=\omega u$ has mean $n$ and variance $n$ and $\partial_t\chi_s=(n-v)\chi_s/(2s)$. The terms beyond $|a'|^2+cs|a|^2$ have the following coefficients of $|a|^2$, through errors bounded by $K/R^3$ uniformly for $s\ge R$:
\begin{localtable}
\[
\begin{array}{ll}
 \text{density and change of Gaussian width} & \dfrac{j_n+n/4}{s^2},\\[4pt]\\
 \text{quartic minors} & \dfrac{n(n-1)}{4s^2},\\[4pt]\\
 \text{change in the quadratic potential} &-\dfrac{\theta n(n+1)}{Rs},\\[4pt]\\
 \text{mixed kinetic term} &+\dfrac{\theta n}{Rs}.
\end{array}
\]
\end{localtable}
For the minors take the independent two-row Gaussian vectors and subtract their squared inner product from the product of their squared norms. The mixed term follows from $2\langle B\cdot\nabla_Z\chi_s,\partial_t\chi_s\rangle$ and $\mathbb E[v(n-v)]=-n$. The coefficient multiplying $2aa'$ is $-\theta n/R+O(R^{-3}s^{-1})$ before the $|B|^2$ term. Its constant part integrates to zero by the Dirichlet condition. The $|B|^2$ form is $O(R^{-3})(\|a'\|^2+\|a\|^2)$. These calculations also give the scalar Born--Huang term $n/(4s^2)$ directly. The real normalized ground state has zero Berry one-form.

\emph{Controlling the complement.}
Write $f=a\chi_s+g$ with $g(t,\cdot)\perp\chi_s$ fibrewise. After subtracting $cR$ times the squared norm, the form on $g$ bounds
\[
 c_0\left(\|\partial_t g\|^2+
 \int\limits_0^\infty\langle g,H_sg\rangle\,dt\right)
 \quad\text{for some }c_0>0 .
\]
Indeed $H_s\ge(c+2\sqrt2)s$ on this complement. The kinetic perturbation is relatively $O(R^{-1})$ and $|W|\le K(1+s/R)$ on the cutoff support. For $s\ge R$, the ratio $(1+s/R)/s\le2/R$, while $H_s-cR\ge [2\sqrt2/(c+2\sqrt2)]H_s$ on the complement. This absorbs the multiplication perturbation even though it grows with $s$. The bounds on the kinetic perturbation are uniform in $\theta\in[0,1]$. Both are absorbed for sufficiently large $R$.

For precision, the off-diagonal form is bounded in absolute value by
\[
 \frac K R(\|a'\|+\|a\|)\|g\|
 +\frac K{R^{3/2}}(\|a'\|+\|a\|)
       (\|\partial_tg\|+\|\nabla_Zg\|).
\]
For the ordinary time term first use $\langle\chi_s,g_t\rangle=-\langle\partial_t\chi_s,g\rangle$. Write $D_1=\partial_t\chi_s$, $D_2=B\cdot\nabla_Z\chi_s$. The two terms containing $aD_i$ paired with $g_t$ are handled by
\[
 \int\langle aD_i,\partial_tg\rangle\,dt
 =-\int\langle a'D_i+a\partial_tD_i,g\rangle\,dt,\qquad i=1,2 .
\]
There are no boundary contributions because the amplitudes have Dirichlet trace and the calculation starts with tests of compact radial support. Here $D_1,\partial_tD_1$ have norms $O(s^{-1}),O(s^{-2})$. The norms of $B\cdot\nabla_Z\chi_s$ and its time derivative are $O(R^{-1})$ and $O((Rs)^{-1})$. The other mixed term uses $\|B\chi_s\|=O(R^{-3/2})$, and the $|B|^2$ term is smaller. Finally $\|W\chi_s\|=O(R^{-2})$ by Gaussian moments. These integrations hold first for smooth tests vanishing at $t=0$. For clarity put $A_0=\|a'\|+\|a\|$ and $G_0^2=\|\partial_tg\|^2+\|\nabla_Zg\|^2+R\|g\|^2$. The bound for the cross terms above is at most $K R^{-3/2}A_0G_0$, hence at most
\[
 \tfrac12 c_1 G_0^2+K'R^{-3}A_0^2 ,
\]
where $c_1G_0^2$ is a lower bound for the complement form after subtracting $cR$. This leaves a gap of order $R$ on $g$ and gives the claimed $O(R^{-3})$ loss. All cutoff, Gaussian and form-bound constants are uniform on the closed interval of $\theta$.

Replace $s^{-2}$ and $(Rs)^{-1}$ by $R^{-2}$ at cost bounded by $Kt/R^3$ in the scalar potential. The resulting errors are relatively $O(R^{-3})$ against the half-line form with potential $ct$ plus the norm. Its first eigenvalue gives the lower bound. Conversely its normalized Airy ground state times $\chi_s$, cut off at $|Z|<1$, supplies the matching upper bound. Summing the table and dilating proves both assertions.
\end{proof}

For $b=3$ the coefficients for $\theta=0,1$ are $-1,-5$. For $b=4$ the former vanishes and the latter is $-9$. A change of the domain alone can therefore restore an apparently absent order. These conclusions concern the ground energy in the rotationally invariant problem. Excited angular sectors require their own kinetic terms.

\paragraph{Independent form check.}
For $b=3$ we evaluated the original weighted form on the Airy Gaussian divided by $\sqrt J$, differentiating before integration. The scaled remainder $R^2(\mathcal R-cR-z_1 c^{2/3})$ of this trial quotient $\mathcal R$ is shown below. The quadrature omits the exponentially small lateral cutoff terms. This checks the upper construction, independently of the expanded density potential, without diagonalizing the full operator.
\begin{localtable}
\[
\begin{array}{c|rrr}
 R &\theta=0&\theta=1/2&\theta=1\\ \hline
24 &-0.93184&-2.82634&-4.64937\\
96 &-0.98207&-2.95498&-4.90976\\
384&-0.99546&-2.98864&-4.97727\\
768&-0.99773&-2.99431&-4.98862\\ \hline
\text{limit}&-1&-3&-5
\end{array}
\]
\end{localtable}

\subsection{Curvature of the first excited oscillator shell}
Keep $b=3$ and retain the spatial direction instead of restricting to spatial scalars. A commuting rank-one matrix has the form $x\,a u^t$ with unit colour vector $a$ and unit spatial vector $u$. Fix $a$ by a colour rotation and work on the oriented cover $u\in S^2$ of the gauge quotient $\mathbb{RP}^2$. The quadratic normal oscillator lives on $a^\perp\otimes u^\perp$. Use the metric connection obtained by orthogonally projecting the ambient derivative onto these normal spaces. On the spatial factor it is the Levi--Civita connection of the sphere. The following is a statement about the leading oscillator bundle, before any splitting by higher-order terms.

\begin{proposition}[A rotating pair in the invariant shell]\label{rotating}
Under the residual colour $SO(2)$ the first invariant excited shell occurs in degree two. Over the oriented cover it decomposes as
\[
 \R\ \oplus\ \Lambda^2 TS^2\ \oplus\ \operatorname{Sym}^2_0 TS^2.
\]
The last summand has holonomy angle twice the ordinary tangent holonomy, hence twice the signed solid angle modulo $2\pi$ with consistent orientation. Its Euler number has absolute value four.
\end{proposition}
\begin{proof}
The vacuum is radial and parallel at fixed $x$. A single creation operator transforms as the normal vector representation, which has no fixed colour vector. In degree two the symmetric square of a tensor product splits into the products of the two symmetric squares and the two exterior squares. The invariant colour contractions are the metric in the former and the oriented area in the latter. They leave the spatial symmetric square and exterior square. Removing the trace gives the displayed splitting. In an oriented orthonormal tangent frame $e,f$ the pair
\[
 \frac{e\otimes e-f\otimes f}{\sqrt2},\qquad
 \frac{e\otimes f+f\otimes e}{\sqrt2}
\]
rotates by $2\varphi$ when the frame rotates by $\varphi$. Thus the connection form doubles, as does its curvature. Integrating twice the sphere area form and dividing by $2\pi$ gives four up to orientation. The same curvature integrated over a spanning surface gives the stated holonomy.
\end{proof}
At fixed $u$ the positive normalized vacuum also has zero connection under radial differentiation, even though its derivative has positive squared norm. This explains the coexistence of a Born--Huang potential with zero vacuum phase. The double-angle statement concerns loops lifting to closed loops on the sphere. For a path ending at the antipode one must additionally identify the colour frames. The proposition alone gives no long-time transport estimate for the interacting Hamiltonian.

\subsection{Closing the path on the gauge quotient}\label{ab}
The Aharonov--Bohm construction \cite{ab} suggests a specific test. Choose a parallel frame along a cut loop, identify its endpoints in the physical fibre and put the resulting holonomy into the boundary condition. The molecular version of this procedure goes back to Mead and Truhlar \cite{mt}. For a degenerate multiplet the transport matrix replaces a scalar phase \cite{wz}. In this problem curvature and topology can be distinguished within a single multiplet.

\begin{theorem}[Projective transport]\label{odd}
For the quadratic shell of Proposition~\ref{rotating}, the trace and alternating channels descend as trivial real lines to $\mathbb{RP}^2$. The real traceless pair $E$ has holonomy in $O(2)$. For any closed curve $\gamma$,
\[
 \det\operatorname{Hol}_E(\gamma)=(-1)^{[\gamma]},
 \qquad [\gamma]\in\pi_1(\mathbb{RP}^2)=\mathbb Z_2 .
\]
The induced connection on the determinant line is flat and has nontrivial holonomy. On a noncontractible loop the pair has eigenvalues $+1,-1$.
\end{theorem}
\begin{proof}
Lift a generator to a path from $u$ to $-u$. In the common ambient plane $u^\perp=(-u)^\perp$, tangent parallel transport reverses orientation because the oriented normal changes sign. To close the matrix path a proper colour rotation must take $a$ to $-a$, inducing another reflection on $a^\perp$. Its choice is immaterial on residual invariants. The trace uses two metrics. The alternating polynomial uses both area tensors, so its two signs cancel. The traceless pair uses the colour metric and the spatial traceless square. A spatial reflection fixes the diagonal difference and negates the off-diagonal tensor in adapted axes. Every orientation-reversing planar isometry therefore acts by a reflection on this pair. For closed lifts the double-angle rotations have determinant one. Finally the trace of the skew connection matrix vanishes in each orthonormal frame. Only the transition signs remain on $\det E$.
\end{proof}

\paragraph{Spectrum on a projective loop.}
Take a great semicircle, of length $\pi$ on the unit sphere, with endpoints identified. In a parallel frame the connection Laplacian is $-\partial_s^2$ with both values and derivatives matched by the reflection. The two spectra are
\[
 (2j)^2,\quad(2j+1)^2,\qquad j\in\mathbb Z .
\]
For a circle of radius $x$ multiply by $x^{-2}$. These are the spectra of transport constrained to the loop. The odd channel is equivalent there to half a flux quantum. The determinant sign is insensitive to loop deformation, whereas the reflection axis need not be. There is no external magnetic flux in this calculation. In particular $\det E$ is an exterior power of the pair, not a further one-particle scalar channel.

For meridians at azimuths zero and $\varphi$, a parallel tangent frame reverses the meridional vector and preserves the transverse vector on each passage. The tensor reflection axes thus differ by $2\varphi$. Composing the two loops gives trace $2\cos(4\varphi)$ on $E$, consistent with twice the lune area. At $\varphi=\pi/4$ this gives $-I$ on the pair even though the determinant has returned to $+1$.

\begin{figure}[!htb]
\centering
\includegraphics[width=.94\linewidth]{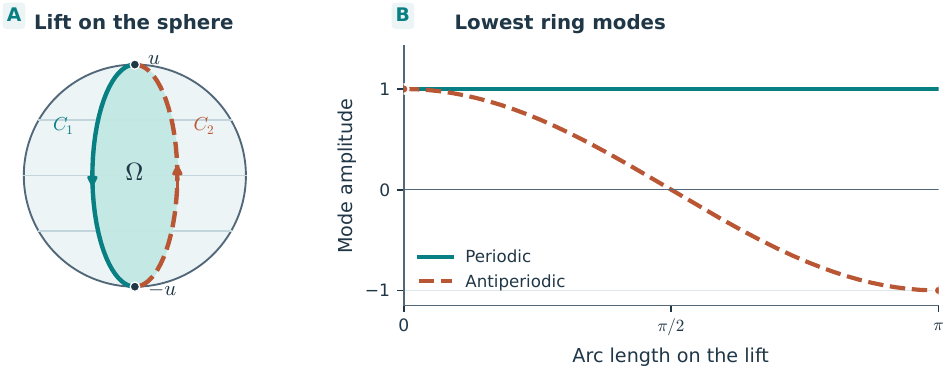}
\caption{Left, the two meridians bound a lune of area $\Omega=\pi/2$. Each projects to one generator of the projective fundamental group. Together they rotate the tensor pair by $\pi$. Right, a parallel frame along a single lifted semicircle displays a constant mode and an antiperiodic cosine mode. The colours in the right panel label the two reflection eigenvectors.}
\end{figure}
\subsection{The compressed excited Hamiltonian}\label{compression}
We compute the quadratic form on this multiplet at large largest singular value $x$ in the $3\times3$ problem. Work on the oriented cover with the endpoint rule just proved. Let $\nabla_E$ denote the induced connection on the traceless pair and use the trivial connection on the other two summands. In the following formula $\nabla$ denotes their direct sum. The density is conjugated as in Theorem~\ref{wall}.

\begin{proposition}[Compression to the first invariant excited shell]\label{shell}
Use a smooth shell amplitude $f=(f_{\rm tr},f_{\rm alt},f_E)$ supported in $x>R$ and the normalized transverse oscillator frame with a fixed radial cutoff at $|Z|<1$, equal to one near zero. In flat radial measure and normalized angular measure its compressed form is
\[
 \int\limits_R^\infty\!\!\int\limits_{\mathbb{RP}^2}
 \left[|\partial_x f|^2+8\sqrt2 x |f|^2+
 \frac{|\nabla f|^2+2|f_{\rm tr}|^2+2|f_{\rm alt}|^2}{x^2}\right]d\sigma\,dx
 +\mathcal R ,
\]
where $|\mathcal R|\le C R^{-5}\int (|f|^2+|\nabla f|^2+|\partial_x f|^2)\,d\sigma\,dx$ for large $R$. This is a compression, without a spectral isolation claim for the full operator.
\end{proposition}
\begin{proof}
Retain the spatial leading axis in the singular frames of Theorem~\ref{wall}. Choose frames in both perpendicular planes parallel at the point of differentiation. For infinitesimal rotations of the two axes the strip metric has diagonal blocks $x^2I+ZZ^t,x^2I+Z^tZ$ and off-diagonal blocks $-2xZ,-2xZ^t$ up to frame signs. These variations are orthogonal to the $x,Z$ derivatives. On colour-invariant functions only the spatial block of the inverse acts. It is $x^{-2}I+O(|Z|^2x^{-4})$ by the Schur complement. Horizontal differentiation transports the oscillator polynomials by the tangent connection and leaves the density fixed. Thus the angular error is $O(x^{-5})$ after averaging. The Jacobian correction is $-2/x^2+O(|Z|^2/x^4)$.

Put $W=\sqrt{\sqrt2 x}\,Z$, $v=|W|^2$ and use the probability density $\pi^{-2}e^{-v}dW$. With $W$ having rows $(a,b),(c,d)$ the four factors multiplying the normalized Gaussian before individual normalization are
\[
 P=(v-2,\ ad-bc,\ a^2+c^2-b^2-d^2,\ 2(ab+cd)).
\]
Their Gram matrix is $\operatorname{diag}(2,1/2,2,2)$. The radial derivative times $x$ replaces $P$ by
$D P=(1-v/2)P+\tfrac12 W\cdot\partial_W P$. Its projection onto the shell vanishes by oscillator dilation. In the individually normalized basis the matrices in units of $x^{-2}$ are
\begin{localtable}
\[
\begin{array}{c|rrrr}
 &{\rm tr}&{\rm alt}&E_1&E_2\\\hline
 \langle P,(\det W)^2P\rangle &2&3&1&1\\
 \langle DP,DP\rangle &2&1&1&1\\
 \text{density}&-2&-2&-2&-2\\ \hline
 \text{sum}&2&2&0&0
\end{array}
\]
\end{localtable}
Both Gram expressions are diagonal by parity and planar symmetry. The entries follow from independent moments $\mathbb E[a^{2j}]=(2j-1)!!/2^j$. The cutoff errors are exponential. The oscillator energy is $(4+2\cdot2)\sqrt2 x$, giving the result.
\end{proof}
The scalar shifts coincide because the derivative cost compensates the quartic splitting. The pair still carries angular kinetic energy. A vanishing scalar shift does not make its sections parallel. Coupling to the lower oscillator shell is absent from this projected form and must be treated before interpreting it as an excited spectral band.

\begin{corollary}[Coincidence of compressed angular minima]\label{minima}
On the full projective base the lowest angular coefficient including the scalar shift is $2$ in each of the three channels.
\end{corollary}
\begin{proof}
Constants realize the scalar minima. On the cover, rotation through a quarter turn on $E$ defines a parallel complex structure. The curvature is twice the area form times this complex structure up to orientation. Squaring the two first derivatives in an oriented orthonormal frame in the combination $\nabla_1\pm\mathcal J_E\nabla_2$ and integrating gives
$\|\nabla f\|^2\pm2\|f\|^2$ in some order. Indeed the cross term reduces by integration by parts to contraction with the curvature commutator. Both squares are nonnegative. The lower bound descends. For equality let $A$ be a constant symmetric traceless $3\times3$ matrix and $h(u)=u^tAu$. Its trace-free spherical Hessian is
$T=2A|_{u^\perp}+h g_{S^2}$. It descends and is nonzero for $A\ne0$. At a geodesic frame point,
$\nabla_k T_{ij}=-2(\delta_{ki}A_{uj}+\delta_{kj}A_{ui})+2A_{uk}\delta_{ij}$,
where $A_{uj}=A(u,e_j)$. Using $\nabla_l A_{uj}=A_{lj}-\delta_{lj}h$ gives $\nabla^*\nabla T=2T$. This supplies five independent tensor sections in addition to the two scalar constants.
\end{proof}

\subsection{An exact dimensional shift in the odd sector}\label{oddsector}
There is one sector in which we can leave oscillator compression altogether. Keep two colours, so the adjoint index has dimension three. The number of matrices $b$ is a separate parameter. Write $\lambda^{(b)}_\theta(R)$ for the unrestricted bottom of Theorem~\ref{wall}. For $b=3$ write $\lambda^-_\theta(R)$ for the bottom on gauge-invariant functions odd under $X\mapsto-X$.

The underlying dimension shift is the exceptional three-vector case of the interdimensional degeneracy discussed by Gu, Ma and Sun \cite{gu}. We give the form argument because the boundary condition and the gauge restriction matter here. For background on parity and the three-matrix $SU(2)$ Hamiltonian see Pavel \cite{pavel2}.

\begin{theorem}[Odd exterior energy]\label{shift}
For either wall and every interpolation $0\le\theta\le1$,
\[
 \lambda^-_\theta(R)=\lambda^{(5)}_\theta(R)
 =8\sqrt2 R+z_1(8\sqrt2)^{2/3}
   +\frac{2-16\theta}{R^2}+O(R^{-3}).
\]
The first equality is exact for every $R>0$ and also holds for the whole-space infima. On the spatially scalar odd gauge sector the correspondence is unitary onto the bi-orthogonally invariant five-matrix sector, up to a constant normalization.
\end{theorem}
\begin{proof}
A proper colour rotation maps $X$ to $-X$ whenever the column span has dimension at most two. Hence every smooth odd gauge-invariant test vanishes on $\det X=0$. On a compact support it is bounded by a constant times distance to that set. Cutting off within distance $\epsilon$ therefore costs $o(1)$ in the form norm by absolute continuity of integration. The distance cutoff is Lipschitz with gradient bounded by $K/\epsilon$. Mollify after cutting off, at radius smaller than half the removed distance and the distance of the compact support to the wall, then project by the group. Smooth tests with the required symmetries are dense by group projection. On $\det X>0$ take the orbit norm average over the two proper rotation groups and extend to the other component by oddness. The potential integral and norm are preserved and the kinetic energy cannot increase. The cutoff just justified makes the extension admissible. Thus imposing spatial scalar symmetry preserves the odd infimum.

For $b=3,5$ put $G=XX^t$. The potential is $(\operatorname{tr}G)^2-\operatorname{tr}(G^2)$ and the wall depends only on the eigenvalues of $G$. On positive definite $G$ consider the map
\[
 F(G)\longmapsto (\det X)F(XX^t),\qquad X\in\R^{3\times3},
\]
with $F$ invariant under orthogonal conjugation. This parametrizes the odd scalar tests away from the node, since division by $\det X$ makes both orthogonal actions invariant. The pushforward of Lebesgue measure for a $3\times b$ matrix is proportional to $(\det G)^{(b-4)/2}dG$. Indeed successive orthogonalization of the three rows gives lower triangular coordinates $L$ with diagonal powers $b-i$ at index $i$. The Jacobian of $L\mapsto LL^t$ is $8\prod_{i=1}^3L_{ii}^{4-i}$. The factor $(\det X)^2=\det G$ changes the exponent from $-1/2$ to $1/2$.

The same shift holds for the kinetic form. Write $D=\det X$. Since $\Delta D=0$ by multilinearity, integration by parts gives
\[
 \int\limits |\nabla(DF)|^2\,dX=\int\limits D^2|\nabla_X F|^2\,dX,\qquad
 |\nabla_X F|^2=4\operatorname{tr}\big(G(\partial_G F)^2\big)
\]
for real tests, with the symmetric trace gradient. The last expression is independent of $b$. On the five-matrix side the set of rank at most two has codimension three. To see the required cutoff estimate directly, on a bounded ball a smallest singular value below $\epsilon$ implies $|X^tv|\le C\epsilon$ for one point of an $\epsilon$-net on $S^2$. There are $O(\epsilon^{-2})$ points, each imposing a volume bound $O(\epsilon^5)$. A cutoff with gradient $O(\epsilon^{-1})$ thus costs $O(\epsilon)$ in squared form norm for bounded smooth tests. This proves equality after closure, preserving the Dirichlet wall on both sides. Norm averaging on the five-matrix side gives the unrestricted infimum. Apply Theorem~\ref{wall} with $n=4$.
\end{proof}

For the full-norm exterior the even and odd inverse-square coefficients are $-5$ and $-14$. Their difference in energies is
\[
 4\sqrt2 R+z_1\big[(8\sqrt2)^{2/3}-(4\sqrt2)^{2/3}\big]
 -\frac{9}{R^2}+O(R^{-3}).
\]
This is a parity separation. Other even levels can intervene. At a leading singular frame $\det X=x\det Z$, explaining why the alternating quadratic in Proposition~\ref{shell} has the right leading slope and flat-wall coefficient. Odd spatial parity is compatible with trivial transport of that line around the projective loop. The two operations act differently on the colour and spatial frames.

\subsection{Maximal minors and the bottom of the entire odd sector}\label{minors}
For $b>3$ there is no square determinant of $X$. Its replacement is the vector $P(X)=X_1\wedge X_2\wedge X_3$ of maximal minors, where in this subsection $X_i$ denotes a \emph{row} of the real $3\times b$ matrix. Write $G=XX^t$ and $D=(\det G)^{1/2}=|P|$. We retain the walls of Theorem~\ref{wall}, or take the whole space. The gauge group acts by proper row rotations. Oddness refers to inversion of the entire matrix. For context on dimension shifts see \cite{gu}. Embedding a prescribed representation does not by itself exclude lower states in other representations.

\begin{theorem}[Pl\"ucker lower bound and saturation]\label{plucker}
For every $b\ge3$ the odd gauge-invariant bottom equals the unrestricted bottom in $b+2$ matrices, with the same wall. In particular
\[
 \lambda_\theta^{(b),-}(R)=c'R+z_1(c')^{2/3}
 +\frac{1}{R^2}\left(\frac{(b+1)(b-2)}{2}-\theta(b+1)^2\right)+O(R^{-3}),
 \qquad c'=2\sqrt2(b+1).
\]
The odd ground eigenspace has dimension exactly $\binom b3$. A basis is obtained by multiplying the shifted scalar ground profile by the individual minors. The fixed-rank asymptotic is for $R\to\infty$.
\end{theorem}
\begin{proof}
For $b=3$ Theorem~\ref{shift} gives the infimum. The two determinant chambers are connected separately, by polar decomposition and radial expansion. The lowest Dirichlet state on the positive chamber is simple and fixed by both proper rotation groups. Odd extension therefore gives a one-dimensional ground space. Take $b>3$. We give the lower bound first. At full rank split the gradients of the three rows into their components in the row span and its perpendicular. Denote the latter derivatives by $\nabla_\perp$. An odd gauge-invariant function transforms by the determinant under every orthogonal row rotation. For such tests,
\begin{equation}\label{stiefelbound}
 \int\limits |\nabla_\perp f|^2\,dX\ \ge\
 (b-3)\int\limits\operatorname{tr}(G^{-1})|f|^2\,dX .
\end{equation}
Indeed, disintegrate Lebesgue measure at fixed $G$. Right orthogonal invariance gives the uniform measure on orthonormal three-frames after multiplication by $G^{-1/2}$. Rotate the row coordinates by a constant matrix on this fibre so that $G=\operatorname{diag}(r_i^2)$. The rows are then $r_i u_i$. Hold two unit rows fixed. The remaining $u_i$ ranges uniformly over the unit sphere $S^{b-3}$ in their orthogonal complement. Reflection of this one row negates the function. Its first permitted spherical eigenvalue is $b-3$. The derivatives are precisely the perpendicular derivatives of this row times $r_i$. Sum the three inequalities with weights $r_i^{-2}$. No derivative of the diagonalizing frame is taken.

Set $v(X)=(\int_{O(b)}|f(XU)|^2\,dU)^{1/2}$. The gradient of this scalar Gram function lies in the row span. Differentiating the norm and applying Cauchy--Schwarz in the parallel directions bounds its integrated kinetic energy by the parallel part of that of $f$. Thus the full quotient is bounded below by the quotient on $v$ with added potential $(b-3)\operatorname{tr}G^{-1}$. On the full-rank set,
\[
 \nabla\log D=G^{-1}X,\qquad
 \Delta\log D=(b-4)\operatorname{tr}G^{-1},\qquad
 \frac{\Delta D}{D}=(b-3)\operatorname{tr}G^{-1}.
\]
The middle formula follows by differentiating $G^{-1}X$ and using $dG^{-1}=-G^{-1}(dG)G^{-1}$. Consequently integration by parts gives
\[
 \int\limits\left(|\nabla v|^2+(b-3)\operatorname{tr}(G^{-1})v^2\right)dX
 =\int\limits D^2\left|\nabla\!\left(\frac{v}{D}\right)\right|^2\,dX.
\]
The Gram density shifts by two dimensions as in Theorem~\ref{shift}. This is the shifted scalar form, with unchanged potential and wall. The calculation suffices away from rank loss. Smooth odd tests vanish there, so the distance cutoff in the preceding proof applies, including for $b=4$.

Conversely, fix a minor $P_I$. It is harmonic by multilinearity. On each Gram fibre
$\mathbb E(P_I P_J\mid G)=\delta_{IJ}\det G/\binom b3$ by column sign changes, permutations and Cauchy--Binet. Multiplying a scalar profile by $P_I$ therefore gives the shifted norm and energy up to the same constant, by integration by parts. The full-rank cutoff on the shifted side is valid since the deficient locus has codimension $b\ge3$, or directly by the net argument of Theorem~\ref{shift}. Approximate the shifted ground state in form norm. The resulting mutually orthogonal states attain the lower bound, hence are ground states in the odd sector.

\begin{lemma}[Equality in the frame comparison]\label{lem:frame}
Every nonzero real odd ground state has orbit norm proportional to $D\,F_0$, and its ratio to this norm depends only on the oriented row plane. The induced function on planes is the restriction of a three-form.
\end{lemma}
\emph{Proof of Lemma~\ref{lem:frame}.}
Let $f$ be any real odd ground state. It is smooth in the interior, since projection onto the symmetry sector commutes with the operator. All the preceding lower bounds must be equalities. To pass to equality for a form limit, apply the inequalities to approximating tests. Their orbit norms converge in $L^2$, and the shifted profiles are bounded in the form norm. The limit $v/D$ must be the normalized positive shifted ground profile $F_0$ up to a constant by simplicity. The shifted ground state is unique because the exterior is connected by radial dilation and the Dirichlet semigroup improves positivity. In particular $v>0$ on the full-rank interior. The nonnegative deficits in the two gradient inequalities vanish there: on compact invariant full-rank subsets one may pass using strong form convergence of the approximants. More explicitly, on the full-rank set the local derivative of the orbit norm is the inner product of the normalized orbit vector with the derivative of the orbit vector. These normalized vectors converge almost everywhere in the fibre Hilbert space along a subsequence and have norm one. Dominated convergence for the fixed limiting derivative and strong convergence of the derivative errors give local strong convergence of the scalar gradients. In the parallel inequality the deficit is the squared norm of the component orthogonal to the normalized fibre function. Equivalently, on this interior one has the pointwise orbit identity
\[
 \int\limits_{O(b)}|\nabla_\parallel(f\circ U)|^2\,dU-|\nabla v|^2
 =v^2\int\limits_{O(b)}\left|\nabla_\parallel\!\left(\frac{f\circ U}{v}\right)\right|^2\,dU,
\]
where $f\circ U$ means right translation. Thus $f/v$ is constant along all variations $\dot X=AX$ of the row basis that preserve its oriented span. For a fixed oriented plane the allowed bases are connected: dilate any connecting path in $GL^+(3)$ enough to clear the wall, then join the endpoints radially. We obtain an odd function $\psi$ of the oriented three-plane.

Fix an orthonormal pair and vary the remaining unit vector in its orthogonal complement. Equality in the sphere inequality forces $\psi$ to be linear in that vector. One can use any single generic Gram fibre with equality, since all orthonormal frames occur there and smoothness removes exceptional frames. Extend $\psi$ to arbitrary triples by multiplying its value on the oriented span by their unsigned volume and setting the result to zero at rank loss. With two independent vectors fixed, orthogonalize that pair and project the third vector onto its perpendicular complement. The volume is the fixed pair area times the length of this projection, which cancels the normalization in the linear spherical function. The extension is therefore linear in the third vector, also when the fixed pair is dependent. Alternation gives linearity in every slot. Hence $D\psi$ is a constant three-form evaluated on the rows, and $f$ is a linear combination of $P_I F_0$. This proves Lemma~\ref{lem:frame} and exhaustion.
\end{proof}

This is an exact check on the angular calculation. Set $n=b-1$. The flat-wall coefficient above is $a_n+n$, precisely the alternating minimum of Theorem~\ref{dim}. In a leading frame the first nonzero term of $P_I$ is $x$ times contraction of the corresponding constant three-form with the leading axis and the two transverse rows. This is the same contraction that saturates the spherical inequality there. The angular minimizers in the alternating channel are indexed by exactly the same $\binom{n+1}{3}$ independent three-forms. For $b=4$, Hodge duality makes the four signed minors the normal vector to the oriented row hyperplane. This gives the first nonsquare example of the multiplicity correspondence.

\subsection{A criterion for scalar intertwiners}\label{intertwine}
Write $\mathcal L_b F(G)=\Delta_X F(XX^t)$. The notation here refers to \emph{all} Gram profiles, before restricting to conjugation-invariant ones. The classical theory of generalized harmonic polynomials and orthogonal duality provides context \cite{gu,howe}. We give the short calculation to specify exactly what is being shifted.

\begin{proposition}\label{criterion}
A nonzero polynomial $P$ satisfies
\[
 \Delta_X(P F(G))=P\mathcal L_{b+2l} F(G)
\]
for every smooth Gram profile and integer $l\ge0$ if and only if $P$ is harmonic and $P(AX)=(\det A)^lP(X)$ for every invertible row matrix $A$. Each such $P$ embeds the shifted scalar Hamiltonian into the gauge sector with parity $(-1)^l$.
\end{proposition}
\begin{proof}
Testing with $1$ requires harmonicity. For the symmetric trace gradient $S=\partial_G F$, the cross term is $4\langle\nabla P,SX\rangle$ and the dimension increment in the Gram Laplacian is $4l\operatorname{tr}S$, by the chain rule. Thus the infinitesimal character holds for every symmetric row generator. Their commutators span the skew generators, so it holds on the full row algebra. Integration on the identity component and polynomial continuation give the claim, with the converse by differentiation. On each fibre the mean of $|P|^2$ is a positive constant times $(\det G)^l$, by $X=G^{1/2}U$ with $UU^t=I$. Integration by parts gives the shifted form. For $l>0$ core approximation on the shifted side works as above. On the full-rank set an arbitrary compact test $\phi$ against the image reduces to the shifted Gram test proportional to $(\det G)^{-l}\mathbb E(\overline{P}\phi\mid G)$ by the pointwise intertwining and integration by parts on smooth profiles. This test is smooth there and may be conjugation-averaged against a scalar profile. Passing to form limits shows the weak intertwining against such tests. The operator identity on the full-rank set extends for smooth scalar eigenfunctions by the weak equation: cutoff errors against a fixed smooth test vanish by Cauchy--Schwarz and the zero local Sobolev capacity of the deficient set for $b\ge4$ (at codimension two use a logarithmic cutoff). For $b=3$ use smooth odd test functions vanishing on the node. Equivalently project arbitrary tests onto the same gauge and parity sector first. For $l=0$ the polynomial is constant. For $b=3$ the row character forces $P=c\det(X)^l$ on invertible matrices. More generally, set $\Delta_{ij}=\sum_\alpha\partial_{i\alpha}\partial_{j\alpha}$. The character and harmonicity give
\[
 0=\Delta_X(P(AX))=\sum\limits_{i,j}(AA^t)_{ij}(\Delta_{ij}P)(AX).
\]
Since $AA^t$ ranges over the positive-definite matrices, every $\Delta_{ij}P$ vanishes. The joint harmonic duality for $GL(3)\times O(b)$ identifies the row character with the rectangular diagram $(l,l,l)$; the first two column lengths must sum to at most $b$ \cite{howe,gw}. Thus for $l\ge2$ there is no nonzero harmonic multiplier when $3\le b\le5$. The construction below shows that $b\ge6$ suffices.
\end{proof}

\paragraph{Admissible polynomials.}
For $l=1$ all maximal minors qualify. For a real minor $P_I$,
$\Delta(P_I^l)=l(l-1)P_I^{l-2}|\nabla P_I|^2$ rules out its higher powers. A discriminant depending on eigenvalue differences also fails the row character: at $G=I$ it vanishes, but a diagonal row dilation can give distinct eigenvalues. Harmonicity or the placement of a node alone cannot guarantee a scalar shift.

For $b\ge6$ take three independent mutually orthogonal null columns in $\mathbb C^b$, collected in $C$ with $C^t C=0$. One choice is $c_j=e_{2j-1}+i e_{2j}$. Then
\[
 P_l(X)=\det(XC)^l,\qquad
 \Delta_X(P_l F)=P_l\mathcal L_{b+2l}F
\]
for every $l$. The row character is immediate and every contraction of two row derivatives vanishes by $C^tC=0$. For fixed parity this gives embedded levels, with no minimality claim for $l>1$.

\paragraph{Clifford interpretation.}
For the several-variable monogenic framework see \cite{ls}. In the complex Clifford algebra use $uv+vu=-2u^tv$. Choose a spinor $\xi\ne0$ killed by all three $c_j$, for example the exterior vacuum in a Witt model with these columns acting by contraction. Then $P_l\xi$ lies in every row Dirac kernel:
\[
 \partial\!\!\!/_{X_a}(P_l\xi)
 =\sum\limits_{j=1}^3
 \frac{\partial\,\det(Z)^l}{\partial Z_{aj}}\bigg|_{Z=XC} c_j\xi=0.
\]
The spinor is a device for constructing the multiplier. It does not impose a new spin degree of freedom on the scalar Hamiltonian. This construction uses the null pairing for differentiation and the Hermitian pairing for the Hilbert norm.

\section{Angular compensation in higher dimension and degree}\label{tower}
There are two independent tests. First keep two colours and excitation degree two while increasing the number of matrices. Then keep three matrices and admit every invariant oscillator degree. Except for the exact dimension shift of Theorem~\ref{complete}, the shell energy statements concern the coefficient of $x^{-2}$ in a fixed-shell compression, before imposing a curved radial wall. The exact odd-sector result of Theorem~\ref{shift} is a separate check. All degree-dependent estimates below are at fixed degree.

\subsection{Varying the dimension}
Let $n=b-1\ge2$. The leading spatial axis belongs to $\mathbb{RP}^n$. Over its sphere cover the channels are the trace, alternating two-tensors and trace-free symmetric two-tensors. With the tangent planes regarded as ambient subspaces, their sections have respective parities even, odd and even. Indeed the endpoint colour reflection changes the sign of the alternating contraction. This description uses ambient tensor entries at antipodes.

\begin{theorem}[Compressed first shell]\label{dim}
Put $a_n=(n^2-n-2)/2$. The degree-two scalar shifts, lowest rough Laplacian eigenvalues, and combined minima are
\begin{localtable}
\[
\begin{array}{c|ccc}
 &\text{scalar shift}&\text{angular cost}&\text{minimum}\\\hline
 \text{trace}&a_n+n&0&a_n+n\\
 \text{alternating}&a_n+2&n-2&a_n+n\\
 \text{trace-free symmetric}&a_n&2&a_n+2
\end{array}
\]
\end{localtable}
Thus all three minima coincide exactly for $n=2$. For $n>2$ the tensor pair of the two-sphere generalizes to a lowest channel of multiplicity $(n+1)(n+2)/2-1$.
\end{theorem}
\begin{proof}
Use the same leading-axis metric as in Proposition~\ref{shell} with $W$ now $2\times n$. The angular inverse block is again $x^{-2}I+O(x^{-4}|Z|^2)$. The density shift is $j_n$. Use the three polynomials $|W|^2-n$, the first two-column determinant and the difference of the first two column norms squared. These represent the three orthogonal types under $O(n)$, with the colour reflection separating the alternating channel. The quartic and radial derivative expectations, multiplied by four, are respectively
\begin{localtable}
\[
 \begin{array}{c|ccc}
 &\mathrm{tr}&\mathrm{alt}&\mathrm{sym}_0\\ \hline
 4\langle\det(WW^t)\rangle &(n-1)(n+6)&n^2+3n+2&n^2+3n-6\\
 4\|D P\|^2&3n+2&n+2&n+2
 \end{array}
\]
\end{localtable}
Here the factors have unit norm, with $2DP=(n-|W|^2)P+W\cdot\partial_WP$. For the trace use the gamma law of $|W|^2$ of shape $n$ and rate one, and the vacuum mean $n(n-1)/4$ of the quartic. For the other two, conditioning on the first two columns adds $(n-2)|W_{12}|^2/2+(n-2)(n-3)/4$ to their squared minor, where $W_{12}$ denotes that submatrix. Its squared norm has weighted mean four. Homogeneous quadratic factors change the radial shape to $n+2$. Adding the density gives the scalar shifts in the first table of this subsection.

For either tangent two-tensor $T$, differentiation in the ambient space gives
$|\partial T|^2=|\nabla T|^2+2|T|^2$ after summing over tangent directions. Each index supplies one orthogonal normal contribution. For an odd alternating tensor the scalar spherical inequality on its entries gives the lower bound $n-2$. Equality is realized by $T(u)=\iota_u B$ for any constant ambient three-form $B$. Conversely equality requires linear entries, and tangency forces the coefficient tensor to be fully alternating.

For a constant symmetric traceless ambient matrix $A$, let $h=u^tAu$ and $T_A=A|_{u^\perp}+hg/n$, with $g$ the tangent metric. Differentiating in a geodesic frame as in Corollary~\ref{minima} gives $\nabla^*\nabla T_A=2T_A$. This map is injective by testing on eigenvector directions. A tensor orthogonal to all $T_A$ has zero ambient mean, by trace-freeness and tangency. Its even entries therefore have scalar Laplacian cost at least $2(n+1)$, giving rough cost at least $2n$. This proves both minimality and multiplicity.
\end{proof}

\subsection{All invariant shells for three matrices}
For $n=2$ choose oriented perpendicular frames. Resolve the four creation operators into the circular basis of colour and spatial rotations with weights $(++),(--),(+-),(-+)$. At total degree $2q$, zero colour weight gives occupation numbers
\[
 (i,j,q-i,q-j),\qquad 0\le i,j\le q.
\]
There are no odd-degree singlets. Put $d=i-j$, $h=i+j-q$. The spatial weight is $2d$ and $|d|+|h|\le q$ with $h+d\equiv q\pmod2$. The two frames need only be local.

\begin{theorem}[Compressed angular spectrum at fixed excitation]\label{angular}
Take $d\ge0$, pairing $d$ with $-d$ when positive. For each allowed $h$ the angular coefficients, after removing the common oscillator energy $4(q+1)\sqrt2 x$, are
\[
 \boxed{\quad
 \frac{3h^2-d^2+q^2}{2}+q-1+\ell(\ell+1)-4d^2
 \quad}
\]
with multiplicity $2\ell+1$ per entry. For $d=0$ take even $\ell\ge0$. For $d>0$ take every integer $\ell\ge2d$. Repeated entries contribute additively. A pair with $d>0$ has absolute Euler number $4d$ on the oriented cover.
\end{theorem}
\begin{proof}
\emph{Cancellation in the normal variables.}
Split the real matrix $W$ into the two orthogonal planes spanned by the real and imaginary parts of the first and third circular modes, respectively. Their squared lengths $v_1,v_2$ satisfy $(\det W)^2=(v_1-v_2)^2/4$. Denote total occupations within each plane by $N_a$ and the product of its two circular annihilators by $K_a$. The oscillator identities are
\[
 v_a=N_a+1+K_a+K_a^\dagger,\qquad
 D=\frac12\sum\limits_{a=1}^2(K_a-K_a^\dagger).
\]
Here $D$ acts on the full Gaussian times polynomial as the logarithmic radial derivative. Write $\{A,B\}=AB+BA$. Projection of the quartic to fixed total number gives
\[
 \frac14\left[(N_1-N_2)^2+
 \{K_1-K_2,K_1^\dagger-K_2^\dagger\}\right].
\]
The derivative cost is $\{K_1+K_2,K_1^\dagger+K_2^\dagger\}/4$. The exchange terms cancel exactly. The remainder on the specified occupations, including the density $-2$, is
\[
 h^2+ij+(q-i)(q-j)+q-1
 =\frac{3h^2-d^2+q^2}{2}+q-1 .
\]
This calculation uses both the quartic and the derivative terms. Keeping the quartic alone need not preserve the occupation lines. The metric error estimates of Proposition~\ref{shell} apply at each fixed $q$ by the same Gaussian moment bounds.

\emph{Descent and angular transport.}
Simultaneously reflecting the perpendicular colour and spatial frames interchanges $i,j$, preserving $h$. Choose both reflections about the first coordinate in their respective frames, so the circular vectors are conjugated without extra phases. At $d=0$ the occupation monomial is fixed and only even scalar harmonics descend. At $d>0$ the two weights are exchanged, so a section of one weight on the sphere fixes the other by the antipodal rule. This leaves one copy of the weight spectrum, without a parity restriction on $\ell$.

For clarity, lift a weight $2d$ section to a function on $SO(3)$ transforming on the right by that circle character. The horizontal sum of squares is the total rotation Casimir minus the vertical square. The spin-$\ell$ representation contains the weight once for every $\ell\ge2d$ and has dimension $2\ell+1$. This gives the stated rough spectrum, in agreement with the spin-weighted harmonic construction \cite{goldberg}. The real multiplicities equal these complex dimensions after complexification and descent. The plane rotates by $2d$ times the tangent angle, giving the Euler number by integration.
\end{proof}

\begin{corollary}[Selection of the largest weight]\label{selection}
The lowest coefficient is the minimum over allowed $(d,h)$ of
\[
 M_q(d,h)=\frac{q^2+3h^2-d^2}{2}+q-1+2d .
\]
For every $q\ge5$ the unique minimizing pair is $(q,0)$ and the minimum is $3q-1$ with multiplicity $4q+1$.
\end{corollary}
\begin{proof}
Subtracting $M_q(q,0)$ leaves $[3h^2+(q-d)(q+d-4)]/2$, strictly positive for $q>4$ and $d<q$. For $d=q$ the admissibility condition forces $h=0$.
\end{proof}
\begin{localtable}
\[
\begin{array}{c|l|r|r}
 q&\text{minimizing }(d,h)&\text{minimum}&\text{multiplicity}\\\hline
0&(0,0)&-1&1\\
1&(0,\pm1),(1,0)&2&7\\
2&(0,0)&3&1\\
3&(0,\pm1),(1,0),(3,0)&8&20\\
4&(0,0),(4,0)&11&18\\
5&(5,0)&14&21\\
6&(6,0)&17&25
\end{array}
\]
\end{localtable}
The linear angular cost $2d$ competes with the negative quadratic term $-d^2/2$. Consequently the largest curvature weight is selected beyond the last tie. This ordering compares states within the same oscillator shell. The argument does not provide estimates uniform in $q$ at growing radius.
\begin{figure}[!htb]
\centering
\includegraphics[width=.98\linewidth]{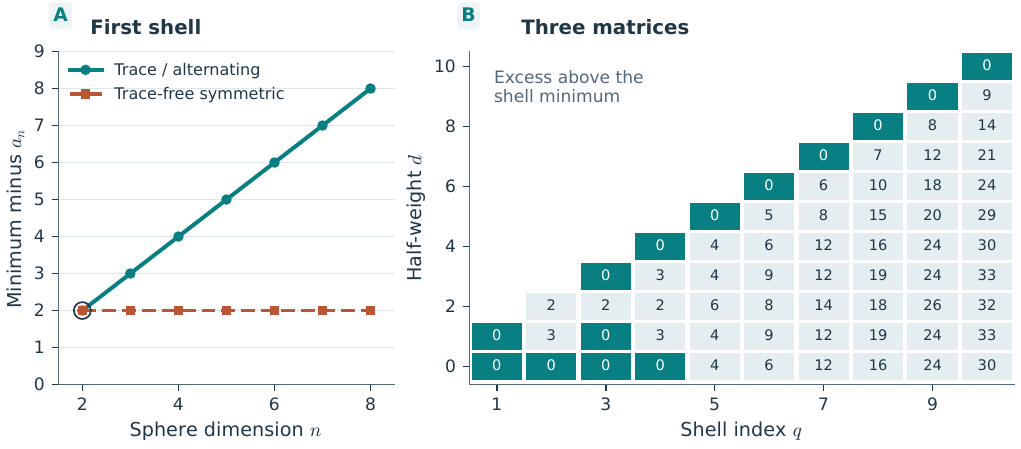}
\caption{Left, the three-way equality separates as soon as $n>2$. Right, for $n=2$ each cell gives the least $M_q(d,h)$ at the indicated weight minus the shell minimum. Dark cells are minimizing weights. Starting at $q=5$ only the upper diagonal survives.}
\end{figure}

\subsection{A Casimir identity behind the cancellation}\label{casimirs}
The circular calculation has an extension to $n=b-1$ spatial tangent dimensions. It needs circular creation operators only in the colour plane. Write $p_i^\dagger,m_i^\dagger$ for the two colour weights, and use $p_i,m_i$ for annihilation. After complexification the degree-$2q$ singlet fibre is
$\operatorname{Sym}^q\mathbb C^n\otimes\operatorname{Sym}^q\mathbb C^n$.
Let $C_p,C_m$ be the positive rotation Casimirs on the two factors, and $C_\Delta$ the Casimir under simultaneous spatial rotation. Our normalization is $l(l+n-2)$ on harmonic tensors of degree $l$. Denote by $B_{n,q}$ the local coefficient of $x^{-2}$ including the Jacobian, quartic and radial derivative terms, before adding the angular Laplacian.

\begin{theorem}[Compressed rotation identity]\label{cas}
\[
 \boxed{
 B_{n,q}=
 \frac{q(q+n)+n(n-3)}2 I
 +\frac34(C_p+C_m)-\frac12 C_\Delta .}
\]
The sum of the two separate Casimirs survives the exchange of the factors in the projective descent. The identity concerns a fixed shell and does not assert an additional symmetry of the full Hamiltonian.
\end{theorem}
\begin{proof}
Put $A=p\cdot p$, $B=m\cdot m$, $K=p\cdot m$, $T=p^\dagger\cdot m$. If $z=W_1+iW_2$ for the two real oscillator rows of Proposition~\ref{shell}, choose phases so that $z=p^\dagger+m$. Thus
\[
 4\det(WW^t)=|W|^4-|z\cdot z|^2,\quad
 |W|^2=N_p+N_m+n+K+K^\dagger,\quad
 z\cdot z=A^\dagger+B+2T .
\]
The width derivative is $(K-K^\dagger)/2$. Keeping only number-preserving terms in the quartic and adding the derivative norm gives
\[
 \frac{(2q+n)^2}{4}I+
 \frac{\{K,K^\dagger\}}2
 -\frac{AA^\dagger+B^\dagger B+4T^\dagger T}{4}.
\]
Here $[K,K^\dagger]=2q+n$ and $[A,A^\dagger]=4q+2n$ on the sector, so the scalar commutators cancel. Expand the generators $p_i^\dagger p_j-p_j^\dagger p_i$ and their $m$ counterparts. Their negative squares and mixed products give
\[
 \begin{aligned}
 C_p&=q(q+n-2)I-A^\dagger A,\qquad
 C_m=q(q+n-2)I-B^\dagger B,\\
 \frac12(C_\Delta-C_p-C_m)&=T^\dagger T-qI-K^\dagger K .
 \end{aligned}
\]
Substitution and addition of $j_n=n(n-6)/4$ give the formula. Thus the exchange cancellation in two tangent dimensions is one realization of an invariant operator identity. An exact finite check in five tangent dimensions through $q=4$ is supplied in the supplement. It applies the coordinate minors and width derivative before number projection, and compares with the three rotation Casimirs on every monomial of the singlet sector (4900 columns at $q=4$). Integer polynomial coefficients are used after multiplying the identity by four.
\end{proof}

\subsection{Threshold for the highest tensor type}
Harmonic decomposition in the two factors gives degrees $a,b'$ independently in $\{q,q-2,\ldots\}$ down to zero or one. Put $s=a+b'$. The largest symmetric traceless type has rank $s$. We give the argument for $n\ge3$ and use Theorem~\ref{angular} in dimension two. We use the usual rotation Casimir and orthogonal branching rules \cite{gw}. All ranks in the following statement refer to spatial tensors.

\begin{theorem}[Threshold in the compressed shell]\label{thresholdall}
Let $B_0=[q(q+n)+n(n-3)]/2$ and let $s_0=0$ for even $q$ and $s_0=2$ for odd $q$. The lowest combined angular coefficient on the projective base is
\[
 B_0+\min\{F_n(s_0),F_n(2q)\},
 \qquad F_n(s)=\frac{s(2n+4-s)}8 .
\]
For even $q>0$ the maximal rank wins strictly over the low endpoint if $q>n+2$. For odd $q>1$ it wins strictly if $q>n+1$. The endpoints tie at equality. Above the corresponding threshold only the top rank $2q$ minimizes.
\end{theorem}
\begin{proof}
At fixed $a,b'$ the largest possible diagonal Casimir is $c_s=s(s+n-2)$, attained on the symmetric traceless type. For other types the loss is at least $2s$ when such types occur. To see the bound, use the full tensor power of degree $s$. The diagonal Casimir there is
\[
 s(n-1)I+2\sum\limits_{i<j}(P_{ij}-Q_{ij}),
\]
where $P$ interchanges slots and $Q$ contracts and reinserts the metric, a nonnegative operator. This follows by expanding the mixed generators in the defining representation. Off the symmetric tensors the sum of transpositions is at most $\binom{s}{2}-s$, by the content formula for partitions (the largest nontrivial value occurs at $(s-1,1)$). Within the symmetric tensors traces lower the rank by at least two, costing at least $c_s-c_{s-2}=4s+2n-8\ge2s$ for $s\ge2$, $n\ge2$. Indeed moving a removable box to the end of row one increases the sum of column-minus-row contents, so the largest nontrivial value is achieved just before the last move to a single row. Here $s$ is even. The bound on the full power applies to the restricted product.

The top type has lowest rough energy $s$ on the sphere. Indeed the horizontal Laplacian is the $SO(n+1)$ Casimir minus $c_s$. A representation containing the tangent type has first highest-weight coordinate at least $s$ by restriction. In the normalization $\sum_i\lambda_i(\lambda_i+n+1-2i)$ its Casimir is at least $s(s+n-1)$, attained by rank-$s$ spherical harmonics. Equivalently project a constant ambient traceless symmetric tensor to its tangential traceless part. For $s=0$ use constants. For any lower type the Casimir loss alone costs at least $s$ in Theorem~\ref{cas}, and the rough energy is nonnegative. Hence the lower bound for the combined coefficient is
\[
 B_0+\frac34(c_a+c_{b'})-\frac12 c_s+s
 = B_0+F_n(s)+\frac38(a-b')^2 .
\]
The same bound for $n=2$ follows directly from the two circular weights, whose absolute degrees are $a,b'$. For opposite signs the loss of diagonal Casimir is $4ab'\ge2(a+b')$ if both are positive.

Strict concavity of $F_n$ puts its minimum at an endpoint. At both endpoints $a=b'$ is admissible. Embed the top tensor by distributing its indices equally over the two symmetric factors and filling the remaining indices by metric traces. This is exchange-even and the tangential projection from ambient rank $s$ is even at the antipodes, so the minimum descends. For $s=2q$ above threshold the Casimir loss for any other type is strictly greater than $2s$ or else its rough energy is positive. In fact equality in the bound would require a parallel tensor. The sphere holonomy $SO(n)$ then forces zero diagonal Casimir, incompatible with a loss of only $2s$ when $c_s>2s$. Comparing the two endpoint values gives the thresholds.
\end{proof}

For $n=2$ the thresholds recover both last ties in Corollary~\ref{selection}. For $n=3$ the odd and even indices first select the top endpoint strictly at $q=5$ and $q=6$, respectively. For $n=4$ the two ties occur at $5$ and $6$. The underlying competition is between linear transport cost and a quadratic preference for the highest diagonal Casimir.

\subsection{The rectangular sector and its dimension shift}\label{bridge}
Fix $b=n+1\ge6$ and an integer $l\ge1$. Write $[d_1,d_2,\ldots]_m$ for the complex trace-free tensor representation of $O(m)$ with the indicated row lengths. We retain the full orthogonal group, including both chiral parts together at middle dimension. There are two different rectangles in this calculation. The three-row rectangle is a spatial symmetry of the original problem. The two-row rectangle describes the oscillator over a fixed leading direction.

\begin{theorem}[Full operator on the rectangular sector]\label{complete}
On the gauge-invariant spatial isotypic component $[l,l,l]_b$ the Hamiltonian is unitarily equivalent to the identity on $[l,l,l]_b$ tensored with the bi-orthogonally invariant scalar Hamiltonian in $b+2l$ matrices. This holds in the whole space and with the walls of Theorem~\ref{wall}. In particular its exterior bottom, with $N=n+2l$ and $c_l=2\sqrt2\,N$, is
\[
 c_l R+z_1 c_l^{2/3}
 +\frac{1}{R^2}\left(\frac{N(N-3)}{2}-\theta N^2\right)+O(R^{-3}).
\]
Its multiplicity within this component is $\dim[l,l,l]_b$.
\end{theorem}
\begin{proof}
We detail the completeness step in the classical dimension-shift construction \cite{gu,gw,howe}. A polynomial covariant with values in the rectangle can be formed by contracting invariant tensors against the three rows of $X$. By the orthogonal first fundamental theorem these tensors are sums of pairings. Pairings between output slots vanish after trace-free projection. Pairings between input slots give entries of $G$. Each remaining column of three output slots must be antisymmetrized, so it uses each of the three rows once. Thus every such covariant is a scalar Gram polynomial times the trace-free Young projection of
\[
 (X_1\wedge X_2\wedge X_3)^{\otimes l}.
\]
It is nonzero by pairing with the null frame of Section~\ref{intertwine}. The orbit of this null test spans the dual by irreducibility under $O(b)$. Consequently the component functions are spanned by the null powers there. Gauge averaging leaves precisely conjugation-invariant Gram factors, since the column character is trivial on $SO(3)$ and conjugation by $-I$ acts trivially.

For clarity, on the compact Stiefel fibre polynomial restrictions are dense by Stone--Weierstrass. Isotypic projection preserves polynomials, and the same pairing argument at $G=I$ leaves a single copy. At arbitrary positive $G$, the row change $G^{1/2}$ multiplies the tensor by $(\det G)^{l/2}$. Fibre integration therefore gives a fixed invariant inner product times $(\det G)^l$, by Schur's lemma. Disintegration proves surjectivity for measurable square-integrable profiles as well. Proposition~\ref{criterion} gives the form identity on smooth profiles away from deficient rank. Such profiles are a core on both sides by the capacity cutoff there and compact group projection (on full rank the fibre coefficients are smooth by integration). The wall condition is unchanged. The shifted ground state is simple by positivity on the connected domain and hence invariant. Theorem~\ref{wall} now applies.
\end{proof}

\paragraph{The normal polynomial.}
Choose a unit leading axis $u$ and transverse rows $w_1,w_2\in u^\perp$. Write $D_j(v_1,\ldots,v_j)$ for the determinant of their pairings with $c_1,\ldots,c_j$ from the null frame. In singular coordinates the multiplier is exactly
\[
 x^l D_3(u,w_1,w_2)^l
\]
when the rows are unscaled. The transverse polynomial is annihilated by every mixed row contraction of derivatives. Indeed the full contractions vanish by nullity, and the subtracted normal derivatives vanish because adding $u$ to a transverse row leaves the determinant unchanged. Hence it belongs to oscillator degree $2l$ after multiplication by the vacuum. Column antisymmetry and trace removal put it in $[l,l]_n$. The colour reflection acts by $(-1)^l$, compensated by $u\mapsto-u$.

\begin{theorem}[Compressed angular cost of the rectangular state]\label{penalty}
Assume $n=b-1\ge5$. At $n=5$ the signed third weights $\pm j$ of $SO(6)$ have the same Casimir and are grouped under $O(6)$. In shell $q=l$, restrict to the tangent type $[l,l]_n$. The exact rectangular family has combined flat-wall coefficient $N(N-3)/2$. Its excess over the minimum \emph{within this tangent type} is
\[
 \boxed{\delta_{n,l}=l(l+n-5)-t(t+n-5),\qquad t=l\bmod 2.}
\]
The minimum is realized by spatial type $[l,l,t]_{n+1}$, with zero final row omitted. Thus the exact family minimizes in this channel precisely for $l=1$ among positive $l$.
\end{theorem}
\begin{proof}
The two circular factors have harmonic degrees $l,l$ since all traces vanish. With the convention
$C_m(d)=\sum_i d_i(d_i+m-2i)$,
the tangent Casimir is $2l(l+n-3)$. Theorem~\ref{cas} gives the local coefficient
\[
 B_{\rm rect}=\frac{n(n-3)}2+l(l+n).
\]
The rough Laplacian adds the ambient Casimir less the tangent one, by the homogeneous sphere connection. For $[l,l,l]_{n+1}$ the difference is $2l+l(l+n-5)$. Addition gives exactly the shifted coefficient.

To minimize, sections on the sphere can be written as functions of $u$ taking values in ambient trace-free two-row tensors, tangential in every slot. Polynomial approximation followed by tangential trace-free projection is dense. Their spatial types have at most three rows by the tensor product with symmetric powers (the ordinary Pieri rule followed by metric trace removal). Equivalently one can use polynomials in the axis and two auxiliary vector arguments. Thus there are no extra determinant twists from longer columns. Orthogonal interlacing \cite{gw} with $[l,l]_n$ forces the ambient rows to be
$(l+r,l,j)$ with $r\ge0$, $0\le j\le l$, taking the absolute last weight in dimension six. The antipodal condition requires $r+j\equiv l\pmod2$ since the tangent tensor has even degree. The rough energy is
\[
 2l+r(2l+n-1+r)+j(j+n-5).
\]
For $n\ge5$ this is minimized at $r=0,j=t$ since one increment of $r$ costs $2l+n$, more than $n-4$.

For an explicit attaining section take the tangent trace-free projection of
\[
 D_3(u,w_1,w_2)^t D_2(w_1,w_2)^{l-t}.
\]
Products of nested flag minors give the indicated ambient type by the highest-weight construction \cite{gw}. In detail, triangular changes of the null columns preserving their flag act by the product of their initial diagonal characters, with weights $(l,l,t)$. Projection is equivariant. At $u=e_5$ this polynomial reduces up to sign to $D_2(w_1,w_2)^l$, already trace-free and nonzero. Its two transverse columns give the required colour character, and the axis parity is correct. Subtraction gives the formula.
\end{proof}

\paragraph{Why the cheaper state is different.}
The rectangular spatial sector cannot occur below degree $2l$. Interlacing forces the first two tangent rows to have length $l$, requiring at least $2l$ vector slots. At that degree the two-row oscillator contains the rectangle once by the Pieri rule. In contrast, the cheaper spatial type already occurs in degree $l+t$. In creation variables $p,m$ of opposite colour weights a witness is
\[
 D_3(u,p,m)^t
 \big[D_2(u,p)D_2(u,m)\big]^{(l-t)/2}.
\]
It is nonzero as a polynomial (take $u=e_1$ and generic tangent arguments), has balanced weights and the same flag character. Exchanging $p,m$ and reversing $u$ leaves it invariant. Interlacing requires at least $l+t$ slots, so this is its first occurrence. This permits lower channels by symmetry. A nonzero dynamical coupling does not follow from occurrence alone.

For example, with $b=6$ and $l=2$, the local coefficient is $19$. The exact state adds $8$ units of angular energy and the cheaper state adds $4$. Thus $27$ agrees with the nine-dimensional sphere coefficient after the shift to ten matrices, while $23$ belongs to a spatial type already present in degree two. Neither comparison minimizes over all tangent types, which is the separate problem of Theorem~\ref{thresholdall}.

\subsection{The first coupling between adjacent shells}\label{transition}
We use the undressed oscillator basis of Theorem~\ref{cas}, flat radial measure and the flat wall. There is a distinction between the energy of a compressed channel and the matrix elements omitted by compression. In the present example both can be read from a flag of null subspaces.

\paragraph{The flag.}
Assume $n=b-1\ge5$ throughout this calculation. Let $E_2\subset E_3\subset\mathbb C^b$ be the null flag spanned by the first two and all three columns of $C$. Write $\mathcal L_i=\det(E_i)^*$ for the dual determinant bundles. The algebraic input is the classical highest-weight description of sections on flags (Borel--Weil, see \cite{gw,borelweil}). In our conventions a product of $l-j$ two-minors and $j$ three-minors gives a section of
\[
 \mathcal L_2^{\,l-j}\otimes\mathcal L_3^{\,j}.
\]
Indeed a flag-adapted frame change multiplies the evaluation by the corresponding powers of its two initial determinants. The resulting weight is $(l,l,j)$, up to dualizing the section space. At $j=l$ only the isotropic Grassmannian of three-planes is needed. At $j=0$ only the two-plane matters. In even middle dimension we include both components. The metric calculation below uses only the explicit minors.

Set $0\le j\le l$, $l-j=2h$. Use $p,m$ as commuting creation variables with monomial squared norms $\alpha!\beta!$ for $p^\alpha m^\beta$. Put
\[
 A=D_3(u,p,m),\quad B=D_2(p,m),\quad U=D_2(u,p),\quad V=D_2(u,m).
\]
Let $\Pi$ project orthogonally to the common kernel of the three trace operators in $p,m$. In each bidegree this amounts to working modulo the ideal generated by $p^2,p\cdot m,m^2$, by adjointness of differentiation and multiplication. Define
\[
 f_k=\Pi\big[A^j B^{2h-2k}(UV)^k\big],\qquad 0\le k\le h .
\]
These states have shell index $q=l-k$. They descend under $(u,p,m)\mapsto(-u,m,p)$ and carry the same spatial flag character. At $k=0$ the determinant powers already have rectangular Young symmetry, and trace removal preserves it. At $k=h$ the degree is $l+j$, the smallest permitted by interlacing.

\begin{theorem}[Projected adjacent-shell matrix element]\label{chain}
For $n\ge5$ use both signs of the third weight when $n=5$ and $j>0$, with the formula read in each chirality. Write $H_{q+1,q}$ for the block between oscillator shells, with the indicated projections to trace-free polynomials in the target. For $1\le k\le h$ and $q=l-k$,
\[
 \boxed{\displaystyle
 \Pi H_{q+1,q} f_k=
 \frac{3 k^2}{\sqrt2\,x^5} f_{k-1}+O(x^{-8}).}
\]
Here the formula acts on the angular factors with the same radial test on the input. The remainder is in angular and oscillator norm for fixed degrees, with exponentially small cutoff errors on smooth radial tests. In particular every step has a nonzero leading matrix element. The polynomials in this formula are unnormalized. We call $q\to q+1$ raising, so the index $k$ decreases by one. Lowering always denotes the adjoint direction $q+1\to q$.
\end{theorem}
\begin{proof}
After conjugation by the square root of the density, all terms except the angular metric preserve tangent $O(n)$ types. This includes radial differentiation of the oscillator width, the quartic and the scalar Jacobian potential. A degree $2q$ polynomial cannot supply a trace-free type with $2q+2$ boxes. Indeed harmonic tensors in two vector variables have at most two rows and contractions only remove slots. Thus these terms give zero under the stated projection, including the radial derivative terms.

Put $M=Z^tZ/x^2$. The spatial inverse strip metric in Proposition~\ref{shell} is exactly
\[
 x^{-2}(I+M)(I-M)^{-2}
 =x^{-2}(I+3M+O(M^2)).
\]
This follows on each singular direction by inverting its two by two strip block. The tensor is horizontally parallel in transported frames. The identity term preserves degree. With $W=(\sqrt2 x)^{1/2}Z$, the raising part of $(W^tW)_{ab}$ is $(p_a m_b+m_a p_b)/2$ by the circular convention of Theorem~\ref{cas}. The first possible contribution is therefore
\[
 -\frac{3}{\sqrt2 x^5}\Pi\,(\nabla^2 f_k)_{\rm sym}(p,m).
\]
The Hessian acts on the section before its two indices are contracted with creation variables. The next metric term has order $x^{-8}$ by fixed Gaussian moments. One may insert the radial transverse cutoff of Proposition~\ref{shell} throughout.

For a tangent direction $z$ along a sphere geodesic, the ambient derivatives are $u'=z$, $z'=-|z|^2u$, $p'=-(z\cdot p)u$, $m'=-(z\cdot m)u$ under parallel transport. Polarize in $z=p,m$ after differentiating. Modulo the trace ideal only differentiation of the explicit $u$ survives, since every transport or acceleration term contains a contracted pair. Traces removed at the input stay in the ideal by metric compatibility. Hence it suffices to substitute $u+sp+rm$ for $u$ and take the mixed derivative. The three-minor $A$ and $B$ are unchanged, whereas
\[
 U\longmapsto U-rB,\qquad V\longmapsto V+sB.
\]
The coefficient of $sr$ is $-k^2$ times the preceding polynomial, proving the formula. Finally $f_0$ is nonzero at $u=e_5$, where it equals $B^l$ for the standard null frame. The derivative identity inductively implies nonvanishing of every $f_k$.
\end{proof}

The angular saving relative to the exact rectangle is $(l-j)(l+j+n-5)$ by the Casimir computation of Theorem~\ref{penalty}. The number of lowering steps to the first allowed shell is $(l-j)/2$. Both vanish at $j=l$. Taking $j=t$ gives the angular minimizer. This is a chain of projected matrix elements. It gives neither an invariant finite chain nor a transition rate for the time-dependent equation.

\begin{corollary}[Unit states for the first pair]\label{unitpair}
For $l=2,j=0$, normalize the two sections in sphere and Fock norm. With the phases above the off-diagonal entry is
\[
 \frac{3}{x^5}\sqrt{\frac{b(b-1)(b-4)}{b-3}}+O(x^{-8}).
\]
In particular its leading coefficient for six matrices is $6\sqrt5$.
\end{corollary}
\begin{proof}
Use $c_i=e_{2i-1}+i e_{2i}$ and $s=\sum_{i=1}^4u_i^2$. The two sections are
\[
 f_1=UV,\qquad f_0=B^2+\frac{p^2V^2+m^2U^2-2(p\cdot m)UV}{n-2}.
\]
To see this, write $B=p^tFm$, $U=a^tp$, $V=a^tm$ on the tangent plane. Nullity of the ambient two-frame gives $F^tF=-aa^t$, $a^ta=0$ and $|a|^2=2s$. Applying the three traces verifies the projection. The two nonzero Hermitian singular values of $F$ are both $\sqrt{4-2s}$, since the determinant of the Hermitian Gram matrix of the two projected columns is $4-2s$. In a unitary frame the squared Fock norm of $B^2$ is thus $12(4-2s)^2$. Pair the correction with $B^2$ by moving each quadratic factor to its adjoint trace. The two pure traces give $-4|a|^4$ each and the mixed term gives $-4|a|^4$. Hence
\[
 \|f_1\|_{\rm Fock}^2=4s^2,\qquad
 \|f_0\|_{\rm Fock}^2=12(4-2s)^2-\frac{48s^2}{n-2}.
\]
Averaging with $\mathbb E s=4/b$ and $\mathbb E s^2=24/[b(b+2)]$ gives the squared norm ratio $2b(b-1)(b-4)/(b-3)$. Apply Theorem~\ref{chain}.
\end{proof}

\paragraph{Six matrices and the Klein quadric.}
The case $b=6$ has a useful classical model. Identify $\mathbb C^6$ with $\bigwedge^2 L$ for $L=\mathbb C^4$, using wedge product into a chosen volume line as the quadratic pairing. Null bivectors are decomposable. A projective plane on the Klein quadric represents a family of pairwise incident lines. Two distinct members meet at a point and span a plane. Every other member passes through that point or lies in that plane, and a member outside the plane excludes any planar member missing the point. Thus the maximal families correspond to $v\wedge L$ and $\bigwedge^2 H$ for a point $[v]$ or hyperplane $H$. This gives the two components $\mathbb P(L)$ and $\mathbb P(L^*)$ of the maximal isotropic Grassmannian. On the first component the tautological three-plane is $S\otimes(L/S)$ for the tautological line $S$, so its dual determinant is $\mathcal O(2)$ up to a constant line. The dual calculation gives the same answer on the other component. This is the Pl\"ucker versus spinor distinction for maximal isotropic planes \cite{kuzspin}. Consequently the exact rectangle has multiplicity
\[
 2\binom{2l+3}{3}
\]
by counting homogeneous polynomials on the two components. At $l=1$ this gives $20$ and at $l=2$ it gives $70$. The cheaper $j=0$ family instead uses isotropic two-planes, or pencils of lines through a point in a plane. This incidence description concerns the representation parameters of the states.

\subsection{First-order factors and unit matrix elements}\label{gradients}
The coefficient $k^2$ of Theorem~\ref{chain} depends on the polynomial normalization. We now determine the coupling between unit states for every step. The intermediate derivative carries nonzero colour weight, so one must temporarily work on the sphere cover before returning to the singlet.

Keep $l,j$ fixed. For nonnegative $a,b'$ with $d=a+b'\le l-j$, set $r=l-d$ and
\[
 F_{a,b'}=\Pi[A^jB^{r-j}U^aV^{b'}],\qquad
 G_p=\Pi\,p\cdot\nabla,\qquad G_m=\Pi\,m\cdot\nabla .
\]
Here $b'$ is an exponent, distinct from the number of matrices. On these sections the calculation modulo traces in Theorem~\ref{chain} gives
\[
 G_p F_{a,b'}=b' F_{a,b'-1},\qquad
 G_m F_{a,b'}=-a F_{a-1,b'} .
\]
A term with zero prefactor is omitted. In particular $f_k=F_{k,k}$ and
$-G_pG_m f_k=-G_mG_p f_k=k^2f_{k-1}$. These are projected covariant gradients. Their product factors the raising term on this family without requiring a spin structure.

\begin{theorem}[Projected unit coupling along the flag]\label{normalized}
Write $\widehat f_k=f_k/\|f_k\|$ in the sphere and Fock norm. For $r=l-2k$ and $1\le k\le(l-j)/2$ put
\[
 T_r=\frac{(l+r+n-2)(r-j+1)(r+j+n-4)}{2r+n-4}.
\]
In the phases of Theorem~\ref{chain} the unit matrix element from $\widehat f_k$ to $\widehat f_{k-1}$ is
\[
 \boxed{\displaystyle
 \frac{3k}{\sqrt2\,x^5}\sqrt{T_rT_{r+1}}+O(x^{-8}).}
\]
\end{theorem}

\begin{proof}
\emph{The two-row bundle.}
At fixed $r$ the representatives have tangent type $[l,r]_n$. Indeed the $r$ determinants in the two variables give antisymmetric pairs and the $d$ remaining linear factors use the same covector. At $b'=0$ this is the Young highest vector condition $p\cdot\partial_m F_{d,0}=0$ in bidegree $(l,r)$, together with all trace conditions. Mixing the two variables generates the remaining weights. The trace-free projection commutes with unitary mixing since the trace ideal and its orthogonal complement are invariant. The sections are nonzero by the derivative formulas and nonvanishing at $d=0$. Each carries the same ambient type $[l,l,j]_{n+1}$.

\emph{A Weitzenb\"ock calculation.}
We give the details to fix signs in the generalized-gradient method \cite{sw}. Write
\[
 c_r=l(l+n-2)+r(r+n-4),\qquad
 E_r=2l(l+n-2)+j(j+n-5)-c_r .
\]
Thus $E_r$ is the rough energy. For a unit section of this ambient type in $[l,r]_n$, denote the squared norms of the orthogonal projections of its gradient to
$[l,r+1]$, $[l,r-1]$, $[l,r,1]$ by $u_r,v_r,w_r$, respectively. Absent summands have norm zero. These exhaust the possibilities by the vector tensor product rule and interlacing with $(l,l,j)$, which fixes the first row. The third summand must be retained for general $j$. For $n=5$ its three-row notation includes the orthogonal determinant twist, and for $n=6$ we combine the two middle chiralities. Branching is multiplicity free, so the numbers are independent of the unit section by equivariance.

Let $E_{ij}=e_i e_j^t-e_j e_i^t$ and let $\rho$ be the infinitesimal tangent bundle representation on the fibre. On vector times fibre set
$\mathcal B=-\sum_{i<j} E_{ij}\otimes\rho(E_{ij})$.
The mixed Casimir gives eigenvalues $(c_{\rm target}-c_r-n+1)/2$, hence $r-1,-(r+n-3),-2$ respectively. In a normal frame the curvature of the unit sphere is $[\nabla_i,\nabla_j]=\rho(E_{ij})$ at the point. Therefore
\[
 \nabla^*\mathcal B\nabla
 =\sum\limits_{i<j}\rho(E_{ij})[\nabla_i,\nabla_j]=-c_r I .
\]
Combining this identity with $u_r+v_r+w_r=E_r$ eliminates $w_r$ and gives
\[
 (r+1)u_r-(r+n-5)v_r=2E_r-c_r .
\]

\emph{Reversing the gradient.}
Let $D_r=\dim[l,r]_n$. Then $v_j=0$ and $D_r v_r=D_{r-1}u_{r-1}$ for $r>j$. Indeed realize sections on the homogeneous sphere by projecting an ambient vector onto the fibre at each rotated frame. The integrated squared norm for a unit vector is $D_r$ divided by the ambient dimension, by Haar averaging. The derivative in direction $i$ inserts the ambient generator $E_{i,n+1}$ up to sign. Projecting to a neighbouring type in the vector times fibre selects exactly that neighbouring input summand by equivariance. Summing the squared derivatives over an ambient orthonormal basis therefore gives the sum of squared Hilbert--Schmidt norms of the blocks between the two summands. Reversing the blocks preserves this sum by skew adjointness, proving the relation.

For $r>j$ the Weyl dimension formula \cite{gw} gives
\[
 \frac{D_{r-1}}{D_r}
 =\frac{(l-r+2)(l+r+n-4)(2r+n-6)r}
 {(l-r+1)(l+r+n-3)(2r+n-4)(r+n-5)} .
\]
Substitution into the recurrence, starting at $r=j$, yields
\[
 u_r=\frac{l-r}{r+1}T_r .
\]
In particular $u_l=0$. The initial step uses $v_j=0$ directly, avoiding a dimension ratio at $j=0$.

\emph{From orthogonal projection to creation variables.}
On $F_{d,0}$ the operation $G_m$ amounts to multiplying the gradient by $m$ and projecting to the trace-free Young type $[l,r+1]$. The explicit derivative formula ensures the output already has that symmetry. The adjoint of this symbol on a target polynomial $P$ is $(\partial_{m_i}P)_i$. These derivatives remain trace-free and are killed by $p\cdot\partial_m$. Their squared norms sum to $(r+1)\|P\|^2$ by the Fock number operator. Thus the squared norm gain of $G_m$ is $(r+1)u_r=dT_r$.

At fixed $d$ the norms of the $F_{a,b'}$ are proportional in square to $a!b'!/d!$ by the invariant norm on the symmetric power of the two mixing variables, the determinant factor being unitary. Equivalently apply $m\cdot\partial_p$ and its adjoint successively. Hence the squared gains of $G_m,G_p$ are $aT_r,b'T_r$ respectively. Starting at $(k,k)$ the two gains multiply to $k^2 T_rT_{r+1}$. The sign follows from the polynomial calculation.
\end{proof}

For $l=2,j=0$ this independently recovers Corollary~\ref{unitpair}. For $b=6,l=4,j=0$ the two unit coefficients, in order from the lowest degree upwards, are $8\sqrt{21}$ and $108\sqrt7/7$. They multiply $x^{-5}$.

\paragraph{Size of the coupling.}
The leading oscillator separation between these two singlet shells is $4\sqrt2\,x$. In a frozen two-level truncation with diagonal difference $4\sqrt2\,x+o(x)$ and off-diagonal entry $m x^{-5}+o(x^{-5})$, direct diagonalization moves the lower level by
\[
 -\frac{|m|^2}{4\sqrt2}\,x^{-11}+o(x^{-11}).
\]
The upper level moves by the opposite amount. This estimate measures the contribution of the chosen pair in isolation. It gives no error bound of order $x^{-11}$ for the full eigenvalue, since the calculation omits the other channels and radial terms.

\subsection{Twistor bidegree and angular energy in six matrices}\label{incidence}
In the notation of the Klein model, the pencil through $[v]$ in $H=\ker\eta$ gives the isotropic two-plane $E_2=v\wedge H$. This identifies its parameter space with
\[
 \mathcal I=\{([v],[\eta])\in\mathbb P(L)\times\mathbb P(L^*):\eta(v)=0\}.
\]
It is the compact incidence model of projective ambitwistor space, parametrizing lines on the complex Klein quadric \cite{amb}. Each pencil lies in exactly one maximal family of each kind. Choosing which family supplies $E_3$ gives two copies of $\mathcal I$ for the flag. This complex geometry labels the representations. The angular derivative itself acts on the real sphere.

Write $S=\mathbb Cv$. Since $E_2=S\otimes(H/S)$, one has $\det E_2=S\otimes\det H$ and hence $\mathcal L_2=\mathcal O(1,1)$ up to a constant determinant line. On the point component $\mathcal L_3=\mathcal O(2,0)$ and on the dual component it is $\mathcal O(0,2)$. Consequently the two section bidegrees are
\[
 (\alpha,\beta)=(l+j,l-j)\quad\text{and}\quad(l-j,l+j).
\]
For $j=0$ the section descends to the pencil space and is counted once. For $j>0$ the two choices give the two chiral summands. The dimension per bidegree follows by quotienting bihomogeneous polynomials by the incidence equation, since the first cohomology of $\mathcal O(\alpha-1,\beta-1)$ on the product vanishes for nonnegative degrees. It is
\[
 \binom{\alpha+3}{3}\binom{\beta+3}{3}
 -\binom{\alpha+2}{3}\binom{\beta+2}{3}
 =\frac{(\alpha+1)(\alpha+2)(\beta+1)(\beta+2)(\alpha+\beta+3)}{12}.
\]

\begin{corollary}[Incidence degrees]\label{bidegree}
For $n=5$ the saving in the flat inverse-square coefficient relative to the exact rectangle, and the number of projected adjacent steps in Theorem~\ref{chain}, are respectively
\[
 \boxed{\displaystyle \delta=\alpha\beta,\qquad
 h=\frac{\min(\alpha,\beta)}2 .}
\]
On choosing $\alpha\ge\beta$, the unit coupling formula uses
\[
 T_{l-2k}=\frac{(\alpha+\beta-2k+3)(\beta-2k+1)(\alpha-2k+1)}
 {\alpha+\beta-4k+1}.
\]
\end{corollary}
\begin{proof}
Substitute $n=5$ and the two degrees into $(l-j)(l+j+n-5)$, $h=(l-j)/2$ and Theorem~\ref{normalized}.
\end{proof}

Thus a section pulled back from a single twistor factor has zero saving and no lower step. At $l=2$ the pure bidegrees $(4,0),(0,4)$ give $35+35$ states. The mixed bidegree $(2,2)$ has dimension $84$, saves four units and admits one step. The step preserves the bidegree. It connects different oscillator realizations of one representation and does not couple the $70$ states to the $84$. No Penrose transform or space-time field equation is assumed.

\subsection{An angular operator for the saving}\label{saving}
There is a distinction between an Euler operator on a homogeneous coordinate ring and a differential operator on the sphere. We give both realizations and specify the space on which they agree. The spectral resolution of generalized gradient squares on spheres belongs to Branson's theory \cite{branson}. Polynomial models of solutions of first Bernstein--Gelfand--Gelfand equations on homogeneous spaces are also classical \cite{bgg}. Here we use the particular parity and normalization selected by the normal oscillators.

On the unit sphere $S^n$, $n\ge5$, let $\mathcal V_l$ be the tangent tensor bundle of type $[l,l]_n$, $l\ge1$. Use ambient-entry parity $(-1)^l$ as required by the colour reflection. Denote the three orthogonal components of its covariant derivative by
\[
 P_+:\ [l+1,l],\qquad P_-:\ [l,l-1],\qquad P_3:\ [l,l,1],
\]
where the displayed labels specify the targets. These are orthogonal projections with no extra symbol factors. In particular $P_-$ is the normalized divergence component. Set
\[
 \mathcal K_l=\ker P_+,\qquad
 \mathcal S_l=l(l+n-3)I-\nabla^*\nabla .
\]
The scalar here is exactly the rough energy of the protected rectangular family. We use $\mathcal K_0=\mathbb C$ and $\mathcal S_0=0$.

\begin{theorem}[Two first-order tests]\label{tests}
On the full bundle one has
\[
 2\mathcal S_l=(l+n-5)P_-^*P_--(l+2)P_+^*P_+ .
\]
On the stipulated parity subspace,
\[
 \mathcal K_l=\bigoplus_{\substack{0\le j\le l\\j\equiv l\pmod2}}[l,l,j]_{n+1},
 \qquad
 \mathcal K_l\cap\ker P_-=[l,l,l]_{n+1}.
\]
In particular $\mathcal S_l$ is nonnegative on $\mathcal K_l$ and measures the flat angular saving there. For $l\ge2$ its first positive eigenvalue is $2(2l+n-7)$.
\end{theorem}
\begin{proof}
The conformal weights of the three targets are $l,-(l+n-3),-2$. Add twice the rough Laplacian to the weighted identity in Theorem~\ref{normalized} and use $c_l=2l(l+n-3)$ for the tangent Casimir in this proof. This proves the operator identity.

By sphere branching the ambient labels are $(l+s,l,j)$ with $s\ge0$, $0\le j\le l$, and $s+j\equiv l\bmod 2$, as in Theorem~\ref{penalty}. For $s=0$ interlacing excludes the target of $P_+$. For $s>0$ take the highest vector represented modulo traces by
\[
 (c_1^tu)^s A^j B^{l-j}.
\]
This is the nested flag construction with an additional one-minor. Multiplication by $p$ after differentiation, modulo traces, extracts the Cartan component. Indeed the result in bidegree $(l+1,l)$ is killed by $p\cdot\partial_m$, and the other two targets have different types. As in Theorem~\ref{chain} the derivative gives
\[
 s(c_1^tu)^{s-1}(c_1^tp) A^j B^{l-j}.
\]
This is nonzero modulo traces. At $u=e_5$ take $p=\overline c_1$, $m=\overline c_2$ and then rotate $u,p,m$ together slightly in the $e_1,e_5$ plane. The trace equations persist, the determinants stay nonzero and $c_1^tu$ becomes nonzero. Reflection gives the other chirality if needed. Multiplicity one proves the kernel assertion for $P_+$. On this kernel the Casimir difference is $(l-j)(l+j+n-5)$. It vanishes exactly at $j=l$ and the next allowed index is $l-2$.
\end{proof}

The saving can therefore be measured without identifying a highest weight. On $\mathcal K_l$ it is the squared norm of $\sqrt{(l+n-5)/2}\,P_-$ on a unit vector. The restriction matters since the full sphere operator has arbitrarily negative eigenvalues.

\subsection{Multiplication and the incidence relation}\label{algebra}
Now take $n=5$. The addition of weights has a concrete meaning for the oscillator polynomials. Define $f\star g$ by multiplying their polynomials in $p,m$ and removing traces. This is the Cartan product in the tangent variables. It acts on the tensor coefficients before multiplication by the Gaussian. It is associative since traces form an ideal. The two-row rectangular symmetry persists by the determinant character under mixing of $p,m$. By the symbol realization in Theorem~\ref{tests}, the test for $P_+$ is $p\cdot\nabla$ modulo traces. It obeys the product rule in the trace quotient and parity multiplies, so $\mathcal K=\bigoplus_{l\ge0}\mathcal K_l$ is an algebra.

Let $R=\mathbb C[Z,W]/(W(Z))$ with four variables in each group and write $R_{\alpha,\beta}$ for its bihomogeneous pieces. The single quadratic equation also defines a smooth six-dimensional quadric in $\mathbb P^7$. Its classical spinor interpretation is discussed in \cite{nilp}. Quotienting the two nonzero factors by independent scalings instead gives the five-dimensional incidence variety of Section~\ref{incidence}.

\begin{theorem}[Incidence algebra and angular intertwining]\label{ring}
After choosing the two chiral identifications in degree one there is a graded $SL(4,\mathbb C)$-equivariant algebra isomorphism
\[
 \Phi:\bigoplus_{a,b'\ge0}R_{2a,2b'}\longrightarrow\mathcal K ,
 \qquad l=a+b'.
\]
Here the finite rotation modules are complexified via $\operatorname{Spin}(6)\simeq SU(4)$. If $E_Z,E_W$ are the two Euler derivations, then
\[
 \boxed{\mathcal S\Phi=\Phi E_Z E_W,\qquad
 \mathcal S=\bigoplus_l\mathcal S_l .}
\]
\end{theorem}
\begin{proof}
The two degree-one summands are the symmetric squares of a four-space and its dual. Map pure quadratic generators to these two families. In each chirality the quadratic Veronese relations vanish under $\star$. Indeed the symmetric square of $\operatorname{Sym}^2\mathbb C^4$ consists of the fourth symmetric power and the Young type $(2,2)$ of dimension $20$, while $\mathcal K_2$ contains only $35,35^*,84$ in dimension notation. Here the two $35$-dimensional modules are dual and the $84$ is self-dual. This suffices in all degrees since any two pairings of a monomial are connected by exchanges of two pairs. Thus we have a homomorphism from the even-even polynomial subring. In degree $(2,2)$ the incidence multiples $W(Z)Z_iW_j$ span the scalar and adjoint modules, also absent in $\mathcal K_2$. They generate the intersection of the incidence ideal with the even-even subring by factoring one variable of each kind from the odd-odd multiplier.

Each quotient bidegree is irreducible by the flag description. To see directly that no such piece is lost, choose the same two-plane $\langle c_1,c_2\rangle$ and the two maximal extensions with last columns $c_3,\overline c_3$. Denote the corresponding three-minors by $A_+,A_-$. They are compatible highest vectors for the two chiral modules, since the positive root spaces preserve the common flag and its two maximal extensions. There is a useful identity in the trace quotient,
\[
 A_+ A_-= B^2 .
\]
Indeed $y=Bu-Vp+Um$ is orthogonal to $c_1,c_2$ and $y^ty=B^2$ modulo traces. In the Witt frame $y^ty=\sum_{i=1}^3(c_i^ty)(\overline c_i^ty)$, leaving just the last term. Thus $A_+^a A_-^{b'}$ is nonzero, as is also seen at $u=e_5,p=\overline c_1,m=\overline c_2$. Its label is $(l,l,a-b')$ with signed last entry. Theorem~\ref{tests} now gives bijectivity. The two Euler operators preserve the ideal. Their product acts by $4ab'=l^2-(a-b')^2$, precisely the spherical saving.
\end{proof}

This is an algebraic intertwiner. It need not preserve the Fock norms. On a single projective line bundle the Euler operators only count homogeneity. The angular realization uses a genuine differential operator on the sphere. In particular the pure kernel is a sum of two subalgebras sharing the constants. It is not itself closed under multiplication. For a pure positive factor $f$ of grade $a$ and pure negative factor $g$ of grade $b'$ the rough Laplacian product rule gives
\[
 4ab'\, f\star g=
 2ab'\,f\star g+2\sum\limits_i(\nabla_i f)\star(\nabla_i g).
\]
Here $\star$ on derivatives means the same fibre projection. The contraction equals $ab'f\star g$ for opposite chiralities and $-ab'f\star g$ for equal chiralities. Already $A_+\star A_-$ has saving four although each factor has saving zero.

\paragraph{The first adjacent coupling from the saving.}
Let $M_l$ be the coefficient of $x^{-5}$ for the adjoint (shell-lowering) block from the top of each flag sequence to the preceding trace-free shell, projected onto the copies in Theorem~\ref{normalized}. Use zero on the protected family. For $l\ge2$ one has on $\mathcal K_l$
\[
 M_l^*M_l=
 \frac{9(2l+1)(2l+2)}{2(2l-3)(2l-1)}
 \mathcal S_l\big(\mathcal S_l-(2l-1)I\big).
\]
Indeed at $k=1$ the two numerators in the bidegree formula contain $(\alpha-1)(\beta-1)$ and $\alpha\beta$. The unit-state calculation and equivariance give the displayed identity including the zero block. Since the smallest positive saving here is $4(l-1)$, the projected coupling has exactly the protected kernel. Thus a single normalized divergence measurement on an irreducible state determines the strength of the first projected coupling. For a superposition one needs the second spectral moment as well.

\subsection{A reduced heat trace with a logarithmic term}\label{saveheat}
As a spectral diagnostic of this algebra, complete the orthogonal sum of the $\mathcal K_l$ in sphere and Fock norm. Take the positive part here to mean restriction to the orthogonal complement of the kernel. The unrestricted heat trace is infinite because of the two pure towers. On the complement the diagonal closure has compact resolvent, since only finitely many positive even pairs have bounded product.

\begin{proposition}\label{heatlog}
Write $Z_d(s)=2^{d-s}\zeta(s-d)$ and put
\[
 G=Z_2+3Z_1+2Z_0,\qquad
 F=Z_3+\tfrac92 Z_2+\tfrac{13}2 Z_1+3Z_0 .
\]
Then the reduced spectral zeta function of the saving is $FG/6$ for $\operatorname{Re}s>4$, with meromorphic continuation. As $\tau\downarrow0$,
\[
 \operatorname{Tr}'e^{-\tau\mathcal S}
 =\frac{G(4)}{2\tau^4}
 +\frac{3}{8\tau^3}\log\frac1\tau+O(\tau^{-3}).
\]
\end{proposition}
\begin{proof}
Sum $(\alpha\beta)^{-s}$ with the multiplicities of Section~\ref{incidence} over ordered positive even pairs. Splitting $\alpha+\beta+3$ as $(\alpha+3/2)+(\beta+3/2)$ gives the product. Mellin inversion inserts $\Gamma(s)\tau^{-s}$. Move the contour to $\operatorname{Re}s=5/2$, justified by exponential gamma decay and polynomial growth of the zeta factors on vertical strips. At $4$ only $F$ has a pole with residue $1/2$. At $3$ the residues of $F,G$ are $9/4,1/2$, yielding a double pole with leading coefficient $3/8$ after multiplication by $\Gamma(3)/6$. The ordinary residue there contributes to the stated remainder.
\end{proof}

The logarithm comes from the two independent degrees in the mixed sector. This is a heat trace of the angular saving across grades. It makes no uniform-in-excitation approximation to the matrix Hamiltonian and implies no continuum spectral gap.

\section{Protection, normal jets and localization on the quadric}\label{fixed}
For six matrices one can ask where the states of the angular algebra live in its projective model. Three operations enter this question. We keep the grading when comparing the triality representations, restrict sections to the fixed set to detect protection, and resolve the reduced heat trace by distance from this set. Throughout, the spectral operator is the saving $\mathcal S$ of Theorem~\ref{ring}.

\subsection{Triality and the grading}
Put $V=L\oplus L^*$, $\dim L=4$, and
\[
 Q=\{[Z:W]\in\mathbb P(V):W(Z)=0\},\qquad
 \sigma[Z:W]=[Z:-W].
\]
This six-dimensional quadric uses a single projective scaling. Independent scalings give the incidence space only where both coordinates are nonzero. On $Q$ the fixed set is
$F=F_Z\sqcup F_W=\mathbb P(L)\sqcup\mathbb P(L^*)$.
For the natural linearization of $\sigma$ one has
\[
 \mathcal K_l\simeq H^0(Q,\mathcal O_Q(2l))^\sigma.
\]
Indeed invariance requires even $W$ degree, hence even $Z$ degree. The normal rank at either component is three, with the involution acting as minus the identity. Locally the quotient therefore has transverse singularity $\mathbb C^3/\{\pm1\}$. This follows already on the chart $Z_1=1$, where the equation eliminates $W_1$ and the remaining three $W$ coordinates change sign.

One check on the linearization is the graded trace. Since the defining equation changes sign under the lift $(Z,W)\mapsto(Z,-W)$, its removal gives
\[
 \sum\limits_{d\ge0}t^d\operatorname{tr}(\sigma\mid H^0(Q,\mathcal O_Q(d)))
 =\frac{1+t^2}{(1-t)^4(1+t)^4}.
\]
The grade-$2l$ trace is $\binom{l+3}{3}+\binom{l+2}{3}$. This character and the dimension of the protected sector count different objects.

Consider the circle acting with charges $+1,-1$ on $L,L^*$. Its element at angle $\pi/2$ gives $\sigma$ projectively. With total degree $D$ and charge $\mathsf c=E_Z-E_W$, the saving is $(D^2-\mathsf c^2)/4$. Does triality preserve this grading? The classical permutation of vector and half-spin representations of $\operatorname{Spin}(8)$ is described in \cite{baez}. Restricting to $SL(L)$ and the lifted circle, the Clifford exterior model has charge $k-2$ on $\bigwedge^kL$ (the vacuum contributes the inverse half determinant). Thus
\[
 \begin{aligned}
 V&=L_{1}\oplus L^*_{-1},\\
 S^-&=L_{-1}\oplus L^*_{1},\\
 S^+&=\mathbb C_{-2}\oplus(\textstyle\bigwedge^2 L)_0\oplus\mathbb C_{2}.
 \end{aligned}
\]
The odd model reproduces the graded quadratic space with reversed charge. The even model, with the same circle, has a fixed quadric of dimension four and two isolated fixed points under the quarter turn. Indeed the middle six-space has the wedge pairing and the two scalar lines pair with each other. Fix the lifts before counting. On $V$ take $(Z,W)\mapsto(Z,-W)$, obtained by multiplying the quarter turn by $-i$. Its quadratic eigenmultiplicities $(+,-)$ on sections are $(20,15)$ since the defining equation is odd. On $S^+$ use the quarter turn itself, with six positive and two negative coordinates. The equation is even, giving $(21+3-1,12)=(23,12)$. Twisting the linearization of $\mathcal O(2)$ by the nontrivial sign character interchanges the entries of either pair. Even the unordered pairs differ. Consequently the full triality permutation cannot act by symmetries preserving the given projection. Transporting the circle along an outer automorphism changes the comparison. The surviving agreement is a graded identification with the odd model, without a claim of extra symmetry of the matrix Hamiltonian.

\subsection{Two cohomological descriptions of protection}\label{cohom}
For $l>0$ denote the protected space by $\mathcal P_l=\ker(\mathcal S_l|_{\mathcal K_l})$. The following describes the same states in flat and holomorphic geometry.

\begin{proposition}\label{protectcoh}
Let $\mathbb V_l$ be the constant local system with fibre $[l,l,l]_6$ on the punctured Euclidean cone $C(S^5)=\mathbb R^6\setminus\{0\}$. With the choices in Theorem~\ref{ring},
\[
 H^0_{\rm dR}(C(S^5),\mathbb V_l)
 \simeq\mathcal P_l
 \simeq H^0(F,\mathcal O_F(2l)).
\]
The higher coherent cohomology on the right vanishes. The mixed summand of $\mathcal K_l$ is $H^0(Q,\mathcal I_F(2l))^\sigma$, where $\mathcal I_F$ is the ideal of $F$, and $H^i(Q,\mathcal I_F(2l))=0$ for $i>0$.
\end{proposition}
\begin{proof}
A parallel trace-free rectangular tensor on the cone gives a section by evaluating each antisymmetric triple on $u,p,m$. The map is equivariant and nonzero on the null minor power $A^l$. Theorem~\ref{tests} and irreducibility for the full orthogonal group identify its image with the joint kernel. The degree-one case is the familiar construction of Killing forms by parallel forms on the cone \cite{semforms}. The higher tensors here are obtained directly by the rectangular projection.

Restriction to $F$ erases every mixed bidegree and is an isomorphism on the two pure pieces. Sections on the two components extend by adding their respective homogeneous polynomials, which vanish on the opposite component for $l>0$. Apply the restriction exact sequence and the hypersurface sequence of $Q$ in $\mathbb P^7$. Positive twists on the projective components and $\mathcal O_Q(2l)$ have no higher cohomology by the projective space calculation. Surjectivity gives the assertion for the ideal as well.
\end{proof}

In particular the protected multiplicity is the Dolbeault index
$\chi(F,\mathcal O_F(2l))=2\binom{2l+3}{3}$.
This is a restriction calculation. It does not identify an index for the overdetermined pair $(P_+,P_-)$ on a perturbed metric. At $l=0$ only the diagonal constant extends and $H^1(Q,\mathcal I_F)$ has dimension one.

\subsection{The number of steps is a vanishing order}
For a section $f$ write $\nu_Z(f)$ for its vanishing order along $F_Z$, and similarly for $F_W$. Orders are measured on the smooth cover $Q$.

\begin{theorem}[Normal orders]\label{ordersfix}
For every nonzero $f\in R_{\alpha,\beta}$ with $\alpha+\beta=2l$ and both degrees even,
\[
 \nu_Z(f)=\beta,\qquad \nu_W(f)=\alpha,\qquad
 \delta=\nu_Z(f)\nu_W(f),\qquad
 h=\tfrac12\operatorname{ord}_{F}(f).
\]
Here $h$ counts the adjacent steps of Theorem~\ref{chain}. The initial normal term along $F_Z$ gives an isomorphism
\[
 R_{\alpha,\beta}\simeq H^0\big(\mathbb P(L),
 \operatorname{Sym}^{\beta}T_{\mathbb P(L)}\otimes\mathcal O(\alpha-\beta)\big).
\]
\end{theorem}
\begin{proof}
On $Z_1=1$ the substitution $W_1=-\sum_{i>1} Z_iW_i$ preserves degree $\beta$ in the independent normal variables. The resulting section cannot vanish identically on this dense chart. Exchanging the factors proves the second order formula. The order along the disjoint union is the smaller order. Corollary~\ref{bidegree} gives the two spectral statements.

For the last assertion let $S$ be the tautological line and $U=L/S$. The normal bundle is $\operatorname{Hom}(S,U^*)=\Omega^1(2)$, since normal displacements take values in the annihilator of $S$. The degree-$\beta$ normal coefficient is therefore a section of $\operatorname{Sym}^{\beta}U\otimes\mathcal O(\alpha)$. For $\beta>0$ its presentation by symmetric powers of $L$ has kernel
$\operatorname{Sym}^{\beta-1}L\otimes\mathcal O(\alpha-1)$,
via multiplication by the tautological vector. Taking global sections is exact since $H^1(\mathbb P^3,\mathcal O(\alpha-1))=0$. The quotient is exactly the polynomial quotient by $W(Z)$ in that bidegree. Use $U=T(-1)$ and treat $\beta=0$ by restriction.
\end{proof}

For example, the $(2,2)$ family is $H^0(\mathbb P^3,\operatorname{Sym}^2 T)$ of dimension $84$. It vanishes quadratically on each component, in agreement with one lowering step. At fixed $l$ the eigenspaces of $\mathcal S_l$ can now be recovered by the descending filtration by powers of $\mathcal I_F$. The layer of order $2h$ has eigenvalue $4h(l-h)$, including both orientations when $2h<l$. The coupling acts within a bidegree and does not differentiate the normal jet.

\subsection{Concentration of the reduced heat trace}\label{measure}
Use the invariant Fubini--Study measure on $Q$ and the induced Hermitian metric on $\mathcal O_Q(2l)$. Put
\[
 s=\frac{|W|^2}{|Z|^2+|W|^2},\qquad d_{\alpha,\beta}=\dim R_{\alpha,\beta}.
\]
Define $\mu_\tau$ by summing the pointwise squared norms of an orthonormal basis of every positive even bidegree with weight $e^{-\tau\alpha\beta}$. All such sums are basis independent. The total mass is the reduced trace of Proposition~\ref{heatlog}. This is a geometric measure in the quadric model. The algebra isomorphism alone does not identify it with a configuration-space probability density.

\begin{theorem}[Localization at the two fixed components]\label{locquad}
Write $\lambda_Z,\lambda_W$ in this theorem for invariant probability measures on the two projective components. Then
\[
 \frac{\mu_\tau}{\mu_\tau(Q)}\ \rightharpoonup\
 \frac{\lambda_Z+\lambda_W}{2}.
\]
The mean of the smooth defining weight $s(1-s)$ satisfies
\[
 \frac{\int\limits_Q s(1-s)\,d\mu_\tau}{\mu_\tau(Q)}
 \sim\frac{\pi\Gamma(7/2)}{48G(4)}\sqrt\tau .
\]
More precisely, for continuous $\varphi$ on $[0,1]$,
\[
 \lim_{\tau\downarrow0}\tau^{7/2}
 \int\limits_Q s(1-s)\varphi(s)\,d\mu_\tau
 =\frac{\Gamma(7/2)}{96}
 \int\limits_0^1\frac{\varphi(s)}{\sqrt{s(1-s)}}\,ds .
\]
\end{theorem}
\begin{proof}
Under the invariant measure the variable $s$ has density proportional to $s^2(1-s)^2$. Indeed before imposing the quadric equation on the unit sphere in $\mathbb C^8$, radial splitting gives $s^3(1-s)^3$. The complex constraint $W(Z)=0$ costs the inverse square of $\sqrt{s(1-s)}$ on passing to unit directions. The real and imaginary gradients of the constraint on its zero set on the sphere are orthogonal with constant unit length, so the coarea factor is constant. The Hopf quotient has constant fibre volume. The summed squared evaluations in a bidegree acquire the additional factor $(1-s)^\alpha s^\beta$ by homogeneity. Their remaining directional factor is constant by unitary transitivity on orthogonal pairs. Thus the pushforward of each summand, divided by its mass, is
\[
 S_{\alpha,\beta}\sim\operatorname{Beta}(\beta+3,\alpha+3).
\]
Multiplication by $s(1-s)$ changes these parameters to $\beta+4,\alpha+4$ and multiplies the mass by
\[
 m_{\alpha,\beta}=\frac{(\alpha+3)(\beta+3)}
 {(\alpha+\beta+6)(\alpha+\beta+7)}.
\]

Set $x=\sqrt\tau\,\alpha$, $y=\sqrt\tau\,\beta$. On compact subsets of the positive quadrant the new beta law concentrates uniformly at $y/(x+y)$ by its variance. Also $\tau^{5/2}d_{\alpha,\beta}m_{\alpha,\beta}$ converges to $x^3y^3/[12(x+y)]$. The grid has cell area $4\tau$. For domination the rescaled summand including the exponential is bounded by a constant times $x^3y^3 e^{-xy}/(x+y)$. For $x>M$ bound this by $x^2y^3 e^{-xy}$ and use $\Delta\sum_{k\ge1}(k\Delta)^3e^{-xk\Delta}\le Cx^{-4}$ with $\Delta=2\sqrt\tau$, by the geometric series. The resulting tail is $O(M^{-1})$ uniformly as $\tau$ decreases. The same holds for $y>M$ and the bound extends continuously by zero to the axes on bounded squares. Hence the limit is
\[
 \frac1{48}\int\limits_0^\infty\!\int\limits_0^\infty
 \frac{x^3y^3e^{-xy}}{x+y}\,
 \varphi\left(\frac y{x+y}\right)\,dx\,dy .
\]
Use $\rho=x+y$, $s=y/\rho$ and integrate $\rho^6e^{-\rho^2s(1-s)}$ to get the claimed formula. Divide by the heat asymptotic. The vanishing normalized moment confines every weak limit to $F$. Exchange symmetry gives equal weights, and unitary invariance fixes the two probability measures.
\end{proof}

\paragraph{Dominant normal orders.}
For fixed positive even $\beta=m$, summing over positive even $\alpha$ gives leading mass
$(m+1)(m+2)/(4m^4\tau^4)$ by the cubic term in $\alpha$. Including the exchanged family and dividing by the total mass gives the limiting fraction at $\min(\alpha,\beta)=m$,
\[
 p_m=\frac{(m+1)(m+2)}{m^4G(4)} .
\]
The fractions sum to one by the definition of $G$. Thus the leading exponent comes from bounded normal orders in the sense of tightness, although both pure towers were removed. The weighted interior has exponent $7/2$ and the limiting normalized distribution after weighting is the arcsine law. Neither exponent supplies a dimension for the full gauge configuration space.

\begin{corollary}[Two scales of concentration]\label{twoscales}
Under the normalized heat measure the variable $\min(s,1-s)/\tau$ converges in law to the mixture
\[
 \sum\limits_{\substack{m\ge2\\m\ {\rm even}}}p_m\,
 \operatorname{Law}\left(\frac{mY_{m+3}}{X_4}\right),
\]
where the two gamma variables in each ratio are independent, with unit rate and shapes given by their subscripts. The limit has infinite mean.
\end{corollary}
\begin{proof}
Fix $\beta=m$ on the side $\alpha\ge m$. The cubic growth in $\alpha$ gives $\tau m\alpha\Rightarrow X_4$ by normalized Riemann sums. In the conditional beta law write $s=Y_{m+3}/(Y_{m+3}+Y'_{\alpha+3})$ with independent unit-rate gamma factors, the numerator independent also of $\alpha$. Since $Y'_{\alpha+3}/\alpha\to1$ in probability, the ratio limit follows. Exchange gives the same answer on the other side. The limiting weights sum to one, so truncation in $m$ suffices for bounded continuous tests. The conditional mean in the limit is $m(m+3)/3$, while $p_m$ decays like $1/(G(4)m^2)$.
\end{proof}
Thus typical squared transverse displacement has order $\tau$ even though the expectation of the comparable quantity $s(1-s)$ has order $\sqrt\tau$. Weak convergence cannot be used to pass to this first moment.

\paragraph{Finite sums.}
The table uses positive even degrees with $\tau\alpha\beta\le38$ and the exact beta moments. The last column is the second moment after weighting by $s(1-s)$ and normalizing again. The slower convergence of the two moment columns is consistent with Corollary~\ref{twoscales}.
\begin{localtable}
\[
\begin{array}{c|ccc}
\tau & \Pr(\min(\alpha,\beta)=2) &
 \tau^{-1/2}\mathbb E[s(1-s)] &
 \mathbb E_{\rm weighted}[s^2]\\\hline
10^{-2}&0.739444&0.535441&0.386774\\
10^{-4}&0.751636&0.279412&0.393773\\
10^{-6}&0.752027&0.226598&0.378667\\\hline
\text{limit}&0.752034&0.218103&0.375000
\end{array}
\]
\end{localtable}

\section{Resolution and an inverse problem for the angular spectrum}\label{inverse}
The trace in Proposition~\ref{heatlog} counts positive even bidegrees with their multiplicities. We ask how much of the geometry survives when the two individual degrees are forgotten. The first logarithmic coefficient can be computed on an exceptional divisor. Even the full reduced spectrum, however, leaves an ambiguity between two smooth projective varieties. We give a finite reconstruction argument for this particular spectrum. The operator under comparison throughout this section is the product of the two degree operators, not a Laplace--Beltrami operator.

\subsection{The resolution and its polarization}
Write $\mathcal I$ for the incidence fivefold of Section~\ref{incidence} and let $A,B$ be the pullbacks of the two hyperplane bundles. We use additive notation for line bundles and write $H=c_1(A), K=c_1(B)$. Projective bundles below parametrize lines.

\begin{proposition}\label{resolve}
Blowing up the two fixed components of $Q$ gives
\[
 \widetilde Q=\mathbb P_{\mathcal I}\big(\mathcal O(-A)\oplus\mathcal O(-B)\big).
\]
Its quotient by the lifted involution is smooth and resolves $Q/\langle\sigma\rangle$. It is the projective bundle obtained by replacing $A,B$ by $2A,2B$. The exceptional sections are copies of $\mathcal I$, with normal bundles of classes $\pm 2(H-K)$ on the resolved quotient.
\end{proposition}
\begin{proof}
The fibre over $([z],[w])$ consists of lines represented by $[az:bw]$. Off $ab=0$ this is the graph of the map to the pair of projective directions. Near $F_Z$, elimination of one $W$ coordinate leaves three normal variables. Recording their projective direction is the ordinary blow-up of their common zero set. The other chart is identical with the factors exchanged. This also follows from the graph description of blow-up \cite{stacksbl}. On each fibre the quotient map squares the two components, so the transition functions square. Near an exceptional section the involution negates a single normal coordinate, leaving a smooth quotient chart. The normal of a line summand section is the homomorphism bundle from that summand to the other. On each exceptional $\mathbb P^2$ over a fixed point it restricts to $\mathcal O(-2)$.
\end{proof}

\begin{theorem}[Polarized exceptional number]\label{polarized}
On either exceptional section $E$ the coefficient of $\tau^{-3}\log(1/\tau)$ in the reduced heat trace is
\[
 \boxed{\displaystyle \frac1{16}\int\limits_E c_1(TE)\,H^2K^2=\frac38 .}
\]
The two sections describe the same bidegree spaces, so this number is counted once.
\end{theorem}
\begin{proof}
Let $P(x,y)=\chi(E,xA+yB)=\sum p_{ij}x^iy^j$. The hypersurface sequence of Section~\ref{incidence} gives the multiplicities for $x,y\ge0$. Equivalently, higher cohomology vanishes by Kodaira vanishing, since $-K_E=3A+3B$. Hirzebruch--Riemann--Roch \cite{hrr} gives
\[
 p_{22}=[x^2y^2]\int\limits_E e^{xH+yK}\operatorname{td}(TE)
 =\frac18\int\limits_E c_1(TE)H^2K^2.
\]
Only this monomial gives a double pole at $s=3$ in
$\sum p_{ij}2^{i+j-2s}\zeta(s-i)\zeta(s-j)$.
Mellin inversion multiplies its leading Laurent coefficient by $\Gamma(3)$, giving $p_{22}/2$. Adjunction gives $c_1(TE)=3(H+K)$, while $\int_E H^3K^2=\int_E H^2K^3=1$ by the ambient divisor class $H+K$. This proves the formula.
\end{proof}
More generally the logarithmic coefficient at $\tau^{-d-1}$ is $d!\,p_{dd}/4$. For $d=2,1,0$ these are $3/8,13/16,1/4$. The polarizations and the even lattice are essential. Using all positive degrees with the same divisor multiplies each logarithmic coefficient by four. This computation reads a Hilbert polynomial on the resolution. It does not assert a local singular heat-kernel formula for the quotient metric.

\subsection{Stationary phase and the change of scale}\label{station}
Let $a,b$ now denote the actual two degrees. The radial integral behind Theorem~\ref{locquad} is
\[
 I_{a,b}(f)=\int\limits_0^1 f(s)s^{b+2}(1-s)^{a+2}\,ds .
\]
For $N=a+b$ and $\rho=b/N$ the exponential phase is
$\phi_\rho(s)=\rho\log s+(1-\rho)\log(1-s)$.
Its maximum is $\rho$ and $\phi_\rho''(\rho)=-1/[\rho(1-\rho)]$. This is Laplace's real exponential analogue of stationary phase \cite{dlp}. For fixed smooth $f$, uniformly for $\rho$ in a compact subinterval of $(0,1)$, it gives
\[
 I_{a,b}(f)=e^{N\phi_\rho(\rho)}
 \sqrt{\frac{2\pi\rho(1-\rho)}N}
 \left(\rho^2(1-\rho)^2 f(\rho)+O(N^{-1})\right).
\]
Indeed Taylor expansion in $N^{-1/2}$ about the maximum cancels the odd terms under the Gaussian integral. Strict concavity controls the tails. In the normalized integral the exact beta moments give a more useful expansion,
\[
 \frac{I_{a,b}(f)}{I_{a,b}(1)}
 =f(\rho)+\frac{3(1-2\rho)f'(\rho)+
 \tfrac12\rho(1-\rho)f''(\rho)}{N}
 +O_f(N^{-2}).
\]
For $f\in C^4[0,1]$ this absolute remainder is uniform even at the ends. Expand to third order using
$\mathbb E s^k=(b+3)_k/(N+6)_k$ with rising factorials. The signed third and absolute fourth moments about $\rho$ are $O(N^{-2})$.

The leading trace instead samples fixed $b=m$ and large $a$. Watson's endpoint expansion gives
\[
 I_{a,m}(f)=\frac{\Gamma(m+3)}{a^{m+3}}
 \left[f(0)+\frac{m+3}{a}
 \left(f'(0)-\frac{m+8}{2}f(0)\right)+O_{m,f}(a^{-2})\right].
\]
Indeed set $s=y/a$. The first correction to $e^{-y}$ in $(1-y/a)^{a+2}$ is $-(2y+y^2/2)/a$, with exponentially small tails after cutting at $a^{1/4}$. In the resolved chart near $F_Z$ a Hermitian normal ratio $w$ on the smooth cover has $s=|w|^2/(1+|w|^2)$. The phase $\log(1-s)=-\log(1+|w|^2)$ has a nondegenerate normal maximum along the exceptional section. The radial density vanishes there to order encoded by $s^{m+2}ds$. This is the clean critical manifold interpretation on the cover. On the quotient the fibre coordinate is $w^2$. The interior Gaussian formula alone misses the leading endpoint contribution. The logarithm in Theorem~\ref{polarized} arises upon summation over degrees.

\subsection{Reconstruction from the unlabelled degree spectrum}
Let $X$ be a smooth connected complex projective Fano fivefold with two globally generated line bundles $A,B$ whose sum is ample. Define its reduced degree spectrum by giving $4N$ the multiplicity
\[
 M_X(N)=\sum\limits_{d\mid N} h^0(X,2dA+\frac{2N}{d}B),\qquad N\ge1.
\]
These are the positive eigenvalues with multiplicity of the product grading on the even section spaces. The hypotheses fix the dimension and normalization, but impose neither exchange symmetry nor homogeneity. We use the idea of characterizing polarized varieties through Hilbert polynomials, as in \cite{lt}. The data here are divisor sums of the polynomial. The incidence variety also admits two projective plane bundle structures, one over each projective factor. This places it in the geometric setting studied by Sato \cite{sato}. In our inverse problem the morphisms given by $A,B$ are only assumed to be defined everywhere. Their image dimensions, finite joint degree and eventual bundle structures have to be recovered from the data.

\begin{theorem}[Finite reconstruction with a twofold ambiguity]\label{inversefinite}
Within the stated class the following conditions are equivalent.
\begin{enumerate}
\item $M_X(N)=M_{\mathcal I}(N)$ for $1\le N\le11$.
\item The reduced degree spectra coincide at every positive eigenvalue.
\item Up to interchange of $A,B$, the polarized variety is the incidence fivefold or $\mathbb P^2\times Q^3$ with its two hyperplane pullbacks, where $Q^3\subset\mathbb P^4$ is a smooth quadric.
\end{enumerate}
Here the incidence multiplicities in order are
\[
 84,\ 540,\ 1232,\ 3165,\ 3960,\ 9828,\ 9120,\ 19602,\ 21400,\ 34320,\ 29808 .
\]
\end{theorem}
\begin{proof}
\emph{The information retained by divisor sums.}
By Kodaira vanishing $P_X(x,y)=\chi(X,xA+yB)$ equals $h^0$ for nonnegative integers, since $-K_X+xA+yB$ is ample. It has degree at most five and constant term one. Only its symmetrization $P_X^+=(P_X(x,y)+P_X(y,x))/2$ contributes. For a second candidate with the same eleven multiplicities set
\[
 D(u,v)=P_X^+(2u,2v)-P_{\mathcal I}(2u,2v).
\]
Then $D$ is symmetric of total degree at most five, $D(0,0)=0$, and its divisor sums vanish for $1\le N\le11$. At $N=1$ we get $D(1,1)=0$. Each prime $p=2,3,5,7,11$ gives $2D(1,p)=0$. Six distinct roots force $D(1,v)$ to vanish identically. Symmetry gives
\[
 D(u,v)=(u-1)(v-1)C(u,v),\qquad \deg C\le3.
\]
At $N=4,6,8,10$ the only unordered factor pairs left after removing the unit divisor are $(2,2),(2,3),(2,4),(2,5)$. Thus $C(2,v)$ vanishes identically as well. A second application of symmetry gives
\[
 D(u,v)=(u-1)(v-1)(u-2)(v-2)\big[c(u+v)+e\big].
\]
The constant-term condition at $(0,0)$ gives $e=0$. At $N=9$ the surviving pair $(3,3)$ gives $c=0$. Thus $P_X^+=P_{\mathcal I}$, proving the second condition. The supplement independently checks the corresponding eleven-dimensional determinant. We do not assume that eleven observations are minimal for geometric realizations.

\emph{Geometry of the two morphisms.}
The recovered polynomial gives $h^0(A)+h^0(B)=8$. Write $H,K$ also for the two Chern classes on $X$. The degree-five terms of Riemann--Roch give
\[
 \int\limits_X(H^4K+HK^4)=\int\limits_X(H^5+K^5)=0,\qquad
 \int\limits_X(H^3K^2+H^2K^3)=2.
\]
All mixed intersections are nonnegative by global generation. Each image has dimension at most three. For example, an image of dimension at least four would have $\int_X H^4(H+K)>0$ by intersecting the preimage of four general hyperplanes with an ample divisor. The joint morphism is finite onto its image since a contracted curve would have degree zero against $H+K$. The image dimensions are therefore $(3,3)$ or $(2,3)$ up to exchange.

\emph{Two three-dimensional images.}
Each bundle has at least four sections and hence exactly four. The joint image is an integral hypersurface of bidegree $(e,f)$ in $\mathbb P^3\times\mathbb P^3$. Both entries are positive since both projections dominate. If the finite degree is $k$, the last intersection sum gives $k(e+f)=2$. Thus $k=e=f=1$. An integral bilinear hypersurface has matrix rank at least two. Its singular set is the product of the projectivized left and right kernels, of dimension at most two, so the hypersurface is normal by Serre's criterion. The finite birational morphism is an isomorphism. Smoothness forces rank four, giving the incidence variety.

\emph{Images of dimensions two and three.}
The joint image equals their product $Y\times Z$ by dimension. Let $a=h^0(A)$, $b=h^0(B)$. Nondegeneracy and $a+b=8$ leave $(3,5)$ and $(4,4)$. Here $\int_X H^2K^3=k\deg Y\deg Z=2$. In the first case $Y=\mathbb P^2$ and $Z$ is a nondegenerate hypersurface in $\mathbb P^4$, so $\deg Z=2$ and $k=1$. In the second case $Y$ is a quadric surface and $Z=\mathbb P^3$, again with $k=1$. Integral quadrics of these dimensions are normal since rank is at least three. As before the products are normal and the finite birational maps are isomorphisms, forcing smoothness. The second case gives $h^0(2A)+h^0(2B)=9+10=19$ instead of the recovered $20$. This proves necessity.

\emph{The second realization.}
The smooth product is Fano and its hyperplane bundles satisfy the hypotheses. The hypersurface sequence on the quadric gives
\[
 P_{\rm prod}(x,y)=\frac{(x+1)(x+2)(y+1)(y+2)(2y+3)}{12}.
\]
Its symmetrization is precisely the incidence polynomial. This proves sufficiency. The two polarized models differ already in the dimensions of their projection images.
\end{proof}

\subsection{One extra observation and the limits of rigidity}
At eigenvalue $8$ the two ordered bidegrees are $(2,4)$ and $(4,2)$. The respective multiplicities are $(270,270)$ on $\mathcal I$ and $(330,210)$ on the product. Thus a single resolved multiplicity distinguishes the two, even without an orientation convention. There is also a perturbative test. On the reduced graded space add $\epsilon\mathsf c$ with $\mathsf c=E_Z-E_W$ interpreted as the signed degree difference. The commuting perturbation is relatively bounded since $|\alpha-\beta|\le\alpha\beta/2$. For sufficiently small $\epsilon$ the isolated cluster at $8$ splits into $8\pm2\epsilon$. The absolute derivative of the sum of its eigenvalues with multiplicities is zero on incidence and $240$ on the product. This is a charge-sensitive probe, not a metric variation.

Consequently any member of the class with the incidence multiplicities and a symmetry exchanging the polarizations is the incidence variety. In a connected smooth polarized family staying in the class, the unsymmetrized Euler polynomial is locally constant by flatness. A family through the incidence model therefore stays in its polarized isomorphism class by Theorem~\ref{inversefinite}. There is no analogous determination of a Hermitian metric by the unperturbed degree spectrum. Changing such a metric changes the inner products while leaving every section dimension and degree eigenvalue fixed. The abstract varieties also differ. Indeed the product has a nonzero nef divisor on an extremal ray whose cube vanishes. On incidence the two hyperplane classes generate the nef cone by testing on lines in the two projection fibres, and both cubes are nonzero.

\subsection{Recovery from products of degrees}\label{primes}
The preceding proof used unusually small integers. We now allow any number of degrees and separate three questions. Which part of the polynomial can be recovered, how many scalar observations suffice, and how much perturbative data restores the order of the variables?

Fix $r\ge1$ and a total degree bound $d\ge0$. For a polynomial $P$ in $r$ variables define
\[
 \mathcal M_P(N)=\sum\limits_{\substack{x_1,\ldots,x_r\ge1\\x_1\cdots x_r=N}}
 P(x_1,\ldots,x_r),\qquad
 P^+=\frac1{r!}\sum\limits_{\pi\in S_r}P\circ\pi .
\]
For globally generated bundles $A_i$ on a smooth Fano $d$-fold and step size $c\in\mathbb N_{>0}$ take
$P(x)=\chi(X,\sum_i cx_iA_i)$. Here $\mathcal M_P(N)$ is the multiplicity at $c^rN$ by Kodaira vanishing. In the next two results we work on the whole polynomial space over $\mathbb C$, independently of geometric realizability.

Write $p_i$ for the $i$th prime, starting at $p_1=2$. Take the following set of square-free levels, including the empty product:
\[
 \mathcal N_{r,d}=
 \left\{\prod\limits_{i=1}^k p_{i+a_i}:\ 0\le k\le\min(r,d),\
 0\le a_1\le\cdots\le a_k,\quad k+\sum\limits_i a_i\le d\right\}.
\]

\begin{theorem}[Finite product sampling]\label{sample}
The observations on $\mathcal N_{r,d}$ recover exactly $P^+$. Their number is
\[
 D_r(d)=\sum\limits_{j=0}^d p_{\le r}(j),
\]
where $p_{\le r}(j)$ counts partitions into at most $r$ positive parts and includes the empty partition. This is the least possible number of scalar linear observations on the unrestricted symmetric polynomial space. The same count is necessary even if all positive integer product levels are available for selection.
\end{theorem}
\begin{proof}
We first record a polynomial interpolation fact. Let $t_1,t_2,\ldots$ be distinct scalars. A polynomial $F$ of degree at most $e$ in $k$ variables that vanishes on all permutations of
\[
 (t_{1+a_1},\ldots,t_{k+a_k}),\qquad
 0\le a_1\le\cdots\le a_k,\quad \sum a_i\le e ,
\]
vanishes identically. For $k=0$ this is evaluation of a constant. Set any one variable equal to $t_1$. The remaining nodes include the same construction for $k-1$ with the shifted list starting at $t_2$. Induction forces the whole restriction to vanish. Consequently $F$ is divisible by $\prod_i(x_i-t_1)$. If $e<k$ this finishes the argument. Otherwise restrict to $a_1\ge1$. All $a_i$ are then positive and no factor $x_i-t_1$ vanishes because the nodes are distinct. Putting $b_i=a_i-1$ gives precisely the nodes of budget $e-k$ for the list starting at $t_2$, on which the quotient vanishes. Induction on $e+k$ proves the assertion. This argument does not require $F$ to be symmetric.

The divisor sum is unchanged by symmetrization. Suppose a symmetric polynomial has zero data. Induct on the number $k$ of coordinates free to differ from one. The empty product gives the all-ones value. By the previous step the restriction with $k$ free variables is divisible by $\prod_{i=1}^k(x_i-1)$. At a product of $k$ distinct primes, all factorizations grouping two primes into the same slot already give zero. The surviving $r!/(r-k)!$ tuples have the same value by symmetry. Thus the quotient of degree at most $d-k$ vanishes on the indicated prime nodes. The interpolation fact proves the induction. Once $k>d$, divisibility alone suffices. For actual reconstruction one subtracts the already recovered contributions before each interpolation.

By unique factorization, the sorted parts $1+a_i$ index distinct levels. The same partitions index the monomial symmetric basis in degree at most $d$. This proves the count and the linear lower bound. If a separate linear datum such as $P(0)$ is known, it can replace one row of this basis of observations.
\end{proof}

For $r=2,d=5$ the square-free set in increasing order is
\[
 1,\ 2,\ 3,\ 5,\ 6,\ 7,\ 10,\ 11,\ 14,\ 15,\ 21,\ 22 .
\]
Theorem~\ref{inversefinite} uses the known constant term and smaller, sometimes nonsquare-free, levels. Optimal count and smallest largest sampled eigenvalue are different design problems.

\subsection{Resolving the order by perturbation}\label{ordered}
On each ordered summand perturb the product eigenvalue by
$t\sum_i h_i x_i$. Its cluster moments are the sums
\[
 \mathcal M_{P,w}(N)=\sum\limits_{x_1\cdots x_r=N} w(x)P(x)
\]
for $w(x)=(h\cdot x)^s$. Indeed the $s$th derivative of the sum of the $s$th powers of the displacements from the old cluster centre equals $s!$ times this moment. Varying $h$ and polarizing gives all homogeneous weights of degree $s$. This is a commuting perturbation by the individual gradings. The bound $x_i\le N$ isolates each fixed cluster for sufficiently small $t$. All sampling sets below are finite. These are moments of slopes, not higher-order corrections to a single eigenvalue.

\begin{theorem}[Ordered reconstruction]\label{moment}
On the same levels $\mathcal N_{r,d}$, the moments of orders zero through
\[
 m=\min\left(d,\binom r2\right)
\]
determine the ordered polynomial $P$. For $r\ge2$ and $d\ge\binom r2$ the order bound is sharp on the polynomial space, even with access to every level. For any $d$ one can select $\binom{r+d}{r}$ independent scalar linear observations from the indicated moments, and this count is optimal on that space.
\end{theorem}
\begin{proof}
Suppose all data vanish. Repeat the support induction in Theorem~\ref{sample}, now for every choice of free coordinates. After terms on smaller supports disappear, the remaining ordered tuples at a square-free node constitute one permutation orbit of a vector padded by ones. Two ways to separate them give the asserted minimum.

If moments through $d$ are available, use the polynomial with conjugated coefficients $\overline P$ as the weight at the real nodes. The sum of squares is zero. Alternatively, to single out an ordered tuple $y$ in an orbit, at step $i$ let $B_i$ be the set of distinct values remaining after the first $i-1$ prescribed entries have been removed from the original multiset, one copy at a time. Then
\[
 w_y(x)=\prod\limits_{i=1}^r\prod\limits_{\substack{v\in B_i\\v\ne y_i}}
 \frac{x_i-v}{y_i-v}
\]
is one at $y$ and vanishes at the first mismatch on any other tuple. Its degree is at most $\sum_i(r-i)$. These coordinate degree bounds are related to the classical Artin monomials for the symmetric group \cite{artinbasis}. In both cases each ordered value vanishes, and the interpolation fact finishes the proof. Full column rank permits selection of a basis of scalar observations.

For sharpness take the Vandermonde polynomial $\Delta(x)=\prod_{i<j}(x_i-x_j)$. Its weighted sum vanishes separately on every orbit for each weight of smaller degree. Indeed repeated coordinates kill $\Delta$, and the alternating part of a lower-degree weight is zero by divisibility by $\Delta$. The example is a polynomial obstruction and need not be a difference of Hilbert polynomials of smooth varieties.
\end{proof}

\paragraph{Why a single signed charge suffices in two variables.}
Every ordered polynomial splits uniquely as
\[
 P(x,y)=S(x,y)+(x-y)T(x,y)
\]
with $S,T$ symmetric of degrees at most $d,d-1$. The ordinary data measure $S$. With the charge $x-y$, the first signed cluster moment measures the divisor sums of $(x-y)^2T$. For the even lattice the physical charge is twice this one. Changes within a cluster need not be individually resolved.

\begin{corollary}[Five-dimensional sampling window]\label{window}
With $P(0,0)$ known and $d=5$, eleven ordinary observations at $1,\ldots,11$ and nine first signed moments at
\[
 N\in\{2,3,4,5,6,7,8,10,12\}
\]
recover all ordered coefficients. Twenty scalar data are necessary in the unrestricted polynomial model with fixed constant. Even if both observables are measured at every level through $11$, the ordered polynomial is not determined in that model.
\end{corollary}
\begin{proof}
Apply the eleven-point argument of Theorem~\ref{inversefinite} to $S$. For zero signed data the levels $2,3,4,5,7$ give $T(1,y)=0$ at five distinct points, since the extra pair at $4$ is diagonal. Hence $T=(x-1)(y-1)C$ with $C$ symmetric of degree at most two. The levels $6,8,10$ give the three zeros $C(2,3)=C(2,4)=C(2,5)=0$. Thus $C=c(x-2)(y-2)$. At $12$ the pair $(3,4)$ forces $c=0$ since $(2,6)$ already vanishes. The dimension is $21-1=20$. Conversely the nonzero polynomial
\[
 (x-y)(x-1)(y-1)(x-2)(y-2)
\]
vanishes on every positive integer pair with product at most eleven. This obstruction even survives complete label resolution on that window.
\end{proof}

\subsection{The geometric ambiguity in every odd dimension}\label{oddmodels}
For $m\ge2$ let $\mathcal I_m\subset\mathbb P^m\times(\mathbb P^m)^*$ be the point--hyperplane incidence variety and let $Y_m=\mathbb P^{m-1}\times Q^m$ with $Q^m\subset\mathbb P^{m+1}$ a smooth quadric. Take the natural hyperplane classes on each factor. Put
\[
 B_m(x)=\binom{x+m-1}{m-1}.
\]
\begin{theorem}[Incidence and product]\label{allodd}
Among smooth connected complex projective Fano $(2m-1)$-folds with two globally generated line bundles of ample sum, the reduced degree spectrum of $\mathcal I_m$ characterizes exactly $\mathcal I_m$ and $Y_m$, up to polarized isomorphism and exchange. Agreement on $\mathcal N_{2,2m-1}$ suffices. The two models have the same ordinary multiplicities even if the common positive integer lattice spacing is changed. On the even lattice the absolute derivative of the sum of eigenvalues in the cluster at $8$ under the charge $E_Z-E_W$ is respectively
\[
 0\qquad\text{and}\qquad \frac8m B_m(2)B_m(4).
\]
\end{theorem}
\begin{proof}
The hypersurface sequences give
\[
 P_{\mathcal I_m}(x,y)=B_m(x)B_m(y)\frac{x+y+m}{m},
 \qquad
 P_{Y_m}(x,y)=B_m(x)B_m(y)\frac{2y+m}{m}.
\]
Thus symmetrization erases precisely the difference $(y-x)B_m(x)B_m(y)/m$. These smooth varieties are Fano by adjunction and their polarization images have different dimensions. The formula for the signed response follows by taking the two orders of $(2,4)$ with charges $\mp2$.

For necessity Theorem~\ref{sample} recovers the symmetrized polynomial. Write $H,K$ for the two Chern classes. The linear systems have a total of $2m+2$ sections. The top homogeneous part, compared with the incidence hypersurface of class $H+K$, gives
\[
 \int\limits_X H^iK^{2m-1-i}=0\quad(i\notin\{m-1,m\}),\qquad
 \int\limits_X (H^mK^{m-1}+H^{m-1}K^m)=2 .
\]
Here one uses nonnegativity to separate zero sums. Intersecting $H^{m+1}$ or $K^{m+1}$ with $(H+K)^{m-2}$ bounds both image dimensions by $m$. The joint map is finite because the sum is ample. Up to exchange the two dimensions are $(m,m)$ or $(m-1,m)$.

In the first case each system has $m+1$ sections. The image is a hypersurface of positive bidegree $(e,f)$ with joint degree $k$ satisfying $k(e+f)=2$. Thus the map is birational onto a bilinear hypersurface. Its defining matrix has rank at least two by integrality. The singular locus has codimension at least three, being the product of the projectivized kernels if both are nonempty. Normality and finiteness give an isomorphism. Smoothness then gives full matrix rank.

In the second case the image is the product of the two images. The section counts are $(m,m+2)$ or $(m+1,m+1)$. In each case one image fills its projective space and the other is a nondegenerate hypersurface. Its degree times the joint degree equals two. It must be an integral quadric and the map is birational. Such a quadric is normal, including a smooth conic in the lowest dimension, so again the map is an isomorphism and smoothness follows. The second choice would give $Q^{m-1}\times\mathbb P^m$, with one section fewer in $h^0(2A)+h^0(2B)$ than $2\binom{m+2}{2}$. The first choice gives $Y_m$.
\end{proof}

For $m=2$ the alternative is a product of three projective lines with the last two grouped by the Segre polarization. For $m=3$ we recover the fivefold case. The latter is singled out by the six-matrix angular algebra. The extension to other $m$ concerns the degree spectrum alone.

\subsection{What even complete charge data can miss}\label{cubics}
The alternatives in Theorem~\ref{allodd} concern the particular spectrum of incidence. There is no comparable rigidity throughout the class, even with both degrees recorded.

\begin{proposition}[A family invisible to all degree probes]\label{invisible}
For $m\ge2$ replace $Q^m$ in the product by a smooth cubic $C^m\subset\mathbb P^{m+1}$. These polarized Fano $(2m-1)$-folds have a common ordered Hilbert polynomial and form a positive-dimensional family of polarized isomorphism classes. In particular every perturbation acting by a prescribed function of the two degrees alone has the same graded multiplicities throughout the family.
\end{proposition}
\begin{proof}
Adjunction gives $-K_{C^m}=(m-1)\mathcal O_{C^m}(1)$ in additive notation. By the cubic hypersurface sequence the ordered polynomial is
\[
 B_m(x)\left[\binom{y+m+1}{m+1}-\binom{y+m-2}{m+1}\right].
\]
The complete linear system of the second bundle recovers the embedded cubic as its image, so polarized isomorphism requires projective equivalence. The two projection dimensions distinguish the factors. Smooth cubics form a nonempty open subset of a projective space of dimension $\binom{m+4}{3}-1$. The group of projective changes of coordinates has dimension $(m+2)^2-1$. Their difference is $m(m+1)(m+2)/6>0$. Thus the smooth parameter space cannot be covered by finitely many orbits, and there are at least this many parameters modulo coordinate changes.
\end{proof}
In dimension five the difference is ten. The missing information is visible in multiplication. For example, on the full section ring the kernel of the map from the third symmetric power of the degree-$(0,1)$ space to degree $(0,3)$ is the line of the cubic equation. These odd degrees are not required if the even ring is supplied instead. The section ring along the second even axis is the second Veronese ring of the cubic, whose projective spectrum recovers the cubic with its doubled polarization. For the cubic threefold the original hyperplane class is also determined by the torsion-free Picard group by the Lefschetz hyperplane theorem. Thus the distinction between knowing dimensions and knowing multiplication persists on the very lattice used for the angular spectrum.

\subsection{One three-point tensor on the positive spectrum}\label{triples}
The axis used in Proposition~\ref{invisible} belongs to the kernel removed from the heat trace. Can one recover the cubic without accessing a single zero mode? In the following models the answer uses only the first positive eigenspace and one output level. For comparison, Schaefer \cite{schtriple} studies reconstruction of Riemannian manifolds from the indexed triple products of Laplace eigenfunctions. Our product grading and the quadratic presentations below make a finite measurement possible. For the broader theory of relations of Veronese rings see Eisenbud, Reeves and Totaro \cite{ert}.

Let $X$ be the incidence variety $\mathcal I_m$, the product $Y_m$ of Theorem~\ref{allodd}, or $\mathbb P^{m-1}\times C^m$ of Proposition~\ref{invisible}, with $m\ge2$. Write $R_{a,b}$ for the section space of $aA+bB$ and $\mathcal H_\lambda$ for the sum of the positive even bidegrees of product $\lambda$. Set $D=2A+2B$. Thus
\[
 V=\mathcal H_4=R_{2,2},\qquad
 \mathcal H_{16}=R_{2,8}\oplus R_{4,4}\oplus R_{8,2}.
\]
The following data are defined in orthonormal bases, with the inner product linear in its second slot:
\[
 C_{ijk}=\langle e_k^{(16)},e_i^{(4)}e_j^{(4)}\rangle .
\]
They specify a map $\mu:\operatorname{Sym}^2 V\to\mathcal H_{16}$ by multiplication. We give $\operatorname{Sym}^2 V$ the metric inherited from $V\otimes V$, so $v\otimes v$ has norm $\|v\|^2$. No basis of a protected sector or choice of basis separating the three output bidegrees is required.

\begin{theorem}[Positive-level reconstruction]\label{onetriple}
The common zero scheme of the quadrics $\ker\mu$ in $\mathbb P(V^*)$ is exactly the image of $X$ under $|D|$. In particular the tensor up to independent unitary changes of the two eigenbases determines $(X,D)$ up to polarized isomorphism. The same conclusion holds under invertible changes of coordinates in the two spaces if the data are given as a linear map.
\end{theorem}
\begin{proof}
Use coordinates on the ambient product of projective spaces, with polynomial ring $T$. The single defining equation $F$ has bidegree $(a,b)$ equal to $(1,1),(0,2)$ or $(0,3)$. For every $q\ge1$ the hypersurface sequence gives
\[
 R_{2q,2q}=T_{2q,2q}/F T_{2q-a,2q-b}
\]
with a negative degree interpreted as zero. Indeed the only possible negative entry for $q\ge1$ is $-1$, and the relevant first cohomology vanishes by the projective space formulas. Every monomial of bidegree $(2q,2q)$ splits into $q$ blocks of bidegree $(2,2)$. In particular $\mu$ has image $R_{4,4}$.

Before quotienting by $F$, the relations between the block variables are generated by quadrics. Two block monomials with the same image have identical multisets of letters in each alphabet. Reassign letters by pairwise exchanges between blocks, first for one alphabet and then for the other. Each exchange changes the product by a quadratic binomial times the remaining blocks. Grouping by monomial image proves the assertion for arbitrary relations.

The diagonal ideal contributed by $F$ is generated in degree $q_0=\max(\lceil a/2\rceil,\lceil b/2\rceil)$. Indeed from each multiplier monomial in $T_{2q-a,2q-b}$ extract a factor in $T_{2q_0-a,2q_0-b}$, leaving whole blocks. Here $q_0\le2$. Passing to $V$ absorbs the linear relations. The remaining ideal is generated by its quadratic piece $\ker\mu$. The linear system $|D|$ embeds $X$ because the ambient Segre--Veronese system does. This proves the scheme assertion. An invertible output change preserves the kernel, and an input change transports its zero scheme by the dual projective transformation.
\end{proof}

For the cubic threefold product the recovered variety determines the cubic up to projective equivalence. Indeed its Picard group is generated by $A,B$ by the Lefschetz hyperplane theorem and the projective bundle formula. Lines in the first factor and curves in the second show that these are the two primitive nef rays. Their numerical dimensions are two and three, so the latter ray is distinguished intrinsically. Its complete linear system recovers the cubic in $\mathbb P^4$. In coordinates adapted to the factors one can also fix a nonzero first-factor quadratic $s$ and restrict to the inputs $s\otimes H^0(C^3,\mathcal O(2))$. Under ordinary polynomial multiplication the kernel on this slice maps onto the five-dimensional space $F\cdot T_1$ of quartics in the second alphabet. Its common cubic factor recovers $F$ up to scalar.

\begin{localtable}
\begin{tabular}{@{}lrrr@{}}
\toprule
Fivefold & $\dim\mathcal H_4$ & $\operatorname{rank}\mu$ & $\dim\ker\mu$\\\midrule
Point--hyperplane incidence &84&825&2745\\
$\mathbb P^2\times Q^3$ &84&825&2745\\
$\mathbb P^2\times C^3$ &90&975&3120\\\bottomrule
\end{tabular}
\end{localtable}

\subsection{Reconstruction from output intensities}\label{intensity}
Suppose arbitrary complex superpositions can be prepared in the first positive space and only the summed output intensity is available:
\[
 I(v)=\sum\limits_k\left|\sum\limits_{i,j}C_{ijk}v_iv_j\right|^2
     =\langle v^{\otimes2},Gv^{\otimes2}\rangle,\qquad G=\mu^*\mu .
\]
\begin{proposition}[Coherent input data]\label{gramrecover}
The function $I$ determines $G$ and hence the embedded variety. For $s=\dim\operatorname{Sym}^2 V$, at most $s^2$ suitably chosen unit inputs suffice in exact arithmetic.
\end{proposition}
\begin{proof}
The distinct monomials $v^\alpha\overline v^\beta$ with $|\alpha|=|\beta|=2$ are linearly independent as functions on complex space, by the invertible change to real and imaginary coordinates in the complexified polynomial ring. Homogeneity extends unit-sphere values to all inputs. Therefore the coefficients determine the Hermitian matrix $G$ including the known symmetric basis normalizations. Evaluation functionals span its real dual of dimension $s^2$, so one can select a basis of evaluations. Finally $\ker G=\ker\mu$.
\end{proof}
This bound is a sufficiency statement. In the incidence example it allows $3570^2$ intensities. It assumes known relative phases in the input superpositions. Measuring only the separate intensities of a prescribed input basis does not implement this polarization argument.

\paragraph{Singular values can be identical.}
Choose the quotient Fischer metric, with squared norm $\gamma!$ on an ambient monomial of exponent $\gamma$ and orthogonal complements to relations in each bidegree. On the ambient space the multiplication map $M$ satisfies
\[
 MM^*=\binom42^2 I=36I.
\]
Indeed, for each output monomial the squared coefficients of its splits sum to $\binom42$ per alphabet by the multinomial identity. Distinct monomials have disjoint splits. The adjoint already takes values in the symmetric square. For an output perpendicular to the defining ideal, $M^*$ is perpendicular to every tensor with one factor in the ideal, by the ideal property. Hence the same identity holds for $\mu$ on its image. In this metric every nonzero singular value is six. Even the full singular-value lists coincide for the two isospectral models.

\begin{corollary}[Maximizing inputs]\label{peak}
With this metric $I(v)\le36$ on the unit sphere. The projective set of maximizing inputs, mapped to $V^*$ by the Hermitian identification, is precisely $X$. More explicitly,
\[
 36-I(v)=36\|\operatorname{pr}_{\ker\mu}(v^{\otimes2})\|^2 .
\]
\end{corollary}
\begin{proof}
The Gram operator is $36$ times the orthogonal projection away from the kernel. The discrepancy vanishes exactly when the covector associated with $v$ annihilates all the quadratic relations on evaluation. Apply Theorem~\ref{onetriple}.
\end{proof}

This gives a stability statement for the locus of maxima for a fixed smooth model. For some model-dependent $c,C>0$ the discrepancy lies between $c\,\operatorname{dist}([v^*],X)^2$ and $C\,\operatorname{dist}([v^*],X)^2$ in the Fubini--Study distance. Indeed in unit local frames it is a sum of squares of the generating quadrics. Their differentials span the conormal space by scheme generation and smoothness. Uniform Taylor estimates in a tubular neighbourhood and compactness off it give the bounds. A uniform error $\epsilon$ in $I$ therefore places any measured maximizer within $\sqrt{2\epsilon/c}$ of the true variety. This does not estimate errors in the recovered moduli.

\paragraph{A test with two smooth cubics.}
Take
\[
 F_t(y)=\sum\limits_{i=0}^4 y_i^3+t y_0 y_1 y_2,\qquad t=0,1 .
\]
The gradient equations force $y_3=y_4=0$. For $t=1$ three nonzero remaining entries would imply $27=-1$ by multiplication, and one zero forces the others to vanish. The two smooth cubics are projectively inequivalent. The projective rank-one locus of the Hessian matrix has five points for $t=0$ and two for $t=1$. Indeed the first three by three block for $t=1$ has principal minor equations $36y_i y_j=y_k^2$ for distinct indices in $\{0,1,2\}$. Their product excludes three nonzero coordinates and a zero again forces all three to vanish. The two remaining axes supply the rank-one points. A linear change acts on the Hessian by congruence and transports this locus.

For the unit input proportional to $z_0^2y_0^2$, only $y_0F_t$ among the orthogonal quartic relations $y_iF_t$ overlaps $y_0^4$. Its squared norm is $48+2t^2$. Thus
\[
 I_t=36\left(1-\frac{24}{48+2t^2}\right),
 \qquad I_0=18,\qquad I_1=18.72.
\]
The specified coordinate input illustrates sensitivity. A comparison under unknown eigenbasis changes uses the entire response locus.

\subsection{An oscillator realization of the three-point tensor}\label{osc3}
Return to the six-matrix incidence model. The same tensor can be obtained by integrating three oscillator functions in the frozen normal coordinates. Use normalized sphere measure $du$, Lebesgue measure $dW$ on the ten real transverse coordinates and the normalized vacuum
$\chi(W)=\pi^{-5/2}\exp(-|W|^2/2)$. The fibre Gaussian realization sends a trace-free creation polynomial to $f(u,W)\chi(W)$, with the circular variables represented by $W_1\pm i W_2$ in the convention of Theorem~\ref{cas}. All Wick contractions internal to a polynomial vanish by the three trace equations. Thus its Gaussian inner product is the Fock inner product.

\begin{proposition}[Frozen oscillator overlaps]\label{oscillatoroverlap}
Let $f,g\in\mathcal H_4$ and $h\in\mathcal H_{16}$ in the angular realization, and write $\Psi_f=f\chi$ and similarly for the others. Then
\[
 \int\limits_{S^5}\int\limits_{\mathbb R^{10}}
 \overline{\Psi_h}\,\Psi_f\Psi_g\,dW\,du
 =\pi^{-5/2}\left(\frac23\right)^{13}
 \langle h,f\star g\rangle_{\rm ang,Fock}.
\]
The input and output metrics here are the angular Fock metrics.
\end{proposition}
\begin{proof}
The two inputs have transverse degree four. In the $(4,4)$ target the degree is eight. In the other two target summands it is ten, so spherical harmonic orthogonality in the transverse variables kills their overlaps with a product of degree eight for any radial weight. In the surviving integral change variables to $\sqrt{3/2}\,W$. The measure contributes $(2/3)^5$ and the three homogeneous polynomials contribute $(2/3)^8$. The remaining integral is the Gaussian pairing with the product polynomial, with an extra vacuum normalization $\pi^{-5/2}$. Its trace terms pair to zero against the trace-free degree-eight target by harmonic orthogonality, or by adjointness of the trace maps in the top Fock degree. The top projection is the Cartan product in Theorem~\ref{ring}.
\end{proof}

The numerical maximum $36$ uses the quotient Fischer metric. For incidence the two relevant bidegrees are irreducible, so invariant Hermitian norms differ from those of the angular model by a scalar on each. The maximizing locus is unchanged after normalizing by the observed maximum. Equivalently the last display describes transition matrix elements of a prescribed multiplication probe projected between frozen angular spaces. It does not derive a cubic interaction in the original bosonic Hamiltonian. Section~\ref{driven} constructs an external probe and controls its finite-time response.

\subsection{Visible infinitesimal deformations}\label{deformtensor}
Consider $X=\mathbb P^2\times C$, with $C=(F=0)$ a smooth cubic in $\mathbb P^4$. Its degree multiplicities are constant as $F$ varies. We compare the differential of multiplication with the classical Jacobian-ring description of cubic deformations (compare the period geometry in \cite{cfnp}). The map here uses the section ring of $X$.

\begin{theorem}[Tangent kernel]\label{tangentmu}
Let $S=\mathbb C[y_0,\ldots,y_4]$. For $F+\e G$, $\e^2=0$, the variation of $\mu$ is tangent to the orbit of invertible input and output basis changes if and only if
\[
 G\in (\partial_0 F,\ldots,\partial_4 F)_3 .
\]
Thus modulo these orbit directions the differential embeds the ten-dimensional complex Kodaira--Spencer space $H^1(C,T_C)$. Along a real path, if every coherent intensity is stationary after an infinitesimal unitary input change, the Kodaira--Spencer class vanishes as well.
\end{theorem}
\begin{proof}
The input is fixed. The output graded pieces can be trivialized to first order since the matrices of multiplication by $F$ on the relation spaces have full column rank. A maximal nonzero minor remains a unit over the dual numbers. The proof of Theorem~\ref{onetriple} works over this ring. The monomial exchanges are unchanged and every diagonal multiple of $F+\e G$ in degree $q\ge2$ factors linearly as a sum of products of a degree-two relation with $q-2$ blocks. Indeed one can select four letters of the first alphabet and one of the second from the multiplier. Thus the quadrics define the embedded family scheme-theoretically to first order.

If basis changes trivialize the tensor, the input change trivializes its kernel quadrics and hence the abstract family. Restrict its deformation class to a slice $\{p\}\times C$ and project the tangent bundle onto $T_C$. This gives the class of $G|_C$ under the connecting map for
\[
 0\longrightarrow T_C\longrightarrow T_{\mathbb P^4}|_C
 \longrightarrow \mathcal O_C(3)\longrightarrow0 .
\]
The restricted Euler sequence gives precisely the projective vector fields in degree zero and $H^1(T_{\mathbb P^4}|_C)=0$, using $H^1(\mathcal O_C)=H^1(\mathcal O_C(1))=H^2(\mathcal O_C)=0$ from the hypersurface sequence. Thus the kernel in $S_3$ consists of the span of $y_i\partial_jF$ and $F$, already in that span by Euler's identity. Conversely these variations come from linear substitutions, which induce the required changes in both spaces. Smoothness makes the five partial quadrics a regular sequence, since their only common affine zero is the origin. Their Koszul relations have no linear coefficients, giving dimension $35-25=10$ for the quotient.

Finally polarize the real derivative of $\|\mu(v,v)\|^2$ in the moving frame. Independence of the monomials of bidegree $(2,2)$ in $v,\bar v$ gives $(\mu^*\mu)'=0$. Its kernel is $\ker\mu$ and has constant dimension. Differentiating along any moving kernel vector shows its derivative stays in the original kernel. The quadrics are therefore stationary to first order, which suffices by the preceding argument. This implication does not require arbitrary linear substitutions to preserve the metric.
\end{proof}

\subsection{Twenty intensity readings on a marked cubic slice}\label{twenty}
At the Fermat point write
\[
 F=F_0+\sum\limits_{i<j<k}c_{ijk}y_i y_j y_k,\qquad
 F_0=\sum\limits_{i=0}^4 y_i^3 .
\]
These ten square-free monomials complement the Jacobian ideal in degree three. Keep the coordinate axes and quotient Fischer metric calibrated. For a unit vector $w\in\mathbb C^5$ prepare $v_w=z_0^2(\bar w\cdot y)^2/2$. Let $D$ be the Gram matrix of $y_i F$ and put $r_i=w_i F(w)$. Orthogonal projection gives
\[
 I_F(v_w)=36\left(1-24\,r^t D^{-1}\bar r\right).
\]
Indeed the normalized second quartic $(\bar w\cdot y)^4/\sqrt{24}$ pairs with each relation by $\sqrt{24}$ times evaluation. The first quartic contributes no relation. At $F_0$ we have $D=48I$ and $D'=0$ in every slice direction, since each varied monomial has exponents at most two. Hence
\[
 dI_{F_0}(G)=-36\operatorname{Re}\big(\overline{F_0(w)}G(w)\big).
\]

\begin{corollary}[Local recovery with calibrated inputs]\label{fermatslice}
For each ordered index list $i<j<k$ take two vectors supported there with entries $(1,1,1)/\sqrt3$ and $(1,1,i_{\rm im})/\sqrt3$, where $i_{\rm im}=\sqrt{-1}$. These twenty readings give local real analytic coordinates on the marked slice near zero. This count is minimal for differentiable local recovery from real scalar readings with a differentiable inverse on the data.
\end{corollary}
\begin{proof}
Only the corresponding coefficient contributes. Writing its variation as $a+\sqrt{-1}\,b$, the pair of differentials is
\[
 \begin{pmatrix}-4&0\\\frac{4}{3}&\frac{8}{3}\end{pmatrix}
 \binom{a}{b}.
\]
Apply the inverse function theorem to the ten blocks. A differentiable left inverse requires rank twenty.
\end{proof}
By contrast every fixed maximizing input at the reference point has zero first derivative, by the uniform upper bound $36$. The incidence of the maximizing rays carries geometric information through their movement. The off-maximum values detect it linearly. Finite automorphisms still identify markings, and unknown eigenbases require a different measurement design.

\subsection{A driven transition on the exterior matrix domain}\label{driven}
We now return to the incidence realization with two colours and six matrices. The cubic slice above is a comparison family. Here we can obtain the incidence multiplication tensor from the dynamics of the exterior operator with an externally prescribed source.

Use the flat wall $x>R$ and write $H_R$ for the gauge-invariant Dirichlet operator. In leading frames let $u$ denote the spatial axis, $Z$ the transverse matrix and $W=(\sqrt2 x)^{1/2}Z$. Use a smooth radial cutoff $\rho$ equal to one up to radius $1/2$ and zero from radius one onwards. For a real $f\in\mathcal H_4$ define two multiplication operators, extended by zero off the chart,
\[
 B^{\rm G}_{f,R}=\rho(|Z|) f(u,W)\chi(W),\qquad
 B^{\rm P}_{f,R}=\rho(|Z|)\rho\!\left(\frac{|W|}{R^{1/4}}\right) f(u,W).
\]
For fixed $R$ both are bounded self-adjoint multiplication operators since the cutoffs and $f$ are real. Both are gauge invariant by the residual invariance and parity of the angular sections. For the polynomial source one can see this directly. The two columns of the Young diagram $[2,2]$ antisymmetrize two pairs of indices, so $f$ is a linear combination with tensor coefficients depending on $u$ of products of two transverse minors. Indeed $p_i m_j-p_j m_i=-2\sqrt{-1}\det W_{ij}$ for $p,m=W_1\pm\sqrt{-1}W_2$, with $W_{ij}$ the two selected columns. In trace normalization
\[
 \det W_{ij}\det W_{kl}
 =x^2\langle[Z_i,Z_j],[Z_k,Z_l]\rangle .
\]
Here the columns of $Z$ are the images under $X$ of a tangent frame in $u^\perp$, lying in the common perpendicular colour plane. The source weights curvature components anisotropically. A fully spatially invariant scalar would preserve the spatial representation.

Let $c_q=2\sqrt2(2q+5)$, $e_q=c_q R+z_1c_q^{2/3}$ and
\[
 A_q(s)=\frac{c_q^{1/6}\operatorname{Ai}(c_q^{1/3}s-z_1)}
 {|\operatorname{Ai}'(-z_1)|},\qquad
 D_{42}=\int\limits_0^\infty A_4(s)A_2(s)\,ds>0 .
\]
These half-line ground functions have unit norm by integrating the derivative of $t\operatorname{Ai}(t)^2-\operatorname{Ai}'(t)^2$. In the density convention of Theorem~\ref{wall}, absorbing the constant orbit volume into the identification, set
\[
 \Phi_{g,R}=J^{-1/2}\rho(|Z|) A_q(x-R)(\sqrt2 x)^{5/2}\Psi_g(u,W)
\]
for a section of shell $q$. Extend linearly over shells. The input has $q=2$ and the output has $q=4,5$.

\begin{lemma}[Uniform packets in a fixed oscillator shell]\label{lem:packets}
Let $\mathcal M$ be any fixed finite-dimensional spatially equivariant space of smooth sections of the colour-singlet oscillator shell $q$ over $S^5$, with the projective descent rule. The fibre functions may be arbitrary Hermite eigenfunctions in that shell, including traced tensors. For the packet map just defined and each fixed radial Airy eigenfunction (ground or excited), let $e_{q,j}=c_qR+z_jc_q^{2/3}$ be the associated centre. Uniformly on $\mathcal M$,
\[
 \|\Phi_{g,R}\|^2=\|g\|^2+O(e^{-cR})\|g\|^2,\qquad
 \|(H_R-e_{q,j})\Phi_{g,R}\|\le K_{q,j,\mathcal M}R^{-1}\|g\|.
\]
For finitely many radial modes the Gram matrix on the corresponding packet space is the identity up to an exponentially small error.
\end{lemma}
\emph{Proof.}
In unit-width coordinates the fibre eigenfunctions are polynomials of degree at most $2q$ times the vacuum. Their Hermite lower terms are necessary for the eigenvalue but do not change the estimates of polynomial moments. Write $\Xi_x=(\sqrt2 x)^{5/2}\Psi_g(u,(\sqrt2 x)^{1/2}Z)$ in the flat chart. Then $N_x\Xi_x=c_qx\Xi_x$, where $N_x=-\Delta_Z+2x^2|Z|^2$. The leading-axis form of Section~\ref{wallsec} gives the differential operator on this localized packet. Differentiating at fixed $Z$ gives
\[
 \partial_x\Xi_x=x^{-1}\mathcal D\Xi_x,\qquad
 \partial_x^2\Xi_x=x^{-2}(\mathcal D^2-\mathcal D)\Xi_x,\qquad
 \mathcal D=\frac{5+Z\cdot\partial_Z}{2} .
\]
Under unitary transverse dilation these are fixed operators on the polynomial-Gaussian space, with bounded norms there (the image need not stay in the shell). Horizontal derivatives of orders one and two are also bounded on this fixed finite section space, since the connection and dilation commute and the base is compact. In particular on the support of the cutoff $(\nabla^h)^*G_x\nabla^h$ applied to the packet has norm bounded by $KR^{-2}\|g\|$: the tensor $G_x$ is horizontally parallel in the leading-axis form, and its norm is at most $K/x^2$. The quartic multiplication and $V_J$ cost $O(R^{-2})$ in norm by Gaussian moments and the uniform density estimate. Derivatives of $\rho$ are supported away from zero and cost $O(e^{-cR})$ even after polynomial factors of $x$.

For a normalized radial function $A_{q,j}(x-R)$, the terms with two radial derivatives on that function cancel $(c_qx-e_{q,j})$ by its Airy equation. The mixed radial derivative and the second width derivative contribute at most
\[
 K\left(R^{-1}\|A_{q,j}'\|+R^{-2}\|A_{q,j}\|\right)\|g\| .
\]
The remaining terms after the cutoff have the estimates just given. The packet vanishes on the wall; its explicit derivatives and decay give form membership by smooth support truncation, and its distributional image given by the chart operator is in $L^2$. By the definition of the Dirichlet operator via the closed form this proves operator-domain membership and the residual bound. Unitarity of width scaling and Gaussian tails give the Gram assertion using orthonormality of the radial Airy eigenfunctions. All estimates are uniform by finite dimensionality, including as the coefficients of traced Hermite polynomials vary in the fixed space. $\square$

\begin{theorem}[Finite-time response]\label{pulse}
Fix $T>0$. Let $U_\lambda$ start at the identity with Hamiltonian
$H_R+\lambda\cos((e_4-e_2)t)B_{f,R}$ for either source. For unit angular inputs $f,g\in\mathcal H_4$ and output $h\in\mathcal H_{16}$, with $f$ real,
\[
 \left.\frac{d}{d\lambda}\right|_{0}
 \langle\Phi_{h,R}, U_0(T)^* U_\lambda(T)\Phi_{g,R}\rangle
 =-\frac{\sqrt{-1}\,T}{2}D_{42}\kappa
 \langle h,f\star g\rangle_{\rm ang,Fock}+O_T(R^{-1}),
\]
where $\kappa=\pi^{-5/2}(2/3)^{13}$ for the Gaussian source and $\kappa=1$ for the polynomial source.
\end{theorem}
\begin{proof}
Lemma~\ref{lem:packets} applies to the three fixed shells. For each fixed $R$ the perturbation is bounded. Iterating the integral equation once gives the derivative as $-\sqrt{-1}$ times the integral from zero to $T$ of
\[
 \cos((e_4-e_2)t)
 \langle e^{-\sqrt{-1}tH_R}\Phi_{h,R},
 B_{f,R}e^{-\sqrt{-1}tH_R}\Phi_{g,R}\rangle .
\]
On each shell replacing a propagated packet by its scalar phase times the initial packet costs $O_T(R^{-1})$ in norm by integration of the residual. Although $\|B^{\rm P}_{f,R}\|=O(R)$, either source applied to an initial packet has bounded norm by Gaussian moments. In each term with one error move the source onto the intact packet. The term with two errors costs at most $O_T(R^{-2})O(R)$. This is why a growing cutoff is allowed.

In the resulting static pairing the factors $J$ and the transverse scaling cancel. Removing the cutoffs costs $O(\exp(-c\sqrt R))$ for some $c>0$. Proposition~\ref{oscillatoroverlap} gives the Gaussian factor. For the polynomial source the two packet vacua already give the Fock measure, so the factor is one. In either case transverse degree ten pairs to zero and the radial integral for degree eight is $D_{42}$. With $\omega=e_4-e_2$ the remaining integral is
\[
 \int\limits_0^T e^{\sqrt{-1}\omega t}\cos(\omega t)\,dt
 =\frac T2+\frac{e^{2\sqrt{-1}\omega T}-1}{4\sqrt{-1}\omega}.
\]
Since $\omega$ grows linearly in $R$, the assertion follows.
\end{proof}

Complex probe directions can be assembled from the complex amplitudes of two real drives. For real inputs the squared norm of the response projected onto the output packets gives the corresponding intensity after calibration, up to $O_T(R^{-1})$. Full complex polarization requires phase control. The derivative is taken before the large-radius limit. The estimate gives neither uniform finite-strength control for the growing source nor isolated eigenstates or a long-time resonance theorem.

\paragraph{Numerical checks.}
The supplementary calculation projects normalized quartics using a QR decomposition. With central step $10^{-4}$ the largest entrywise discrepancy from the twenty-dimensional Jacobian was below $2\cdot10^{-9}$. The extreme singular values are $4.34216$ and $2.45654$. Airy quadrature gives $D_{42}=0.99033357$ and $D_{42}\kappa=0.0002908844$ for the Gaussian source. The source norms differ, so these constants alone do not measure experimental efficiency. The script checks the scalar oscillatory integral separately from the operator estimate.

\subsection{Shrinking spectral windows and detuning}\label{windowdrive}
The same construction can use exact spectral filters even when the centres lie among other channels. For $1\le T=o(R)$ put
\[
 L=\frac{R}{T},\qquad P_q=\mathbf 1_{[e_q-\frac{1}{T},\,e_q+\frac{1}{T}]}(H_R),\qquad
 \widetilde\Phi_{g,R}=P_q\Phi_{g,R}
\]
on each shell. In the polynomial probe replace $R^{1/4}$ by $L^{1/4}$. Set $\operatorname{sinc}(s)=\sin(s)/s$ with value one at zero.

\begin{corollary}[Filtered response]\label{filtered}
For bounded real $\sigma$ drive at $\omega+\sigma/T$, with $\omega=e_4-e_2$. With both packets filtered as above, the derivative in Theorem~\ref{pulse} divided by $T$ equals
\[
 -\frac{\sqrt{-1}}{2}e^{-\sqrt{-1}\sigma/2}
 \operatorname{sinc}\!\left(\frac{\sigma}{2}\right)\,D_{42}\kappa
 \langle h,f\star g\rangle_{\rm ang,Fock}+O\!\left(\frac{T}{R}\right).
\]
In particular the window about $e_2$ has rank at least $\dim R_{2,2}$ and that about $e_4$ has rank at least $\dim R_{4,4}$ for large $R$.
\end{corollary}
\begin{proof}
The spectral theorem gives
$\|(1-P_q)\Phi_{g,R}\|\le T\|(H_R-e_q)\Phi_{g,R}\|=O(L^{-1})$
for unit sections. This proves injectivity on each indicated space by the packet norm estimate. Uniformly up to time $T$, the propagated filtered packet differs from the original packet times its scalar phase by $O(L^{-1})$. The new source norm is $O(L)$ and its norm on an original packet remains bounded. Thus the same two-error argument costs $O(L^{-1})$ after averaging. The omitted Gaussian tail is $O(\exp(-c\sqrt L))$. The slow exponential averages to
$\int_0^1\exp(-\sqrt{-1}\sigma s)\,ds$ and the fast one contributes $O(1/(RT))$.
\end{proof}

For instance $T=\sqrt R$ gives windows of half-width $R^{-1/2}$ with normalized amplitude error $O(R^{-1/2})$. The sinc profile comes from the rectangular time interval. The geometric information is in its coefficient. Filtering retains a marked subspace selected by the initial packets. Neither the full rank of the window nor a canonical choice of states from the unmarked spectrum follows.

\subsection{Selecting one copy inside a spectral window}\label{windowselection}
How much of the preparation in Corollary~\ref{filtered} can be dispensed with? Global rotations act identically on several copies. Rotations fixing the leading spatial direction provide a second observable.

Take $l=2,4$ and let $P$ cut out both the window of half-width $\delta=1/T$ about $e_l$ and the spatial $O(6)$ type $[l,l,0]$, with $1\ll T\ll R$ (both $T$ and $R/T$ tend to infinity). At almost every matrix the leading singular line is simple. Rotate the perpendicular five-plane at fixed leading vector $u$, and let $Q$ denote the fibre isotypic projection onto $[l,l]_5$, obtained by the compact stabilizer character projector acting on the columns of $Z$. In a frame at fixed $u$ this action is unitary for both $dZ$ and $J\,dZ$, since the density and the chart constraint depend only on $ZZ^t$. Thus it is an orthogonal projection also in flat density. The residual colour actions and endpoint identification are compatible with this projector, as is horizontal parallel transport. The leading-axis form in Section~\ref{wallsec} shows that $\nabla^h$ transports isotypic subbundles, so its rough Laplacian commutes with $Q$. On the tube the horizontal metric is uniformly comparable with $x^{-2}I$. In flat density the orthogonal character projector commutes with the fibre Dirichlet Laplacian on each invariant fibre domain, by rotational invariance of its closed form. In particular it contracts the vertical Dirichlet seminorm (apply this on the localized radial cutoff, extended by zero); the horizontal estimate follows from the isotypic parallel transport and metric comparability. Consequently a cutoff times $Q$ applied to a form-domain vector is again a localized form-domain test. Outside the simple-leading-line set one can define $Q$ arbitrarily on the null set.  This definition is independent of the sign of $u$ and the frame. Equivalently, on the given spatial type, take the largest allowed tangent Casimir value $2l(l+2)$. Indeed the restriction to $O(5)$ has types $[l,r]$, $0\le r\le l$, with values $l(l+3)+r(r+1)$ by branching \cite{gw}. The fibre operation is equivariant under global rotations. It need not commute with the Hamiltonian.

\begin{theorem}[Tangent selection in a full spectral window]\label{select}
For large $R$, $\operatorname{ran}P$ contains at least three copies of $[2,2,0]$ for $l=2$ and seven of $[4,4,0]$ for $l=4$, respectively. Yet
\[
 \mathcal E_l=\operatorname{ran}\mathbf 1_{(1/2,1]}(PQP)
\]
is exactly one copy, of dimension $84$ or $825$. Its projection differs in operator norm by $O(T/R)$ from the projection onto the corresponding packet space of Section~\ref{driven}. The spectrum of $PQP$ outside this copy tends uniformly to zero.
\end{theorem}
\begin{proof}
\emph{Counting copies.}
The central spatial inversion acts trivially on $[l,l,0]$. On the cover this makes the sections even in $u$, since transverse sign reversal is a colour rotation. Descent therefore selects the symmetric part of the two circular factors. In shell $q=l$ the resulting fibre is $\operatorname{Sym}^2(\operatorname{Sym}^l\mathbb C^5)$. For clarity the multiplicities of $[l,r]_5$ in it are
\[
 \begin{array}{c|ccccc|c}
 l\backslash r&0&1&2&3&4&\text{total}\\ \hline
 2&2&0&1&-&-&3\\
 4&4&0&2&0&1&7
 \end{array}
\]
Indeed Fischer separation for two vectors in dimension five \cite{lavsep,howe} splits off the free trace variables $p^2,p\cdot m,m^2$. The joint harmonic multiplicity space of $[l,r]$ is $\det^r\otimes\operatorname{Sym}^{l-r}\mathbb C^2$ under mixing the vectors, by the two-row Young decomposition. Thus $r$ must be even. For $d=(l-r)/2$, each trace monomial of exponents $(a,b,c)$ summing to $d$ leaves exactly one harmonic weight of bidegree $(l-2a-b,l-b-2c)$. Exchange reverses $a,c$ and has positive sign on fixed weights since $r$ is even. Counting triples with $a\ge c$ gives the table. For an independent character identity put $h_l(t_1,t_2)$ equal to the complete symmetric polynomial of degree $l$ in the five weights $1,t_1,t_1^{-1},t_2,t_2^{-1}$ of the vector representation. The character of the symmetric fibre is
\[
 \frac12\big(h_l(t)^2+h_l(t_1^2,t_2^2)\big).
\]
Multiply it by $\prod_{\alpha>0}(1-t^{-\alpha})$ for the four positive $B_2$ roots $(1,-1),(0,1),(1,0),(1,1)$. The coefficients at the dominant monomials $t_1^lt_2^r$ give exactly the table. This extraction is the Weyl character formula: only the identity Weyl term has dominant exponent after subtracting the Weyl vector.

Each occurrence supplies one ambient copy by sphere branching and reciprocity. By compact homogeneous-space reciprocity the copy count is the branching multiplicity one times the fibre multiplicity in the table. These finite rotation modules give smooth sections of the oscillator bundle. Apply Lemma~\ref{lem:packets} to their direct sum, with the ground Airy mode, to obtain the uniform $O(R^{-1})$ residual including the traced Hermite components. The spectral projection loses at most $O(T/R)$ in norm on unit vectors, proving the lower bounds. Global group operators alone act as the identity on the multiplicity factor.

\begin{lemma}[Exclusion estimate]\label{lem:exclude}
Let $F_l$ project onto the original moving packets of tangent type $[l,l]_5$. Every unit vector in $\operatorname{ran}P$ perpendicular to these packets satisfies $\|Q\psi\|^2\le K(\delta+R^{-1})$.
\end{lemma}
\emph{Proof of Lemma~\ref{lem:exclude}.}
Let $\psi$ be a unit vector in $\operatorname{ran}P$. Work in flat density on the tube, writing $\psi_0=J^{1/2}\psi$ there and $v=\rho Q\psi_0$, extended by zero in $Z$. Here $\rho=\rho(|Z|)$ is the cutoff of Section~\ref{driven}. Since $V\ge2x^2|Z|^2$ and the energy is $O(R)$, the squared mass outside $|Z|<1/2$ is $O(R^{-1})$. Thus $\|Q\psi\|^2\le\|v\|^2+O(R^{-1})$.

Write $N_x=-\Delta_Z+2x^2|Z|^2$ and $s=x-R$. Testing the window equation against $\rho^2Q\psi_0$ gives
\[
 \langle v,(-\partial_s^2+c_l s-z_1 c_l^{2/3})v\rangle
 +\langle v,(N_x-c_l x)v\rangle\le K(\delta+R^{-1}).
\]
Here and below the pairings are forms. Indeed $Q$ commutes with the vertical Laplacian, radial derivative and invariant potentials. Integration by parts costs $\|\,|\nabla\rho|Q\psi_0\|^2=O(R^{-1})$. The quartic is nonnegative and $V_J=O(R^{-2})$. The horizontal pairing is $O(R^{-2})$ even across types. For the standard generators $L_{ij}$ of spatial rotations, the horizontal derivative along a unit tangent vector $e$ is the action of the rotation in the plane $(u,e)$ on the section. At each $u$ expand the $n$ such rotations in the orthonormal basis of all generators. Their coefficient vectors are orthonormal. Therefore pointwise the squared horizontal norm is at most $\sum_{i<j}|L_{ij}\psi_0|^2$. Integrating over the rotationally invariant tube gives at most $2l(l+3)\|\psi_0\|_{\rm tube}^2$ by the ambient Casimir on the fixed type.  This applies also to the test vector because both cutoff and projection are equivariant. The inverse strip metric is bounded by $K/R^2$ on the tube. Finally $\|(H_R-e_l)\psi\|\le\delta$.

Both forms on the left are nonnegative. The first has a fixed gap above the radial ground function. The second, restricted to tangent type $[l,l]$, starts at shell $l$ by tensor degree and has gap $4\sqrt2 x$ to the next singlet shell. Let $B_x$ denote its bottom projection in this type, and $A$ the radial ground projection at fixed $Z,u$. For $\eta=\delta+R^{-1}$ we obtain
\[
 \|(1-A)v\|^2\le K\eta,\qquad
 \|(1-B_x)v\|^2\le \frac{K\eta}{R}.
\]
Taking square roots gives distances of orders $\sqrt\eta$ and $\sqrt{\eta/R}$. The second estimate is for the direct integral projection at the moving $x$. The two projections need not commute. Replace $B_x$ by $B_R$ on $Av$ only. Dilation of the finite oscillator basis gives $\|B_x-B_R\|\le Ks/R$. Since $Av$ has the radial ground profile times an $x$-independent fibre vector, its finite second radial moment gives $\|(B_x-B_R)Av\|\le KR^{-1}\|v\|$. Also
\[
 \|(1-B_x)Av\|\le\|(1-B_x)v\|+\|(1-A)v\|.
\] Consequently
$\|v-B_R Av\|\le K(\sqrt\eta+R^{-1})$.
The range of $B_R A$ in the given spatial type is one copy by reciprocity, the product of branching multiplicity one and fibre multiplicity one (the last nonzero table entry). Restoring the moving width on its normalized basis costs $O(R^{-1})$ by the same dilation estimate. Restoring the cutoff costs exponentially little.

If $\psi\perp\operatorname{ran}F_l$, then $v$ pairs to zero with every uncut moving packet in flat coordinates, since the cutoff is already in $v$. Let $\mathcal U_R$ denote the uncut moving packet space in the flat extension. Its projection differs from that onto $\operatorname{ran}(B_RA)$ by $O(R^{-1})$, as just shown by the dilation comparison on an orthonormal basis. Thus
\[
 \|v\|=\operatorname{dist}(v,\mathcal U_R)
 \le\|v-B_RAv\|+KR^{-1}\|B_RAv\|
 \le K(\sqrt\eta+R^{-1}).
\]
Squaring and adding the outer mass proves $\|Q\psi\|^2=O(\eta)$. This proves Lemma~\ref{lem:exclude}. $\square$

Since $Q$ is orthogonal, $PQP$ is a positive contraction on $\operatorname{ran}P$ regardless of whether $Q$ commutes with the Hamiltonian. By Lemma~\ref{lem:exclude} and the variational principle all but at most $\operatorname{rank}F_l$ eigenvalues of the compression are $O(\eta)$.

\emph{Recovering the copy.}
For a unit packet $\phi$, $Q\phi=\phi$ and $\|(1-P)\phi\|=O(T/R)$. Thus $\|(1-PQP)\phi\|\le 2\|(1-P)\phi\|$. The spectral projection above $1/2$ loses at most twice this residual. It is injective on the packet space, so equality of ranks follows. The equal-rank projection distance bound follows from the largest principal angle. Equivariance identifies the representation.
\end{proof}

The two selected spaces can replace the input and the degree-eight output in Corollary~\ref{filtered}. Indeed the polar isometry of the selecting projection restricted to the packet space changes unit vectors by $O(T/R)$, so the two-error estimate there still applies. These two levels suffice for the multiplication kernel since the degree-ten targets are orthogonal to the image. The projector $Q$ is an idealized observable tied to the instantaneous leading axis. Realizing it by a laboratory interaction remains open. Individual energy eigenvectors need not span the selected copy separately, and the prescribed source still requires control of its angular coefficients.

\subsection{Limits of selection by energy}\label{resolutiontest}

Fix the spatial type $[l,l,0]$, $l=2,4$, throughout. Count multiplicity in copies, so that one simple level in the multiplicity space represents $84$ or $825$ states. The answer depends on whether radial excitations of lower shells are admitted.

\paragraph{The compressed splitting.}
Let $a\le b'$ be the harmonic degrees of the two circular factors and $[l,r]$ the tangent type. In the first radial mode of shell $l$, the coefficient of $R^{-2}$ following $e_l$ is
\[
 b_l(r,a,b')=\frac{l(l+5)+10}{2}+2l(l+3)
 +\frac34\big(a(a+3)+b'(b'+3)\big)
 -\frac32\big(l(l+3)+r(r+1)\big).
\]
Indeed add the rough Casimir difference to Theorem~\ref{cas}. The shell compression has zero first width derivative within the shell, and replacing $x^{-2}$ by $R^{-2}$ in the Airy expectation costs $O(R^{-3})$. To enumerate, split each symmetric power into harmonic degrees $l,l-2,\ldots,0$. Take the symmetric square on equal factors and the tensor product on unequal ones. Keeping first row $l$ by the Weyl character formula gives the following list, with each entry occurring once. The exact character calculation is in the supplement.
\[
\begin{array}{c|c|c}
 l &(r,a,b')\ \text{in increasing energy order}& b_l\ \text{in the same order}\\ \hline
 2 &(2,2,2), (0,0,2), (0,2,2)&23,\ \frac{49}{2},\ 32\\
 4 &(4,4,4), (0,2,2), (2,2,4), (0,0,4)&49,\ 52,\ \frac{113}{2},\ 58\\
   &(0,2,4), (2,4,4), (0,4,4)&\frac{131}{2},\ 70,\ 79
\end{array}
\]
The desired copy is lowest in each list. The corresponding gaps are $3/(2R^2)$ and $3/R^2$ to leading order. These lists describe a compression. The following statement concerns the full flat-wall operator.

\begin{theorem}[Full operator obstruction to uniform energy selection]\label{flowobstruction}
Put $m_l(R)=e_l+b_l(l,l,l)/R^2$. For any fixed $\gamma>0$, the spectral window $|E-m_l(R)|<\gamma/R^2$ captures asymptotically all the norm of the target packets, uniformly on their unit sphere. Nevertheless, for each $l$ there are arbitrarily large radii at which no spectral projection of the given spatial type onto a single copy captures more than half the squared norm of a unit target packet. Along such a sequence the window contains at least two copies, even for half-width $R^{-5/2}$.
\end{theorem}

 \begin{proof}
\begin{lemma}[Auxiliary localization at the corrected centre]\label{lem:aux}
In the fixed spatial multiplicity space there is a normalized full-operator vector $w_R$ with
\[
 \|(H_R-m_l(R))w_R\|=O(R^{-3}),\qquad
 \|w_R-\phi_R\|=o(1),
\]
where $\phi_R$ is a normalized moving target packet, with a matching choice of phase. The construction is equivariant.
\end{lemma}
\emph{Proof of Lemma~\ref{lem:aux}.}
Use the auxiliary Dirichlet tube $|Z|<2$, $x>R$ in flat density and restrict its closed form to the range of the tangent projection $Q$ of Theorem~\ref{select}. The form domain is the localized Dirichlet domain of Lemma~\ref{lem:axis}, intersected with this range and the fixed spatial type. It consists of the corresponding Sobolev sections with zero trace at $x=R$ and $|Z|=2$ and finite potential form. The restriction is closed, since $Q$ is bounded on $L^2$ and preserves the localized form domain. Compression here means the self-adjoint operator associated to this restricted form. Pass to one multiplicity space by factoring out the fixed spatial representation. The bottom transverse mode $\xi_x$ of this type is unique by branching and has energy $c_l x$. Use its full-space normalization and the dilation phase with $\langle\xi_x,\partial_x\xi_x\rangle=0$. We claim that the auxiliary bottom is
\[
 \nu_l(R)=m_l(R)+O(R^{-3})
\]
and its normalized ground vector converges up to phase in norm to $A_l(x-R)\xi_x$.

Here are details of the comparison. Extend a tube test by zero and write it as $a(x)\xi_x+g$ with $g\perp\xi_x$ fibrewise. For the comparison extend the quartic and the horizontal correction $G_x-x^{-2}I$ by multiplication by nonnegative radial cutoffs equal to one on $|Z|\le2$ and zero beyond $|Z|=3$. The latter correction is positive on the support before extension, by its formula in Lemma~\ref{lem:axis}. Extend $V_J$ by the same cutoff. These extensions give a positive horizontal form and an error bounded below by $-K/R^2$ from $V_J$. Use the restricted form on the extended transverse space; $Q$ is vertical isotypic throughout, and the first shell and transverse gap of this type are unchanged for $N_x$. The cutoff choices do not affect the form on zero-extended tube tests. The diagonal scalar form is
\[
 \int\limits_R^\infty \left(|a'|^2+
 \left(c_l x+b_l(l,l,l)x^{-2}+O(x^{-5})\right)|a|^2\right)\,dx .
\]
The angular correction beyond the rough term costs $O(x^{-5})$ by Gaussian moments. The diagonal width cost is included in $b_l$. On $g$ the extended form after subtraction of $e_l$ bounds
\[
 \|\partial_xg\|^2+\int c_l(x-R)|g|^2\,dx\,dZ\,du+
 (4\sqrt2 R-z_1c_l^{2/3}-\frac{K}{R^2})\|g\|^2.
\]
Indeed $g$ lies in the same tangent type and is perpendicular to its bottom oscillator eigenspace. The extended quartic and horizontal forms are nonnegative. This in particular bounds $cR\|g\|^2$ for large $R$. The cross form is at most
\[
 K R^{-1}(\|a'\|+\|a\|)\|g\| .
\]
Indeed integrate the radial derivative onto $a\xi_x$, dropping the $a''$ term by orthogonality. The first two width derivatives have norms $O(x^{-1}),O(x^{-2})$. The quartic, Jacobian and angular terms applied to $\xi_x$ cost $O(x^{-2})$ in norm by fixed angular type and Gaussian moments. Young's inequality bounds the cross form (including its factor two) by $\frac12 cR\|g\|^2+KR^{-3}(\|a'\|^2+\|a\|^2)$. With $a$ of zero trace at $x=R$, write $L_0=-\partial_s^2+c_ls-z_1c_l^{2/3}$, $s=x-R$. Since $|x^{-2}-R^{-2}|\le 2s/R^3$, the resulting form after subtracting $m_l(R)\|a\xi_x+g\|^2$ is bounded below by
\[
 (1-KR^{-3})\langle a,L_0 a\rangle
 -KR^{-3}\|a\|^2+\tfrac14 cR\|g\|^2
\]
for large $R$. Here bounded terms in $m_l-e_l$ on $g$ have been absorbed into the retained transverse gap. This proves the claimed lower bound; the cut-off ground packet gives the upper bound $m_l+O(R^{-3})$ by the same diagonal calculation. In particular for the normalized auxiliary ground vector $\langle a,L_0 a\rangle=O(R^{-3})$ and $\|g\|^2=O(R^{-4})$. The fixed radial gap therefore makes $a$ converge to the normalized Airy ground profile up to phase, proving the asserted convergence. The tube ground state exists by local compactness and the transverse lower bound growing with $x$.

Cut this auxiliary eigenvector off inside $|Z|<1$ with cutoff one near zero. The commutator error is smaller than every inverse power of $R$. In fact, for a radial cutoff $\zeta$ supported away from zero the auxiliary form on $\zeta v$ minus $\nu_l\|\zeta v\|^2$ equals $\|\,|\nabla\zeta|v\|^2$ for a ground vector $v$. There $2x^2|Z|^2-\nu_l\ge c_\zeta R^2$ for large $R$. The density correction is bounded by $K/R^2$ and the remaining kinetic and potential forms are nonnegative. Thus for $0<a<b<2$ a cutoff supported in $|Z|>a$ and equal to one on $|Z|\ge b$ gives
\[
 \|\mathbf1_{|Z|\ge b}v\|^2\le K_{a,b}R^{-2}\|\mathbf1_{|Z|\ge a}v\|^2 .
\]
For any fixed annulus bounded away from zero choose an arbitrary finite number of intermediate radii below its inner boundary and iterate. This gives arbitrary inverse powers, and the same form identity then controls the first radial and vertical derivatives of $v$ on the annulus. Such cutoffs preserve $Q$.

The leading rough term preserves $Q$, since the canonical connection transports the tangent isotypic subbundles. The radial, vertical and multiplication terms commute with $Q$. Only the horizontal metric correction can leak into its orthogonal complement. Let $v_c$ be the cutoff auxiliary vector, before normalization, and $\zeta$ a smooth test in the fixed ambient type. In the full form identity test the restricted eigen-equation with $Q\zeta$ multiplied by the cutoff. The radial cutoff commutator is $-2\nabla_Z\rho\cdot\nabla_Z v-(\Delta_Z\rho)v$, of arbitrarily small inverse-power norm by the previous annular estimate. The remaining cross term satisfies
\[
 \left|\int\langle\nabla^h((1-Q)\zeta),
        (G_x-x^{-2}I)\nabla^h v_c\rangle\right|
 \le KR^{-4}\|\zeta\|\,\|v_c\| .
\]
The integral uses only the invariant tube $|Z|<1$, where the coefficient norm is $O(R^{-4})$. The ambient Casimir bounds both horizontal derivative norms there; the restriction of the test to the tube and its $Q$-projection stay in the fixed spatial type. One can insert a cutoff equal to one on the support to justify the tube test. This estimate is a bound by the $L^2$ norm of the full test, not just its energy. Consequently the form definition of the operator makes the normalized cutoff vector a member of its domain with full residual $O(R^{-4})$ about $\nu_l$. Tests in all other spatial types pair to zero by symmetry. Let $w_R$ denote this normalized auxiliary vector, transported back to the original density. Then
\[
 \|(H_R-m_l)w_R\|\le O(R^{-4})+|\nu_l-m_l|
 =O(R^{-3})=o(R^{-5/2}).
\]
The convergence just proved gives the stated phase choice and norm approximation after cutoff and transformation to the original density. Equivariance supplies the same construction for the whole rotation copy. This proves Lemma~\ref{lem:aux}. $\square$

For $I=(m_l-R^{-5/2},m_l+R^{-5/2})$ let $P_I$ be the full spectral projection. Lemma~\ref{lem:aux} and the spectral theorem give
\[
 \|(1-P_I)\phi_R\|\le\|\phi_R-w_R\|
 +R^{5/2}\|(H_R-m_l)w_R\|=o(1).
\]
The sharp residual estimate is needed only for $w_R$. Equivariance transfers the multiplicity-space estimate to the entire unit sphere of the target copy.

\begin{lemma}[Lower-shell trial spaces]\label{lem:lowertrial}
For every fixed $j\ge1$ the $j$th ordered exterior eigenvalue in the spatial multiplicity space, counting from one, is bounded above by $c_{l-1}R+C_j$.
\end{lemma}
\emph{Proof of Lemma~\ref{lem:lowertrial}.}
The section $f_1$ of Theorem~\ref{chain} with third weight zero is nonzero and belongs to shell $q=l-1$ with the required ambient type. Indeed the representative $B^{l-2}UV$ is unchanged by $p\leftrightarrow m$ since $l$ is even, and is even in $u$ since both $U,V$ change sign. Trace projection preserves this descent rule. In the multiplicity space take a normalized section of this copy and use the first $j$ radial Airy modes for slope $c_{l-1}$. Lemma~\ref{lem:packets} gives an invertible Gram matrix $I+O(e^{-cR})$ and residual $O_j(R^{-1})$ about each centre $c_{l-1}R+z_i c_{l-1}^{2/3}$. Thus the Rayleigh quotient on the $j$-dimensional span is at most $c_{l-1}R+z_j c_{l-1}^{2/3}+O_j(R^{-1})$, by the Gram estimate and Cauchy--Schwarz on the finite residual sum. The min--max principle proves Lemma~\ref{lem:lowertrial}. $\square$

\emph{Why one copy cannot suffice uniformly.}
Let $\phi_R$ be the normalized original target packet on the multiplicity space. Dilation $X=RY$ fixes the exterior domain and gives the common form
$R^{-2}(-\Delta_Y)+R^4 V(Y)$, on the common form domain $H_0^1(\{\|Y\|_{\rm op}>1\})\cap L^2(V(Y)\,dY)$, restricted to the gauge-invariant spatial multiplicity space. The dilation is unitary with the Lebesgue scaling factor. On compact positive radius intervals these forms are locally relatively continuous by their two positive terms. Compact resolvent follows from exterior confinement. Hence ordered eigenvalues are continuous and each isolated simple eigenprojection is locally continuous, by the resolvent identity for the forms. More explicitly, on the fixed domain the form difference at $R$ and $R_0$ is bounded in absolute value by $K_{R_0}|R-R_0|$ times the form at $R_0$. Factoring the shifted resolvent through the form domain gives norm convergence at $-1$ by a Neumann series. A contour enclosing just the simple eigenvalue then gives a norm-continuous rank-one Riesz projection in the multiplicity space. The dilated packet is norm continuous by its explicit formula.

Suppose that at every sufficiently large radius a simple level carries more than half the packet weight. It is unique, and its ordered index is locally constant because its squared overlap stays above $1/2$ on a neighbourhood, and the number of ordered levels below the isolating contour is locally constant. Thus the index is fixed on the whole tail. By capture its energy must be $m_l(R)+o(1)$.

But Lemma~\ref{lem:lowertrial} bounds that fixed index by $c_{l-1}R+C_j$. Since $c_{l-1}<c_l$, this contradicts the fixed index. At the resulting exceptional radii any window capturing more than half the weight must contain at least two copies.
\end{proof}

This argument allows both a multiple eigenvalue and sharing of weight between distinct levels. It proves neither an exact crossing nor a frequency of exceptional radii. It rules out uniform recovery by an energy projection even after fixing global symmetry. The tangent measurement of Theorem~\ref{select} avoids this obstruction.

\section{Semiclassical resolution of an arbitrary collision pattern}\label{strata}
At an exterior minimizer a single colour separates from the others. To distinguish other partitions we must specify how closely the state follows the chosen ray. We intersect the exterior with a neighbourhood of one orbit. This introduces a second boundary. Its contribution depends on the shape of the joint eigenvalue configuration, even within a fixed orbit type.

Let $D$ be a commuting unit tuple with $s\ge2$ distinct joint rows $h_a\in\R^b$ of multiplicities $k_a$. Thus $\sum\limits_a k_a h_a=0$, $\sum\limits_a k_a|h_a|^2=1$ and $\sum\limits_a k_a=k$. On the centred row space use the metric $\langle u,v\rangle_k=\sum\limits_a k_a u_a\cdot v_a$. Write
\[
 U=2(b-1)\sum\limits_{a<c}k_a k_c|h_a-h_c|,\qquad
 g_a=2(b-1)\sum\limits_{c\ne a}k_c\frac{h_a-h_c}{|h_a-h_c|},
 \qquad p=|g-Uh|_k .
\]
Here $g$ differentiates $U$ along the fixed block pattern. In particular $\langle g,h\rangle_k=U$ and $p$ measures the tangential derivative on its unit sphere. Let $\Lambda_D(R,L)$ denote the Dirichlet bottom on
\[
 |X|>R,\qquad \operatorname{dist}(X,SU(k)\cdot RD)<L.
\]
\begin{theorem}[Stationary shapes and the cap correction]\label{cap}
Fix $D$ and let $L\to\infty$ with $L^2/R\to0$. At a stationary shape ($p=0$) the constant term is independent of the width,
\[
 \Lambda_D(R,L)=RU+z_1 U^{2/3}+\sum\limits_{a=1}^s E_{k_a,b}+o(1).
\]
For a nonstationary shape ($p>0$), the drift towards the cap dominates the constant term and depends on the chosen tube,
\[
 \boxed{\displaystyle
 \Lambda_D(R,L)=RU-pL+z_1\big(U^{2/3}+p^{2/3}\big)
       +\sum\limits_{a=1}^s E_{k_a,b}+o(1).}
\]
The invariant infimum is identical. The error need not be uniform when distinct rows merge.
\end{theorem}
\begin{proof}
\emph{The normal slice.}
Write $K=S(\prod_a U(k_a))$ for the stabilizer and $N_D$ for the Euclidean normal space to the orbit at $D$. A normal vector is $u=q+Y+z$. Here $q$ is a centred block-scalar tuple, $Y$ is the orthogonal sum of traceless diagonal-block tuples, and $z$ consists of off-block entries with spatial index perpendicular to the corresponding row difference. Indeed the orbit tangent consists of the parallel entries. Let $M=DF(D)|_z$ and $Q$ its polar isometry. Its positive singular values are the distances $|h_a-h_c|$ with multiplicities $2(b-1)k_a k_c$.

We record the metric estimates to control errors of order one. Dilating the tubular neighbourhood of the compact unit orbit identifies the tube with $SU(k)\times_K\{u\in N_D:|u|<L\}$. In local orbit coordinates choose the tangent generators so their images at $D$ are orthonormal. The metric at a slice point has blocks
\[
 \begin{pmatrix} R^2 I+O(RL)&O(L)\\ O(L)&I\end{pmatrix}.
\]
Indeed orbit derivatives are $R[\xi,D]+[\xi,u]$, and normal derivatives are constant. For invariant functions the inverse normal block is between $I$ and $(1+O(L^2/R^2))I$ by the Schur complement. Relative to unit-orbit volume and $du$ the density is $R^{\dim SU(k)/K}j(u/R)$, with $j$ smooth positive near zero, by the same Gram determinant. Conjugating the flat normal form with this weight by multiplication by $j^{1/2}$ gives a potential
$\frac12\Delta\log j+\frac14|\nabla\log j|^2=O(R^{-2})$ with derivatives in $u$. Squeezing the weighted forms before conjugation thus gives an $O((1+L^2)/R)$ energy error on tests of energy $O(R)$. The orbit norm average permits restriction to invariant tests. On the slice these are precisely $K$-invariant functions. For lower estimates we may drop this last restriction.

\emph{Fast square.}
Let $F_{\rm off}$ be all off-block curvature entries. The exact divergence in the fast variables is
\[
 \operatorname{div}_z(Q^t F_{\rm off}(RD+u))=RU+\langle g,q\rangle_k .
\]
To see this, the trace is affine because $F$ is quadratic. Its linear part is $K$-invariant and therefore annihilates $Y$ and $z$ by conjugation within each block and by the relative central phases. For $q$, on a pair of blocks put $v=h_a-h_c$, $w=q_a-q_c$. Pairing exterior multiplication by $w$ with the normalized multiplication by $v$ on $v^\perp$ gives $(b-1)v\cdot w/|v|$ per real colour coordinate. Summation gives the displayed derivative. Thus completion with $\nabla_z+Q^tF_{\rm off}$ gives the right-hand side as a lower bound for the fast energy.

Since $F_{\rm off}=RMz+O(L|z|)$, normalized tests of energy $O(R)$ have $\int\limits |z|^2|f|^2\,du=O(R^{-1})$. The diagonal curvature is $F(Y)+O(|z|^2)$ including its block centres. Replacing its squared norm by $|F(Y)|^2$ costs $O(L^2/R)$ in expectation. No derivative of a basis of eigenvectors enters this estimate.

\emph{The walls.}
Set $x=\langle h,q\rangle_k$ and, for $p>0$, set $e=(g-Uh)/p$ and $y=L+\langle e,q\rangle_k$. The two axes are orthonormal. The exterior condition gives $x>-L^2/(2R)$, and the tube gives $y>0$. The linear potential is $RU+Ux+p(y-L)$. Extend by zero to the product of those half-lines and the remaining whole spaces. The two Airy inequalities and the independent block infima give the lower bound with error $o(1)$. When $p=0$ only the $x$ inequality is needed.

For the converse use smooth compact approximate ground states in $x>0$, in $y>0$ when present, and in the traceless blocks. The latter can be chosen invariant by norm averaging and smooth approximation. In the remaining scalar directions take a normalized bump of width $L^{1/4}$. If $p>0$ put the $e$ coordinate at $-L+y$. Its squared length leaves room $2Ly-y^2$ for the other coordinates, which require only $O(1+L^{1/2})$ on the chosen supports. If $p=0$ the full ball suffices. In either case $x>0$ enforces the exterior constraint. Use the invariant Gaussian proportional to $\exp(-R\langle z,|M|z\rangle/2)$, with a radial cutoff at unit scale. Its completed square and the unused orthogonal projection of $F_{\rm off}$ together cost $O(L^2/R)$ since $M=Q|M|$ and the cutoff error is exponentially small. The scalar bump costs $O(L^{-1/2})$. Passing to the limit before improving the compact approximations gives the upper bound.
\end{proof}

\paragraph{The physical width matters.}
For a fixed physical radius $r>0$ and tube width $w=w(\hbar)$, assume $\hbar^{1/3}\ll w\ll\hbar^{1/6}$, with both ratios tending to zero in the indicated order. Scaling by $\hbar^{1/3}$ in Theorem~\ref{cap} gives
\[
 \Lambda_D^\hbar(r,w)=\hbar(rU-pw)+
 \hbar^{4/3}\left[z_1(U^{2/3}+p^{2/3})+\sum\limits_a E_{k_a,b}\right]+o(\hbar^{4/3}).
\]
At a nonstationary shape the width correction exceeds the block energy in this regime. Subtracting the radial slope alone would obscure the residual Hamiltonians.

\paragraph{Stationary shapes for three colours.}
For two clusters the only scalar shape variable on the sphere is the direction of their separation. Hence $p=0$ and the residual energies add. In particular the $1,k-1$ answer agrees with Theorem~\ref{airy}, whose lower bound additionally permits escape from the tube. For three distinct rows there are exactly two stationary shapes up to permutations and spatial rotations. In the collinear case the ordered gradient is proportional to $(-1,0,1)$ along the line, forcing equal spacing. In the noncollinear case the three distances $d_i$ are local shape coordinates before normalization, since the strict triangle inequalities hold. The constraint is $\sum_i d_i^2=3$ and the objective is proportional to $\sum_i d_i$. The multiplier equation forces all three distances equal. Conversely both configurations satisfy $g=Uh$.

For $k=b=3$ take collinear rows $(-2,-1,3)/\sqrt{14}$ along a fixed axis. The ordered gradient is $(-8,0,8)$, so $U=40/\sqrt{14}$ and $p^2=96/7$. All three residual energies vanish, yet both walls contribute. At the equally spaced collinear triple $p=0$ with the same stabilizer. Orbit type determines the surviving blocks while the shape controls the tangential force.
\begin{figure}[!htb]
\centering
\includegraphics[width=.94\linewidth]{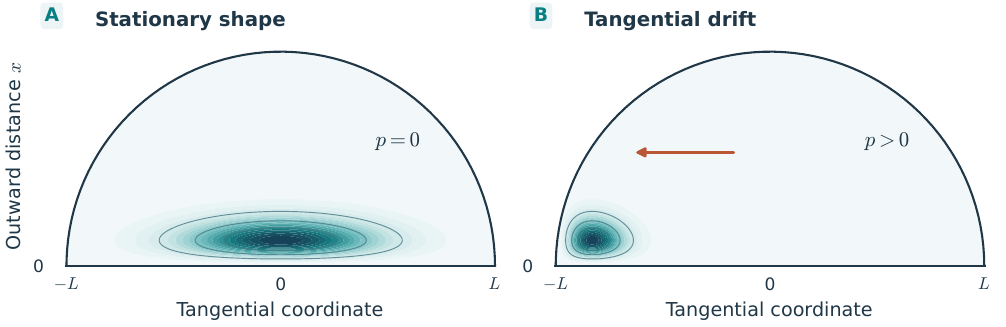}
\caption{A scalar slice of the limiting wall geometry. Height is outward distance $x$, and the horizontal axis is a tangential coordinate increasing to the right. The straight edge represents the exterior wall to first order. Shading illustrates the half-line Airy density with a tangential envelope (left) or a second inward Airy density (right), clipped to the cap. The intensities are normalized separately. These are schematic profiles, not computed eigenstates.}
\end{figure}

\subsection{The first residual colour interaction}\label{mix}
For the $1,m$ configuration in three spatial dimensions the oriented cover has an additional interpretation. When $m>1$ the separated colour is distinguished by multiplicity, so the two signs of the spatial axis are distinct. The projective identification used for two equal blocks does not apply. We can nevertheless ask how a traceless residual background changes the tensor pair.

Use the unit generator $T$ of Theorem~\ref{airy} with $k=m+1$ and $\alpha=\sqrt{(m+1)/m}$. Freeze
\[
 X_1=xT,\qquad X_2=Y_2+z_2,\qquad X_3=Y_3+z_3,
\]
where $Y_i\in\mathfrak{su}(m)$ in the lower block and $z_i\in\mathfrak p\simeq\mathbb C^m$ in the off-block space with its real trace metric. The following compression keeps the fast colour singlets, with $Y$ treated as a parameter. It does not impose that a general joint singlet factorize into two singlets.

\begin{proposition}[Frozen residual matrix]\label{residual}
Let $C_{ij}=-\operatorname{tr}(Y_iY_j)/m$ for $i,j=2,3$ and $K=(\operatorname{tr}C)I_2-C$. Relative to $Y=0$, subtract the scalar $|[Y_2,Y_3]|^2$. The remaining magnetic potential compressed to the colour-invariant degree-two shell of frequency $\alpha x$ is exactly
\[
 \frac{1}{\alpha x}\left[m\operatorname{tr}K\, I+
  (K\otimes I+I\otimes K)\right]
\]
on $\operatorname{Sym}^2\R^2\oplus\Lambda^2\R^2$. In particular, if $K$ has eigenvalues $\kappa_1,\kappa_2$, the shifts beyond the common term are
$2\kappa_1,\kappa_1+\kappa_2,\kappa_1+\kappa_2,2\kappa_2$ in units of $1/(\alpha x)$.
\end{proposition}
\begin{proof}
The terms depending on $Y$ after subtraction are exactly
\[
 |[Y_2,z_3]-[Y_3,z_2]|^2+
 2\langle[Y_2,Y_3],[z_2,z_3]\rangle .
\]
This follows from the orthogonal block decomposition. The residual group acts on the real $2m$-plane through $U(m)$, since the determinant twist on the lower unitary block still covers $U(m)$. Average the potential over this action on $z$ with $Y$ fixed, which preserves every matrix element between invariant vectors. The lower-block action of $Y_i$ on $\mathfrak p$ is the defining representation up to conjugation. The complex trace of $Y_i^*Y_j$ is real and equals $m C_{ij}$. Averaging by unitary conjugation replaces this product by $C_{ij} I$. The commutator in the last term is traceless and averages to zero. The result is $\sum\limits_{ij}K_{ij}\langle z_i,z_j\rangle$.

In coordinates scaled by $\sqrt{\alpha x}$ the number-preserving part of this quadratic form is $m\operatorname{tr}K$ plus $K$ on each creation index. The vacuum contribution counts $2m$ real oscillators per spatial axis. The invariant bilinear colour tensors are the metric and the complex structure form, giving respectively symmetric and alternating spatial tensors. Restricting to these tensors proves the formula.
\end{proof}

For $Y_2\ne0$, $Y_3=0$, the new matrix is already anisotropic. Applied to the trace tensor, the nonconstant part gives $2K$, which has a traceless component. Thus the frozen residual field can mix the trace and the rotating pair at order $x^{-1}$, ahead of the $x^{-2}$ correction in the two-colour calculation. For fixed $Y$ the corresponding physical magnetic correction is proportional to $\hbar |Y|^2/x$. An isotropic distribution of the transverse residual pair makes the averaged $K$ scalar and removes this mixing at first order. This calculation omits the longitudinal residual component, slow derivatives and virtual transitions. The total higher-rank energy shift is still undetermined.

\section{Semiclassical comparison with a recorded crossing}\label{pack}
The preceding Dirichlet problem concerns a stationary state. To test what the same matrix dynamics predicts for a localized moving packet, we now quantize a classical invariant sector. Quantizing this sector first is a separate model. We do not identify its Hilbert space with a subspace of the gauge-invariant quantum problem.

\subsection{Two ways to use the classical reference}
The recorded diagonal history separates the direct interaction of the two oscillators from the acceleration of their background. We use the two-mode family of Brezov \cite[Sections 6 and 8, Proposition 8.1]{classic}. In scaled time the Cartesian matrix coordinates are
\[
 i\,\mathrm{diag}(D),\quad \sqrt{\eta}\,Y\,i(E_{12}+E_{21}),\quad
 \sqrt{\eta}\,Z\,i(E_{23}+E_{32}),\qquad \sum\limits_j D_j=0.
\]
Let $A=D_1-D_2$, $B=D_2-D_3$, and fix $\eta>0$. Use the restricted trace metric and the classical symbol of half the matrix Hamiltonian. For canonical momenta $(P,p_Y,p_Z)$ this gives
\[
 p=\frac{|P|^2}{2}+\frac{p_Y^2+p_Z^2}{4\eta}
     +\eta(A^2Y^2+B^2Z^2)+\eta^2Y^2Z^2 .
\]
Indeed the two off-diagonal generators have squared norm two and the three brackets are orthogonal in the spatial curvature components. In particular
$Y''=-(A^2+\eta Z^2)Y$, $Z''=-(B^2+\eta Y^2)Z$,
and $D''=-2\eta(AY^2,BZ^2-AY^2,-BZ^2)$.
Write $\Phi_t$ for this complete flow from time zero. Energy controls velocity, giving completeness even when a gap vanishes.

For an entrance point $x$ use $v_Y(x)=(Y,p_Y/(2\eta))^t$ and similarly $v_Z$. Let $M_A(t;x)$ transfer Cauchy data under $u''+A(\Phi_t x)^2u=0$ from zero to $t$, and likewise for $B$. Fix the packet centre $x_0$. With signs $\epsilon_Y=1,\epsilon_Z=-1$ and $C_Y=A,C_Z=B$ put
\[
 d_t(x;\xi)=\sum\limits_{j=Y,Z}\epsilon_j
 \det\big(M_{C_j}(t;\xi)v_j(x),v_j(\Phi_t x)\big).
\]
The two classical symbols $d_t^{\rm fix}(x)=d_t(x;x_0)$ and $d_t^{\rm mov}(x)=d_t(x;x)$ agree at $x_0$. The latter recomputes the recorded history for each entrance point, always retaining feedback. Its value is twice the difference of the two chord-closed areas. Indeed $a_j=M_{C_j}^{-1}v_j(\Phi_t x)$ satisfies
$\det(a_j,a_j')=-\eta Y^2Z^2$ for both modes. Subtract the chord terms and integrate. The identity only uses preservation of the determinant by each transfer.

\subsection{Choice of quantized observable}
Use orthonormal coordinates on the trace-zero diagonal plane, with $Y,Z$ as above. Write $\widehat p=\operatorname{Op}^w_\hbar(p)$ for the Friedrichs Hamiltonian, $U_t=\exp(-it\widehat p/\hbar)$, and $\psi_0$ for the unsqueezed coherent state centred at $x_0$ in these canonical coordinates. Choose a smooth compact phase-space cutoff equal to one on a neighbourhood of the central trajectory over a fixed compact time interval including zero. Denote the two cut-off components of $v_j$ in Weyl quantization by $V_j$. Define the fixed-history operator by taking the signed determinants of
\[
 M_{C_j}(t;x_0)V_j,\qquad U_t^*V_jU_t ,
\]
using $(LR+RL)/2$ for every product of entries. Define the moving-history comparator as the entrance observable $\operatorname{Op}^w_\hbar(\chi d_t^{\rm mov})$ with $\chi$ compact and identically one near $x_0$. It uses the classical flow as input and requires no quantum operator for a gap history.

\begin{proposition}[First packet correction]\label{packet}
For either prescription $\nu$ the corresponding expectation satisfies uniformly on a fixed time interval
\[
 \langle\widehat d_t^\nu\rangle_{\psi_0}
 =d_t(x_0;x_0)+\hbar L_\nu(t)+O(\hbar^2),\qquad
 L_\nu(t)=\frac14\Delta_x d_t^\nu(x_0).
\]
The Laplacian runs over all eight canonical entrance coordinates. At the entrance,
\[
 L_{\rm fix}'(0)=Z_0^2-Y_0^2,\qquad L_{\rm mov}'(0)=0.
\]
Thus equality of the central trajectories' responses need not survive the first quantum correction.
\end{proposition}
\begin{proof}
For a smooth compact symbol $a$, Weyl transport gives
$U_t^*\operatorname{Op}^w_\hbar(a)U_t=\operatorname{Op}^w_\hbar(a\circ\Phi_t)+O(\hbar^2)$
in operator norm. For clarity, in the commutator divided by $i\hbar$ the first term is Poisson transport and the remaining term has factor $\hbar^2$ and three derivatives on each symbol. Higher odd terms vanish since $p$ is quartic. Transported supports stay in a common compact set. The remainder is uniformly bounded after factoring out $\hbar^2$ by the boundedness theorem for Weyl operators \cite[Chapters 4 and 11]{zw}. Integrating the transport error by unitary conjugation gives the assertion. This argument can first be tested on the Hamiltonian domain since the compact symbols have Schwartz kernels. Symmetrizing cancels the order-$\hbar$ Poisson term in each product. The resulting principal symbol agrees locally with $d_t^{\rm fix}$. For the comparator the principal symbol is prescribed directly. Coherent-state expectation integrates each symbol against $(\pi\hbar)^{-4}\exp(-|x-x_0|^2/\hbar)$, giving the displayed expansion by Taylor's formula.

At $t=0$ differentiation of the determinants cancels the quartic forces and gives
\[
 \partial_t d_t(x;\xi)|_{0}=
 (A(\xi)^2-A(x)^2)Y^2-(B(\xi)^2-B(x)^2)Z^2 .
\]
For $\xi=x$ this vanishes identically. For fixed $\xi=x_0$ each squared gap has diagonal Laplacian four, while the coefficients of the amplitude derivatives vanish at the centre. This proves the claims about $L_\nu$.
\end{proof}

\paragraph{A computable distinction.}
Take $\eta=1/2$, $D=(-1,0,1)$, $P=-D$, $(Y,Z)=(1,1/2)$ and $(p_Y,p_Z)=(0.2,-0.4)$. Then $L_{\rm fix}'(0)=-3/4$. Central differences of mesh $0.001$ at $t=1$ give
\[
 d_1(x_0;x_0)\simeq0.00120585,\quad
 L_{\rm fix}(1)\simeq-0.84814,\quad L_{\rm mov}(1)\simeq0.007692 .
\]
Halving the mesh from $0.002$ changes either coefficient by less than $4\times 10^{-7}$. This tests classical derivatives only. The first correction depends on the preparation covariance and on which histories are held fixed. No estimate here is uniform as $\eta\downarrow0$ or for growing passage times. In particular the classical separated-crossing law cannot simply be substituted into a simultaneous two-parameter limit.

\subsection{A sign change caused by packet width}
\begin{theorem}[Short-time competition]\label{sign}
Suppose $Y_0 Z_0\ne0$, $Y_0^2\ne Z_0^2$ and $\eta>0$ is fixed. Put $\mu_*=\eta^2Y_0^2Z_0^2/6$. Uniformly for $\mu$ in compact subintervals of $(0,\infty)$ and $\hbar=\mu t^2$, as $t\downarrow0$,
\[
 \begin{aligned}
 t^{-3}\langle\widehat d_t^{\rm fix}\rangle
 &=(Y_0^2-Z_0^2)(\mu_*-\mu)+O(t),\\
 t^{-3}\langle\widehat d_t^{\rm mov}\rangle
 &=(Y_0^2-Z_0^2)\mu_*+O(t).
 \end{aligned}
\]
Thus the fixed comparison has a zero at $\hbar=t^2(\mu_*+O(t))$. This asserts existence without uniqueness.
\end{theorem}
\begin{proof}
For either mode let $(u,v)$ be the first row of the transfer from zero. The derivative of the interaction coordinate is $\eta(v,-u)^t H$, with $H=YZ^2$ or $ZY^2$. Twice its oriented area is therefore the ordered integral with integrand
$\eta^2[u(r)v(s)-v(r)u(s)]H(r)H(s)$ for $0<r<s<t$.
The bracket is $s-r+O(t^3)$ by the initial data. Its linear term integrates to $t^3/6$. Subtracting the two areas in the order $Z$ minus $Y$ yields
$d_t(x_0;x_0)=(Y_0^2-Z_0^2)\mu_*t^3+O(t^4)$.
Apply Proposition~\ref{packet}, using smoothness of its coefficients and $\hbar^2=O(t^4)$. Continuity in positive $\hbar$ follows for compact observables from strong continuity of the propagators in this parameter (the closed forms of $\widehat p/\hbar$ have common domain and locally equivalent norms). Taking $\mu=\mu_*\pm Kt$ with a sufficiently large fixed $K$ gives opposite signs.
\end{proof}
The zero depends on the specified covariance in the diagonal plane. It does not require either root to cross zero in this short time. This is a local response to uncertainty in the reference frequencies.

\subsection{Direct propagation in a moving basis}\label{numprop}
For comparison with the uncut linear coordinates, write $p$ as kinetic energy plus $V$. Translate by the classical solution, remove its scalar action, dilate fluctuations by $\sqrt\hbar$ and conjugate by the quadratic propagator of the linearized flow. This is a moving Hermite basis as in \cite{hagedorn}. Let $S(t)=D\Phi_t(x_0)$ and let $Q(t)$ be the first four rows of $S(t)$ applied to $(q,-i\nabla_q)^t$. These four operators commute at equal times by symplecticity. The exact coefficient equation in this frame is
\[
 i\partial_t w=\left(
 \frac{\sqrt\hbar}{6}D^3V(q_t)[Q,Q,Q]
 +\frac{\hbar}{24}D^4V[Q,Q,Q,Q]\right)w .
\]
Indeed the translation cancels the linear terms by Hamilton's equations, the quadratic propagator cancels the Hessian term, and the potential is quartic. To evaluate the symmetrized products take real inner products of the propagated entrance-coordinate states with the exit coordinates applied to the propagated vacuum. This requires only the vacuum and the two corresponding first excitations at entrance. At exit the coordinates are the classical centre plus $\sqrt\hbar S(t)(q,-i\nabla_q)^t$ in this frame.

\paragraph{Why the cutoffs do not affect the expansion.}
On compact time intervals the uncut fixed-history expectation differs from the cut-off one by $O(\hbar^m)$ for every fixed $m$. Here is a justification for the polynomial model. Starting with any of the three entrance Hermite states, recursively solve the coefficient equation in powers of $\sqrt\hbar$ through order $2m$. Each step integrates a finite Hermite sum, since each factor raises total degree by at most four. The residual in the divided evolution equation is $O(\hbar^{m+1/2})$ in norm uniformly in time. Unitarity gives that same norm error after returning to physical variables. These finite packets are localized at the classical point to every order outside any fixed phase-space neighbourhood, by Gaussian decay and integration by parts in the Weyl kernel. Thus a linear coordinate and its cut-off version agree on them to every order. In each matrix element move the exit coordinate onto the propagated entrance-coordinate state before estimating the error in the vacuum. This costs a bounded norm by conservation of energy for those states (momentum) and integration of the velocity bound (position). For the remaining error let the coordinate act on the finite packet. Initial cutoffs have errors of every order on the initial Gaussian. This proves the assertion without assuming a global operator-norm estimate for an unbounded observable.

\begin{table}[ht]
\centering
\begin{tabular}{rrrr}
\toprule
$\hbar$ & Fixed response & Difference quotient & Change from degree 10\\
\midrule
$0.002$ & $-0.000486827$ & $-0.846338$ & $1.06\times 10^{-9}$\\
$0.001$ & $0.000358612$ & $-0.847238$ & $4.38\times 10^{-11}$\\
$0.00025$ & $0.000993871$ & $-0.847915$ & $5.3\times 10^{-14}$\\
$0.0000625$ & $0.001152845$ & $-0.848084$ & $<10^{-15}$\\
\bottomrule
\end{tabular}
\caption{Direct propagation at $t=1$ through total Hermite degree 14. The quotient subtracts the classical response and divides by $\hbar$. The last column compares responses, not quotients.}
\end{table}
We project after multiplying all factors, padding by four levels. The degree-14 space has $\binom{18}{4}=3060$ states. The quotient approaches the independently differentiated value $-0.84814$. Degrees 10 and 14 both give a positive response at $0.00142$ and a negative one at $0.00143$. Linear extrapolation from $\hbar=0$ predicts approximately $0.001422$. These are finite-basis checks, without rigorous truncation bounds. They test Proposition~\ref{packet} at fixed time, separately from the short-time law of Theorem~\ref{sign}.

For a direct test of the short-time law we keep the entrance data above, so $\mu_*=1/96$. At $\mu=\mu_*/2$ and $3\mu_*/2$ the predicted limits after division by $t^3$ are $1/256$ and $-1/256$. Degree-six propagation at $t=0.1$ gives $0.003631$ and $-0.004368$. At $t=0.00625$ these become $0.003890$ and $-0.003948$, approaching the predicted $\pm0.00390625$.

\section{Numerical checks}

For $a=0$ the prediction in Proposition~\ref{frozen} is $\sqrt L(E_1-E_0)\to\sqrt2$. Using the first twenty Hermite functions per coordinate at frequencies $1/\sqrt2$ and $1$, the scaled first gaps for $L=8,16,32,64$ are respectively $1.383408$, $1.402813$, $1.410111$ and $1.412754$.
Reducing to twelve functions per coordinate changes these results by less than $10^{-9}$. The successive errors relative to $\sqrt2$ decrease by factors about $2.70,2.78,2.81$, as predicted by Theorem~\ref{orders}. Subtracting its first two levels gives
$\sqrt L(E_1-E_0)=\sqrt2-\frac34 L^{-3/2}+O(L^{-3})$ at $a=0$. This truncation test gives no certified eigenvalue enclosures.

\begin{figure}[!htb]\centering
\includegraphics[width=\linewidth]{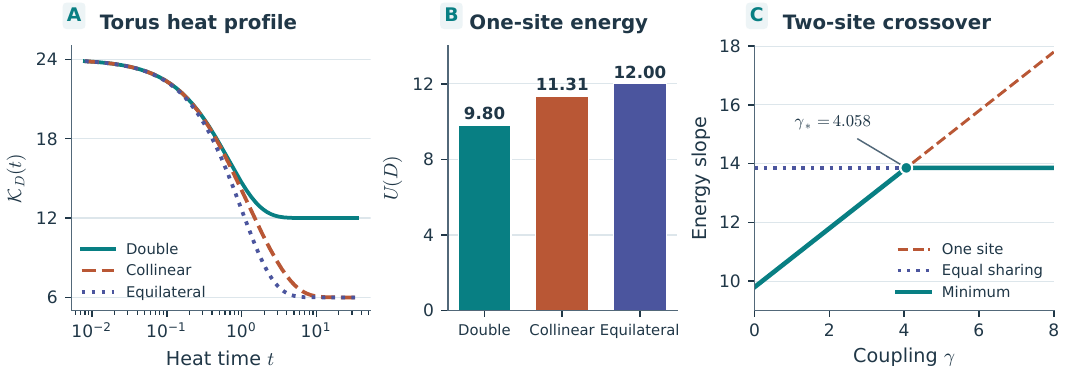}
\caption{The left and middle panels use the same three unit commuting directions. Their squared root lengths are $(0,3/2,3/2)$, $(1/2,1/2,2)$ and $(1,1,1)$, respectively. A double eigenvalue leaves twelve harmonic one-forms and gives the smallest energy slope. The right panel shows the distinct two-site limit $RJ_R\to\gamma$. The dot marks the coupling scale at which the two endpoint configurations have equal cost.}
\end{figure}
Numerical integration of \eqref{tangentheat} with $t=u^2$ agrees with the three direct root sums within $10^{-10}$. We assembled the $24$ by $24$ real derivative $DF(D)$ and the $24$ by $8$ matrix $B_D$ by commutators in a trace-orthonormal basis. For one double eigenvalue and 100 random commuting unit triples, each conjugated by a random unitary matrix, the maximum absolute singular-value errors against the fourfold and twofold lists were below $5\cdot10^{-14}$. The residual $\|DF(D)B_D\|$ was below $10^{-14}$. The script also checks the two-vertex minimum on a grid of 20001 angles.

For a three-vertex path take $a=2$, $J=1/2$, identity links and equal site triples $RD/\sqrt3$ with $D$ minimizing. Differentiate the combined vector of site curvatures and $\sqrt J$ times the edge mismatches, multiplying the link columns by $\sqrt a$. The sum of singular values divided by $R$ is
\begin{localtable}
\[
\begin{array}{c|rrrr|c}
 R &10&100&1000&10000&\text{limit}\\ \hline
 &25.11430&22.86094&22.65062&22.62974&16\sqrt2
\end{array}
\]
\end{localtable}
The bounded site derivatives of the edge mismatches disappear after scaling. This tests the local oscillator count. It does not compute a Dirichlet eigenvalue or an excitation gap.

\begin{figure}[!htb]
\centering
\includegraphics[width=.96\linewidth]{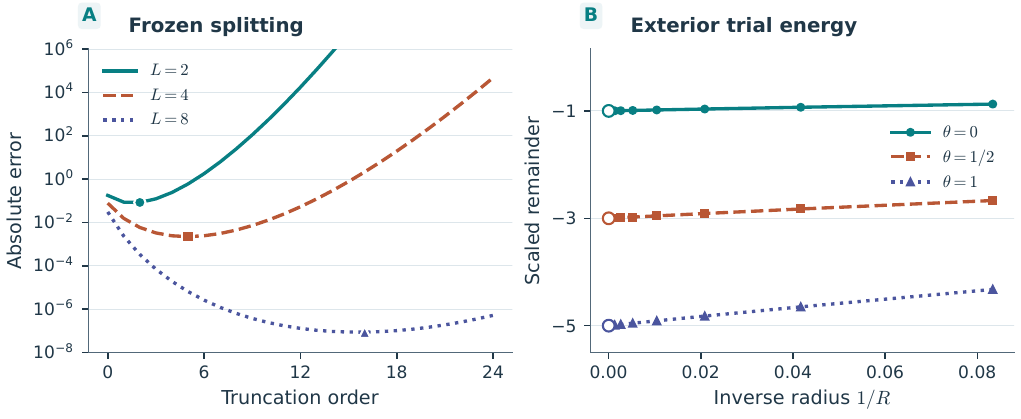}
\caption{Left, errors against a Hermite estimate at $\alpha=0$. Dots mark the smallest errors among the first 25 truncations. The $L=2$ curve leaves the plotting range. Right, weighted trial energies after subtracting the linear and Airy terms and multiplying by $R^2$. Open circles give the limits from Theorem~\ref{wall}.}
\end{figure}
\section{Discussion}
A collision lowers the leading localization cost by removing transverse frequencies. The unresolved block contributes $E_{k-1,b}$ to the constant term shared by all fixed low levels. Corollary~\ref{lowgap} bounds their splitting by the Laplace eigenvalues of $\mathbb{RP}^{b-1}$, with multiplicity, in units of $R^{-2}$. Determining the leading splitting coefficients would require matching lower bounds and an identification of the effective angular operator.

For two colours, the frame inequality identifies the complete odd ground space. In this sector the change of matrix dimension reproduces both the angular multiplicity and the inverse-square coefficient. Higher rectangles give a more selective comparison. Their exact shift can be more expensive than the angular minimum in the same tangent representation. The distinction is observable in the projected matrix elements of Theorem~\ref{normalized}. To obtain a spectral correction for the full operator one would have to control all intervening channels, radial derivatives and the moving boundary together.

The degree operator poses a different inverse problem. Its heat measure concentrates at two fixed components even after their pure sections are removed. A polarized intersection number determines the leading logarithmic coefficient. Yet the entire positive spectrum loses the order of the two degrees. Theorem~\ref{inversefinite} identifies exactly what this costs in the specified Fano class. The split of the level at $8$ recovers information which every symmetric trace discards. An open question is which observables of the original matrix system could distinguish the two degree assignments. The charge perturbation in Section~\ref{inverse} is defined on the angular algebra. Even complete charge data recover only dimensions in general. Proposition~\ref{invisible} exhibits the role of multiplication when the geometry varies. The positive-level reconstruction uses only the quadratic relations of the diagonal embedding. Its input amplitudes must remain coherent even when the output phases are discarded.

Theorem~\ref{tangentmu} identifies the invisible first variations of cubic multiplication with coordinate changes. For the matrix problem Theorem~\ref{pulse} instead realizes a fixed incidence tensor by a controlled perturbation. Corollary~\ref{filtered} permits spectral filtering. Theorem~\ref{select} resolves the multiplicity by compressing a tangent projection. Theorem~\ref{flowobstruction} explains why the inverse-square splitting inside one shell cannot replace that measurement uniformly in the wall radius.

\paragraph{What remains open for the full operator.}
For $k\ge3$ the frozen block calculation in Section~\ref{mix} suggests a possible $R^{-1}$ term after the constant in Theorem~\ref{airy}. To establish its coefficient one must also control the displacement of the spherical wall, the slow kinetic form and coupling to other transverse modes at that order. Theorem~\ref{flowobstruction} leaves open the frequency of exceptional radii and whether the levels cross exactly.

The finite graph and the moving packet test different extensions of the localization problem. On the graph the competition between concentrating and distributing the norm depends on how the coupling scales with radius. For the packet the reference history determines the first response correction. Extending that calculation to coupled gauge-invariant histories requires control of propagation through a closing gap.

\paragraph{Acknowledgements.}
The author used ChatGPT and Claude to assist with mathematical reasoning, manuscript revision, numerical experiment design and implementation of verification scripts. The author reviewed the results, proofs and computations and takes full responsibility for the content of this paper.

\section*{Statements and Declarations}
\paragraph{Funding.} No funding was received for this work.
\paragraph{Competing interests.} The author declares no competing interests.
\paragraph{Data and code availability.} The supplementary material contains the Python scripts used to generate the numerical results and figures. No external datasets are required. The script \texttt{reproduce.py} lists the checks by section and runs them. The algebraic checks verify identities and finite cases. The numerical evidence for a Borel singularity is inconclusive, and the packet calculation concerns only the stated reduced model.

\end{document}